\pdfoutput=1
\documentclass[11pt]{article}
\usepackage[margin=1in]{geometry}
\usepackage{amsmath,amssymb,amsthm,bm}
\usepackage{booktabs,graphicx,caption}
\usepackage{tikz}
\usetikzlibrary{positioning,arrows.meta}
\usepackage[round,authoryear]{natbib}
\usepackage[hidelinks]{hyperref}
\newtheorem{proposition}{Proposition}
\newtheorem{theorem}{Theorem}
\newtheorem{lemma}{Lemma}
\theoremstyle{remark}\newtheorem{remark}{Remark}
\newcommand{\one}{\mathbf 1}
\newcommand{\kb}{\bar C}
\title{Calibration data in spatial data fusion with correlated source biases:\\ checking, choosing the target, and combining}
\author{Shinichiro Shirota\\[2pt] {\normalsize Graduate School of Social Data Science, Hitotsubashi University}\\ {\normalsize 2-1 Naka, Kunitachi, Tokyo 186-8601, Japan}}
\date{}
\begin{document}
\maketitle

\begin{abstract}
Maps of environmental variables are often made by combining accurate but sparse measurements, such as those of ground stations, with products of wide coverage, such as satellite retrievals and reanalyses. The products are biased, and their biases can be related, because products share input data, sensors or models. The products alone then cannot show how much of what they have in common is real, and fusion relies on calibration data, that is, measurements without spatial bias. We study how a data set can be checked before it is used in this way, and what to do when it does not fully qualify. We show what the sources determine with and without calibration data when the covariance matrix between their biases is unrestricted, and that the data can reveal a deviation from the calibration assumption but not whether it is a bias or real variation that the products miss. The two explanations have different targets, and we give a predictor for each. For fields observed repeatedly, such as daily fields, we estimate the structure of the biases from all days by empirical Bayes, and combine the fused prediction with the prediction from the calibration data alone to limit the loss when the fusion model is wrong. For daily maximum temperature in two regions of the United States, with three reanalyses and about 20 reference stations in each, the stations deviated clearly from the calibration assumption. In cross-validation the combination had a lower error than the stations alone at every network density, and in the region with the larger deviation, the predictor made for the temperature that the stations measure was better still.
\end{abstract}


\section{Introduction}

Maps of environmental variables such as temperature, air pollution or forest height are often produced from several data sets. Measurements from station networks or airborne lidar surveys are accurate but cover only a small part of the region. Satellite retrievals, reanalyses and the output of numerical models, which we refer to as products, cover the whole region but have systematic errors that vary in space. Spatial data fusion combines the two kinds of data to predict the underlying field, relying on the measurements for accuracy and on the products for coverage \citep[see][for a review]{gelfand2026}.

Adding products does not always help. \citet{paciorek2012} reports cases in which adding a proxy made predictions at monitoring sites worse than using the monitors alone. In machine learning such a loss is called negative transfer \citep{zhang2023nt}. One reason is that the biases of the products can be related. Products share input data, sensors or model components, and climate models are known not to be independent \citep{abramowitz2019}; \citet{jun2008} found the biases of most pairs to be positively correlated. When several products agree, their agreement may then reflect the field or a bias that they share. A model with independent biases takes it as evidence about the field.

The accurate measurements are needed to tell the two apart, and fusion with related biases thus depends on them. They can do this only if they have no spatial bias themselves, which is usually assumed. This paper is about this assumption: how a data set can be checked before it is used as the reference, what should be predicted when it does not fully qualify, and how it should then be combined with the products.

The existing models that we know of leave these questions open. Bayesian melding and downscaling relate one product to monitoring data that serve as the reference \citep{fuentes2005,berrocal2010}. Models for several products take their errors to be independent given the field \citep{nguyen2012} or treat the products one at a time \citep{paciorek2012}. Dependent discrepancies have been used for ensembles of climate models, with a variance or scale parameter that the analyst has to specify \citep{rougier2013,huang2020}. We have not found a treatment of spatial fusion that leaves the covariance matrix between the biases of the sources unrestricted and also examines the assumption about the reference data. Section~\ref{sec:related} gives a fuller comparison.

This paper develops such a treatment. We call a data set \emph{calibration data} if it has no spatial bias; it may have an unknown constant offset and measurement error. We are mainly interested in fields that are observed repeatedly, for example on many days. The contributions are the following.
\begin{enumerate}
\item \emph{Why calibration data are needed.} When the field and the biases have the same correlation function, the products alone determine the spatial pattern of the prediction but not its amplitude, however often the field is observed. Calibration data remove this ambiguity, also when the covariance matrix between the biases is unrestricted.
\item \emph{Checking.} That a data set is calibration data implies a restriction that can be compared with the data. We show how to measure the deviation from it. The check is partial, because a bias common to all data sets leaves no trace.
\item \emph{Choosing the target.} A deviation can be a bias of the data set or real variation that the products miss. The data cannot tell which, and the two explanations have different targets. We give the predictor that belongs to each, and the cost of choosing the wrong one.
\item \emph{Combining.} We estimate the structure of the biases jointly from all days. We then combine the fused prediction with the prediction from the calibration data alone, with a weight learned from all days. When the days are independent and fitted separately, the expected leave-one-out error of the combination exceeds that of the better of the two by at most a term of order $1/T$ for $T$ days, even if the fusion model is wrong. For the shared structure we examine the combination in simulations and by cross-validation.
\end{enumerate}

We apply the method to daily maximum temperature in two regions of the United States, one of low relief and one with high mountains. The products are three reanalyses, and about 20 reference stations in each region are the candidate for calibration data. Fusion was much better than the stations alone when only a few stations were used, but not reliably better when all were used. The combination had a lower error than the stations alone in every case. The stations did not satisfy the calibration assumption strictly. We therefore state explicitly that the target is the temperature that a station would show. A predictor made for this target was better in the region where the deviation was large. Allowing for correlated biases improved fusion, but much less so after the combination.

Section~\ref{sec:model} describes the model and its relation to existing ones. Sections~\ref{sec:ident} and~\ref{sec:cal} treat what can be learned without and with calibration data, and Section~\ref{sec:est} the estimation and the combination. Sections~\ref{sec:sim} and~\ref{sec:app} report the simulations and the application, and Section~\ref{sec:disc} concludes. Proofs and further results are in the appendices.

\section{Model}\label{sec:model}

Our interest is in an environmental field over a region, such as the temperature on a given day, that is not observed directly. We call it the latent field, and the aim is to estimate it at every location of the region, including those without measurements. Two kinds of data carry information about it. The products cover the region, but each shows the latent field together with a spatial bias, and the biases of different products may be related. Calibration data are measurements at a few locations that are assumed to have no spatial bias. The biases are not of interest in themselves, but the variation of the latent field has to be separated from them. This section describes how the two kinds of data depend on the latent field and what makes the separation difficult.

\subsection{Latent field and sources}

Let $\mathcal D\subset\mathbb R^2$ be the study region and let $t=1,\dots,T$ index replicates, such as days; $T=1$ is the case of a single field. The latent field of replicate $t$ is
\[
X_t(s)=\beta_t+\xi_t(s),\qquad \xi_t\sim\mathrm{GP}(0,\mathcal K_t),
\]
where $\beta_t$ is its level and $\mathcal K_t(s,s')$ is the covariance function of the Gaussian process $\xi_t$.

The products are called \emph{sources}. Source $k=1,\dots,K$ provides $n_k$ observations on supports $A_{k,i}\subset\mathcal D$, each a point or a region:
\begin{equation}\label{eq:obs}
Y_{t,k,i}=a_{t,k}+\frac{1}{|A_{k,i}|}\int_{A_{k,i}}\{X_t(s)+u_{t,k}(s)\}\,ds+\epsilon_{t,k,i},\qquad \epsilon_{t,k,i}\sim N(0,\tau_k^2),
\end{equation}
where the integral is read as point evaluation when $A_{k,i}$ is a point. Here $a_{t,k}$ is a constant offset, $u_{t,k}$ is the spatial bias of the source and $\epsilon_{t,k,i}$ is noise. The biases are also Gaussian processes,
\[
u_{t,k}\sim\mathrm{GP}(0,\mathcal B_{t,kk}),\qquad k=1,\dots,K,
\]
and those of different sources may be correlated: $(u_{t,1},\dots,u_{t,K})$ is a multivariate Gaussian process with cross-covariance functions
\[
\mathcal B_{t,kl}(s,s')=\mathrm{Cov}\{u_{t,k}(s),u_{t,l}(s')\},\qquad k,l=1,\dots,K .
\]
Independent biases are the special case $\mathcal B_{t,kl}=0$ for $k\ne l$. The errors $\epsilon_{t,k,i}$ are independent of each other, and the processes $\xi_t$ and $u_t=(u_{t,1},\dots,u_{t,K})$ and the errors are independent. The level and the offsets have independent $N(0,P)$ priors with known $P$ and are integrated out.

Each part of this model has precedents. Data fusion is commonly formulated with a latent process that each data set observes on its own support, with a bias and an error \citep{fuentes2005,fuentes2026}, and data on regions are treated as block averages of a point-level process \citep{gelfand2001}. In the calibration of computer models, \citet{kennedy2001} represent the systematic difference between model and reality by a Gaussian process, and \citet{paciorek2012} uses a spatially correlated discrepancy of this kind for a proxy. What is less common is to allow the biases of several sources to be correlated without restriction (Section~\ref{sec:related}).

No form of $\mathcal K_t$ and $\mathcal B_{t,kl}$ and no relation between the replicates is assumed at this point. We specify them where they are needed, for identification in Section~\ref{sec:ident} and for estimation from replicates in Section~\ref{sec:share}.

\subsection{Calibration data}

The sources alone do not show how much of the variation that they have in common belongs to the latent field, because it may also be a bias that they share. We therefore use a further data set that observes the latent field without spatial bias, and call it calibration data. Examples are a network of reference stations or, for forest height, an airborne lidar survey. Calibration data are not one of the $K$ sources. They consist of $m$ point observations
\begin{equation}\label{eq:cal}
J_{t,j}=a_{t,J}+X_t(s_j)+\eta_{t,j},\qquad \eta_{t,j}\sim N(0,\tau_J^2),\qquad j=1,\dots,m,
\end{equation}
where $a_{t,J}$ is a constant offset with the same prior as the other offsets. The measurement errors $\eta_{t,j}$ are independent of each other and of $\xi_t$, $u_t$ and $\epsilon_t$. The difference from \eqref{eq:obs} is that there is no bias field. To treat accurate measurements as the latent field plus measurement error is usual in data fusion \citep{fuentes2005}; we allow for an unknown offset in addition.

That a data set has no spatial bias is an assumption, and the results depend on it. It is made by the analyst from knowledge of how the data were produced, and the model does not choose the data set. It can be examined afterwards, but only in part (Section~\ref{sec:check}). If several data sets meet the assumption, they can be used together as $J$, each with its own offset and error variance.

If no data set meets the assumption, the latent field has to be estimated from the sources alone ($m=0$), and this is possible only in part. When the field and the biases have the same correlation function, its spatial pattern can still be estimated, but neither its amplitude, that is, the size of its variation, nor its level is determined by the data (with the prior above a level can be computed, but it depends on the prior); Section~\ref{sec:relax} summarises how far the model can be relaxed before more is lost. We then use the largest amplitude that is compatible with the sources. This amounts to assuming that some weighted combination of the sources is free of spatial bias. A data set whose status is in doubt can be included as a further source with a bias of its own. Sections~\ref{sec:sim2} and~\ref{sec:nostation} show how well the field is predicted without calibration data.

\subsection{Why the field and the biases are hard to separate}\label{sec:separate}

To estimate the latent field we have to know how much of the variation in the data is due to the field and how much to the biases. This subsection shows that the sources alone leave the question open, and that calibration data supply what is missing. We consider one replicate, drop the index $t$, and leave aside the offsets, the noise and the supports, which do not change the argument.

Suppose that all sources show high values in the same part of the region. The field may be high there, or all sources may have the same bias there. The covariance between what source $k$ shows at $s$ and what source $l$ shows at $s'$ is
\[
\mathrm{Cov}\{X(s)+u_k(s),\,X(s')+u_l(s')\}=\mathcal K(s,s')+\mathcal B_{kl}(s,s').
\]
Only the sum of the two terms appears, for every pair of sources. If a part $\Delta$ of the covariance $\mathcal K$ is taken away from the field and added to every $\mathcal B_{kl}$, that is, if it is regarded as a bias common to all sources, all these covariances stay the same. The two explanations then give the same distribution of the data, and without further assumptions no amount of data from the sources can tell them apart.

Calibration data have no bias term. Their covariance with source $k$ is
\[
\mathrm{Cov}\{X(s),\,X(s')+u_k(s')\}=\mathcal K(s,s'),
\]
which contains the field alone. They show how much of the variation shared by the sources is real, and the remainder can be attributed to the biases. Section~\ref{sec:ident} works out what the sources determine without calibration data, and Section~\ref{sec:cal} gives conditions under which calibration data identify the model.

\subsection{Relation to existing models}\label{sec:related}

Existing fusion models can be compared by what they assume about the biases of the products and about the accurate measurements; \citet{gotway2002} review the wider problem of combining data with different supports, and \citet{gelfand2026} model-based approaches to spatial data fusion.

Most models have one product. In Bayesian melding \citep{fuentes2005} the output of a numerical model is the block average of the latent field, multiplied by a constant, plus an additive bias that is a polynomial in space and noise. The monitoring data are the field plus measurement error; the authors mention that a bias of the monitoring data could be added and neglect it after a preliminary analysis. \citet{moraga2017} combine point and areal data through one latent field, and \citet{mcmillan2010} treat monitoring data and model output as observations of a latent process in space and time. Downscalers regress the monitoring data on the model output with spatially varying coefficients \citep{berrocal2010}, also with allowance for error in the output \citep{berrocal2012}, and \citet{sahu2010} link a point-level and a grid-level process. With one product, dependence between biases does not arise, and the monitoring data serve as the reference.

Models for several products restrict how the products can err together. \citet{nguyen2012} fuse two satellite instruments whose errors are independent given the field and whose biases are multiplicative constants obtained outside the model. \citet{forlani2020} model two dispersion models through shared latent fields, without a bias field specific to a source. \citet{paciorek2012} treats proxies one at a time.

Dependent biases have been studied for ensembles of climate models. \citet{jun2008} estimate the cross-covariances of the biases relative to observations whose error is taken to be negligible. \citet{rougier2013} and \citet{huang2020} let the discrepancies of the models be dependent; the size of the departure of the truth from the ensemble consensus is specified by the analyst, and \citet{huang2020} note that the corresponding scale parameter is not identifiable in their model and set it to one. This difficulty is closely related to the one of Section~\ref{sec:separate}.

Our model combines these elements: a latent field observed on different supports, as in data fusion, and biases whose covariance matrix between sources is unrestricted, as for ensembles. In addition, we do not take the absence of bias in the accurate measurements for granted but examine it (Section~\ref{sec:check}).

\section{What the sources alone determine}\label{sec:ident}

This section shows what the sources tell about the latent field when there are no calibration data ($m=0$). When the field and the biases have the same correlation function, the sources determine the spatial pattern of the prediction, that is, where the field is high and where it is low, but only an upper bound for its amplitude, the size of the differences. Section~\ref{sec:covfun} specifies the model, Section~\ref{sec:solutions} gives the result, and Section~\ref{sec:relax} summarises how it changes when the model is changed. How calibration data supply the amplitude is the subject of Section~\ref{sec:cal}.

\subsection{Covariance functions}\label{sec:covfun}

The solutions can be written down explicitly once the covariance functions are specified. We consider one replicate, leaving several to Section~\ref{sec:relax}, and assume
\begin{equation}\label{eq:icm}
\mathcal K(s,s')=\alpha\,C(s-s';r_X),\qquad \mathcal B_{kl}(s,s')=B_{kl}\,C(s-s';r_b),\qquad \alpha>0,\quad B\succeq0,
\end{equation}
where $C(\cdot;r)$ is an isotropic correlation function with range parameter $r$. The field has variance $\alpha$ and range $r_X$. The biases have a common range $r_b$, and the $K\times K$ matrix $B$ contains their variances and the covariances between them; this is the intrinsic coregionalization model \citep[see e.g.][]{gelfand2004}. The assumption is restrictive in that it allows one range for the field and one for all biases. It is not restrictive about the relation between the biases, because $B$ is any positive semidefinite matrix. Common modelling choices are special cases: a diagonal $B$ means independent biases, $B=\mathrm{diag}(b)+\sigma_c^2\one\one^\top$ adds a bias shared equally by all sources, and $B=\Lambda\Lambda^\top$ with $\Lambda\in\mathbb R^{K\times(K-1)}$ is a factor model with $K-1$ factors.

For the data themselves the supports, the noise and the offsets have to be included. Let $\kb_r(A,A')$ be the average of $C(s-s';r)$ over $s\in A$ and $s'\in A'$. Then
\[
\mathrm{Cov}(Y_{k,i},Y_{l,j})=\alpha\kb_{r_X}(A_{k,i},A_{l,j})+B_{kl}\kb_{r_b}(A_{k,i},A_{l,j})+\mathbf 1\{(k,i)=(l,j)\}\tau_k^2+M,
\]
where $M$ stands for constants from the priors of the level and the offsets, which are known and may differ between entries.

The latent field is predicted on a grid $g_1,\dots,g_N$. The offsets of all sources are unknown, so its overall level is not identified. The target is therefore the centred field $Z=HX(g)$ with $H=I-N^{-1}\one\one^\top$.

The parameters are $\theta=(\alpha,r_X,r_b,B,\tau_1,\dots,\tau_K)$. The data are Gaussian with mean zero, so $\theta$ is identified if different values give different covariance matrices of the data. This concerns the distribution of the observations; whether $\theta$ can be estimated consistently from a single realisation is a different question (Remark~\ref{rem:infill}). To recover a range from covariances we need a condition on the correlation function. We assume that it is positive with $C(0;r)=1$ and that
\begin{equation}\label{eq:mono}
r\mapsto C(h_1;r)/C(h_2;r)\ \text{ is strictly decreasing on }(0,\infty)\text{ whenever }0<\|h_1\|<\|h_2\|,
\end{equation}
that is, a longer range slows the decay of the correlation with distance.

\begin{lemma}\label{lem:mono}
Under \eqref{eq:mono}, the values $c\,C(h_1;r)$ and $c\,C(h_2;r)$ at two distinct positive distances determine $c>0$ and $r>0$. Condition \eqref{eq:mono} holds for the exponential correlation function, the Gaussian one and the Mat\'ern one with smoothness $3/2$.
\end{lemma}
\begin{proof}
The ratio of the two values determines $r$ by \eqref{eq:mono}, and then either value determines $c$. For the second statement it suffices that $\partial_r\log C(h;r)$ is increasing in $\|h\|$. It equals $\|h\|/r^2$ for $\exp(-\|h\|/r)$, $2\|h\|^2/r^3$ for $\exp(-\|h\|^2/r^2)$, and $z^2/\{(1+z)r\}$ with $z=\sqrt3\|h\|/r$ for $(1+z)\exp(-z)$, all of which are increasing.
\end{proof}

\subsection{Pattern and amplitude of the prediction}\label{sec:solutions}

Suppose that the field and the biases have the same range, $r_X=r_b=r$; we call this the common-kernel model. By \eqref{eq:icm} the covariance between what sources $k$ and $l$ show is then $(\alpha+B_{kl})\,C(\cdot;r)$, so that only the matrix
\[
G=B+\alpha\one\one^\top
\]
matters. Any other variance $\alpha'>0$ of the field gives the same $G$ if the biases have the covariance matrix $B'=G-\alpha'\one\one^\top$, provided that $B'$ is still positive semidefinite. This condition sets an upper limit to $\alpha'$.

The proposition assumes that $G$ is positive definite. Since $v^\top Gv=v^\top Bv+\alpha(\one^\top v)^2$, this fails only if some difference between sources, that is, a combination with weights $v\ne0$ that sum to zero, has no bias, for example when two sources have exactly the same bias.

\begin{proposition}[Sources alone, common kernel]\label{prop:fiber}
Suppose $m=0$ and $r_X=r_b=r$. For any supports $\{A_{k,i}\}$:
\begin{enumerate}
\item[(a)] the distribution of $Y$ depends on $(\alpha,B)$ only through $G$;
\item[(b)] if $G\succ0$, the pairs $(\alpha',B')$ with $\alpha'>0$, $B'\succeq0$ and $B'+\alpha'\one\one^\top=G$ are those with $\alpha'\in(0,\alpha_{\max}]$, where $\alpha_{\max}=(\one^\top G^{-1}\one)^{-1}$;
\item[(c)] if $G\succ0$, then $\alpha_{\max}-\alpha=\delta^*:=\min_{v:\one^\top v=1}v^\top Bv$, attained at $v^*=\alpha_{\max}G^{-1}\one$; for every source, $d_k:=G_{kk}-\alpha_{\max}=B_{kk}-\delta^*\ge0$, with $d_k=0$ if and only if row $k$ of $G$ is constant;
\item[(d)] if, in addition to $G\succ0$, every source has at least two observations and some source has point observations at two distinct positive distances, then $G$, $r$ and $\tau_1,\dots,\tau_K$ are identified, and $(0,\alpha_{\max}]$ is exactly the set of latent-field variances compatible with the distribution of $Y$;
\item[(e)] let $\hat Z_{\alpha'}$ be the best linear predictor of $Z$ from $Y$ computed under a compatible pair $(\alpha',B')$. Then $\hat Z_{\alpha'}=(\alpha'/\alpha_{\max})\hat Z_{\alpha_{\max}}$, and
\[
E\|\hat Z_{\alpha'}-Z\|^2=E\|\hat Z_{\alpha}-Z\|^2+\Bigl(\frac{\alpha'-\alpha}{\alpha}\Bigr)^2E\|\hat Z_{\alpha}\|^2 .
\]
\end{enumerate}
\end{proposition}
The proof is in Appendix~\ref{app:proof}.

\paragraph{Prediction.} By (e), every solution gives the same predictor up to a factor. The pattern is determined by the sources; the amplitude is not, and $\alpha_{\max}$ gives the largest one. The predictor with $\alpha_{\max}$ is too large by the factor $\alpha_{\max}/\alpha=1+\delta^*/\alpha$. A model that fixes the shared component, for example by assuming a diagonal $B$, selects one of the solutions by assumption.

\paragraph{The part of the bias that cannot be removed.} By (c), $\delta^*$ is the smallest bias variance that a weighted combination of the sources can have, with weights that sum to one. It is the bias that no averaging of the sources removes, and it is what makes $\alpha_{\max}$ larger than $\alpha$. If some combination is free of bias, $\delta^*=0$ and $\alpha_{\max}=\alpha$.

\paragraph{Differences between sources.} For weights that sum to zero, $\one^\top v=0$, we have $v^\top Gv=v^\top Bv$. The variance of a difference between source biases is therefore determined, whereas a bias common to all sources is not. The quantity $d_k$ is the bias variance that source $k$ has beyond the part that cannot be removed. It orders the sources, and $d_k=0$ means that source $k$ has only bias that all sources share. Section~\ref{sec:check} uses it to examine candidates for calibration data.

\paragraph{Example.} Let $K=3$ and $\alpha=1$, let the bias variances be $0.5$, $1$ and $2$, and let the bias correlations all be $0.6$ (BC5 in Section~\ref{sec:sim}). Then $\delta^*=0.475$ and $\alpha_{\max}=1.475$. Every variance of the field up to $1.475$ is compatible with the sources, and the predictor computed with $\alpha_{\max}$ has the right pattern and an amplitude 1.475 times too large. The $d_k$ are $0.025$, $0.525$ and $1.525$: source 1 has little bias beyond the part that cannot be removed.

\subsection{How far can the model be relaxed?}\label{sec:relax}

Proposition~\ref{prop:fiber} leaves $B$ unrestricted but assumes that the field and the biases have the same correlation function and that every source measures the field with coefficient one. Table~\ref{tab:relax} summarises what the sources determine when the model is changed; the remarks below give the details. The spatial pattern of the prediction survives a common unknown positive coefficient, but not coefficients that differ between sources in an unknown way. The amplitude is determined only by restrictions that the sources alone cannot confirm. Models without a parametric form for the covariance functions, and inference on the upper end $\alpha_{\max}$, are treated in separate work.

\begin{table}[t]\centering\small
\caption{What the sources determine without calibration data. ``Pattern'' is the best predictor of the centred field up to a constant factor, and ``amplitude'' is that factor. ``Determined'' presupposes the conditions on the design in Proposition~\ref{prop:fiber}(d).}\label{tab:relax}
\begin{tabular}{p{5.6cm}p{3.1cm}p{5.6cm}}
\toprule
Model & Pattern & Amplitude \\
\midrule
Common correlation function, $B$ unrestricted (Proposition~\ref{prop:fiber}) & determined & upper bound only \\[2pt]
\quad with replicates (Remark~\ref{rem:rep}) & determined & upper bound only, for any number of replicates \\[2pt]
\quad with $\mathrm{rank}\,B\le K-1$ (Remark~\ref{rem:rank}) & determined & determined by assumption; the restriction cannot be checked \\[2pt]
\quad with a common unknown coefficient $\lambda>0$ (Remark~\ref{rem:upper}) & determined & not even bounded \\[2pt]
\quad with an unknown coefficient $\lambda_k$ for each source (Remark~\ref{rem:upper}) & not determined & not determined \\[2pt]
Different ranges for the field and the biases (Remark~\ref{rem:infill}) & \multicolumn{2}{p{9cm}}{possibly determined, but not proved here; the information is weak and did not suffice in our simulations} \\
\bottomrule
\end{tabular}
\end{table}

\begin{remark}[Replicates]\label{rem:rep}
Replicates do not remove the ambiguity, even if the biases have the same structure in all of them. Suppose that replicate $t$ has latent variance $\alpha_t$ and bias covariance matrix $c_tB$ with $c_t>0$, so that the size of the biases may change but not their correlations. A bias common to all sources can then be exchanged with the field in all replicates at once: for a constant $\kappa$, the values $B'=B+\kappa\one\one^\top$ and $\alpha'_t=\alpha_t-c_t\kappa$ give the same matrices $c_tB+\alpha_t\one\one^\top$ in every replicate, as long as $B'\succeq0$ and all $\alpha'_t>0$. What replicates improve is the precision: the quantities that are identified are estimated from $T$ fields instead of one, which is what made them usable in our simulations (Section~\ref{sec:sim2}).
\end{remark}

\begin{remark}[Rank restriction]\label{rem:rank}
Since $\det(G-\alpha'\one\one^\top)=\det G\,(1-\alpha'\one^\top G^{-1}\one)$ vanishes only at $\alpha'=\alpha_{\max}$, every $G\succ0$ has exactly one decomposition $G=B'+\alpha'\one\one^\top$ with $B'\succeq0$ and $\mathrm{rank}\,B'\le K-1$, the one with $\alpha'=\alpha_{\max}$. The restriction therefore fixes the amplitude, but it fits the sources as well as the unrestricted model does and cannot be checked from them. It is equivalent to $\delta^*=0$, which holds, for example, when one source has no spatial bias.
\end{remark}

\begin{remark}[Unknown coefficients, and the use of $\alpha_{\max}$]\label{rem:upper}
If source $k$ measures $\lambda_kX$, then $G=\alpha\lambda\lambda^\top+B$, and the compatible values of $\sqrt\alpha\,\lambda$ are those with $\alpha\lambda^\top G^{-1}\lambda\le1$. With a common unknown coefficient $\lambda>0$ only $\alpha\lambda^2$ is bounded; with a different one for each source the pattern of the predictor is not determined either. The upper end also depends on the common correlation function. In simulations with biases of other ranges the median of its estimate fell below the true $\alpha$ in two of three configurations (Table~\ref{tab:ranges} in Appendix~\ref{app:sim}). With few replicates the estimate is biased downwards even when the model holds (Section~\ref{sec:sim2}). We therefore use $\hat\alpha_{\max}$ to fix the amplitude of a predictor when a choice has to be made, and not as a confidence limit for $\alpha$.
\end{remark}

\begin{remark}[Different ranges]\label{rem:infill}
When $r_X\ne r_b$, the entries $\alpha\kb_{r_X}+B_{kl}\kb_{r_b}$ suggest that the model is generically identified without calibration data, except that for $B=c\one\one^\top$ the latent field and the shared bias can exchange roles. We have not derived conditions for a finite design. This information cannot be expected to accumulate as observations become dense in a fixed domain: under suitable conditions, parameter values that agree in the high-frequency behaviour of the spectral density give equivalent Gaussian measures \citep{bachoc2022}, and even for a single Mat\'ern field only the microergodic combination of variance and range is consistently estimable \citep{zhang2004}. In the simulations of Section~\ref{sec:sim2}, differences in range did not make estimation without calibration data work.
\end{remark}

\paragraph{Related identification problems.} In calibrating a computer model \citep{kennedy2001}, the discrepancy between model and reality is confounded with the parameters of interest unless prior knowledge about it is supplied \citep{brynjarsdottir2014}. Triple collocation and the three-cornered hat method estimate the error variances of three measurement systems under independent errors \citep{gray1974,stoffelen1998,mccoll2014}; the problem is underdetermined once error cross-covariances are allowed, and extensions estimate a subset of them or choose one solution by a criterion \citep{premoli1993,gruber2016}. Proposition~\ref{prop:fiber} describes the whole set of solutions for spatial fields observed on different supports, and what it implies for prediction.

\section{What calibration data add}\label{sec:cal}

Section~\ref{sec:ident} left the amplitude of the field open. This section shows that calibration data determine it, if they have no spatial bias as assumed (Section~\ref{sec:calident}). Because everything then rests on this assumption, we ask how far it can be checked (Section~\ref{sec:check}) and what a wrong decision about it costs (Section~\ref{sec:hedge}).

\subsection{Calibration data identify the model}\label{sec:calident}

Calibration data show the variation of the field without a bias, so their own covariances give the variance and the range of the field. Once these are known, what remains of the covariances between the sources is due to the biases. To state this, we keep the covariance functions \eqref{eq:icm}, now with any ranges $r_X$ and $r_b$. The data of a replicate are $D=(Y,J)$, $\tau_J$ is added to $\theta$, and by \eqref{eq:cal}
\[
\mathrm{Cov}(J_j,Y_{k,i})=\alpha\kb_{r_X}(s_j,A_{k,i})+M,\qquad
\mathrm{Cov}(J_j,J_{j'})=\alpha C(s_j-s_{j'};r_X)+\mathbf 1\{j=j'\}\tau_J^2+M .
\]

\begin{proposition}[Calibration data]\label{prop:cal}
Assume that every source has at least two observations, (C1) the calibration locations include pairs at two distinct positive distances, and (C2) if $B\ne0$, some source $k$ with $B_{kk}>0$ has point observations at two distinct positive distances. Then $\theta$ is identified, except for $r_b$ when $B=0$, in which case the distribution does not depend on $r_b$. No condition on $r_X$ and $r_b$ is needed, and the other sources may have any supports. The case in which every biased source has only areal observations is not covered.
\end{proposition}
The proof is in Appendix~\ref{app:proof}.

The conditions on the design are mild. A few calibration points at different distances from each other are enough for (C1), and one biased source with point observations is enough for (C2). Unlike Proposition~\ref{prop:fiber}, the result does not need a common range.

The proposition concerns identification, for which the calibration data alone give the variance of the field. In estimation the sources contribute as well, through their covariances with the calibration data. Calibration data have two further uses. They supply a level, their own, so that $a_J+X(s)$ can be predicted, as in the application. And they are the only observations without a spatial bias under the model, so that predictors can be compared on them (Section~\ref{sec:stack}).

If the calibration data do have a spatial bias, the proposition does not apply: the variance of this bias is then attributed to the field.

\subsection{Can a data set be used as calibration data?}\label{sec:check}

Suppose that a data set $J$, such as a reference network, is a candidate for calibration data. Can the data show whether it has a spatial bias? They can in part. A bias of $J$ leaves a trace unless all data sets share it, because $J$ then covaries less with some source than it varies itself. A bias that all data sets share leaves none. We state this precisely and then describe how we check a candidate in practice.

\paragraph{What the data can show.} We do not assume that $J$ is free of bias, but treat it as source $K+1$ with a bias field of its own,
\[
J_{t,j}=a_{t,J}+X_t(s_j)+u_{t,J}(s_j)+\eta_{t,j},
\]
and ask whether this field is zero. Let $\tilde B$ be the $(K+1)\times(K+1)$ covariance matrix of the biases $(u_1,\dots,u_K,u_J)$ in \eqref{eq:icm}, and let $\tilde G=\tilde B+\alpha\one\one^\top$. If $J$ has no bias, row and column $J$ of $\tilde B$ are zero, and all entries in row $J$ of $\tilde G$ are equal to $\alpha$: $J$ then covaries with every source exactly as much as it varies itself. This can be compared with the data.

\begin{proposition}[Calibration data as a restriction]\label{prop:check}
Suppose $r_X=r_b$ and that $\tilde G\succ0$ is identified as in Proposition~\ref{prop:fiber}(d).
\begin{enumerate}
\item[(a)] If $J$ is calibration data, then $\tilde G_{Jk}=\tilde G_{JJ}$ for $k=1,\dots,K$: row $J$ of $\tilde G$ is constant. These are $K$ equality restrictions on an identified matrix.
\item[(b)] Conversely, if row $J$ of $\tilde G$ is constant with value $c$, then $c=\alpha_{\max}(\tilde G)$ and the compatible parameters are $\alpha'\in(0,c]$ with $\tilde B'=\tilde B_0+(c-\alpha')\one\one^\top$, where row and column $J$ of $\tilde B_0$ are zero. The data are then distributed as under a model in which $J$ is calibration data ($\alpha'=c$), and equally as under models in which all $K+1$ data sets share a bias component of variance $c-\alpha'>0$.
\item[(c)] In general $d_J:=\tilde G_{JJ}-\alpha_{\max}(\tilde G)=\tilde B_{JJ}-\tilde\delta^*\ge0$, where $\tilde\delta^*=\min_{\one^\top v=1}v^\top\tilde Bv$, and $d_J=0$ if and only if row $J$ of $\tilde G$ is constant.
\end{enumerate}
\end{proposition}

The proof is in Appendix~\ref{app:proof}. If the restriction in (a) fails, $J$ deviates from what all data sets have in common, and $d_J$ is the size of the deviation. More precisely, with $\tilde v^*=\alpha_{\max}(\tilde G)\tilde G^{-1}\one$, $d_J$ is the variance of $u_J-\tilde v^{*\top}u$, the difference between the bias of $J$ and the combination of all biases that has the smallest variance. This does not mean that no source shares the deviation. Some sources may share it in part; what is excluded is that all of them share it in full. If the restriction holds, (b) says that this does not prove $J$ to be free of bias. The data show at most that $J$ has no bias beyond what all data sets share; the target of the analysis is then the latent field plus that common bias.

\begin{remark}[Two readings of a deviation]\label{rem:readings}
A deviation $d_J>0$ says that $J$ contains a spatial component that at least one source does not share, or not in full. There are two readings. The component can be a bias of $J$; the field of interest is then $X$. Or it can be a part of the truth that sources miss, for example variation at scales that gridded products do not resolve; the field of interest is then $X+u_J$, the field that $J$ measures. In the second reading $J$ is free of bias, and what fails is the assumption that the source biases are independent of the latent field. The two readings give the same covariance of the data and cannot be told apart, but they have different targets and therefore different best predictors (Section~\ref{sec:hedge}). The choice between them is a choice of what is to be predicted. It has to be made from the purpose of the analysis and from knowledge of how the data were produced.
\end{remark}

\paragraph{Testing and measuring the deviation.} The restriction can be tested by a likelihood ratio between the model in which $J$ is a source and the model in which it is calibration data, both fitted to all replicates with the bias structure in common (Section~\ref{sec:share}). For $r_X=r_b$ it consists of $K$ equalities, and with many independent replicates twice the difference in log likelihood can be compared with $\chi^2_K$. When the ranges are separate parameters, the restriction lies on the boundary of the parameter space, and this reference distribution need not apply. Parameters that are specific to a replicate, as in Section~\ref{sec:share}, are a further departure from the standard conditions. In an application the reference distribution can be examined by simulating from the fitted model in which $J$ is calibration data. If a part of $u_{t,J}$ persists over replicates, the replicates are not independent and the test can reject too often. It should then be applied to deviations from the mean over replicates at each location, and it concerns only the bias that varies between replicates (Section~\ref{sec:sim3}).

We do not think that the decision should rest on the test. A real data set will hardly satisfy the restriction exactly, and the test can be expected to reject once there are enough replicates. What matters is how large the deviation is and what it changes.

\paragraph{Prediction without the assumption.} If $J$ is not used as calibration data, it is still a source, and the fit in which it has a bias field gives a predictor for each reading. For the target $X$, the \emph{unrestricted predictor} takes the upper end of the interval as in Section~\ref{sec:solutions}, since the amplitude is then open:
\[
\hat Z_U=\hat\alpha_{\max}H\,\kb_{\hat r}(g,\cdot)\,\widehat{\mathrm{Cov}}(Y,J)^{-1}(Y,J),\qquad \hat\alpha_{\max}=(\one^\top\hat{\tilde G}^{-1}\one)^{-1}.
\]
It replaces the assumption that $J$ has no spatial bias by the weaker one that some combination of all data sets is nearly free of bias, that is, that $\tilde\delta^*$ is small. Its amplitude is too large by the factor $1+\tilde\delta^*/\alpha$, and it does not determine the level. For the target $X+u_J$ the amplitude is not open, because $J$ measures this field. The best predictor weights each data set by its covariance with $J$, and we call it the \emph{predictor with a field for $J$}; for a common kernel it is $P_J$ of Section~\ref{sec:hedge}.

\paragraph{The check in practice.} We proceed in three steps, which are those of Figure~\ref{fig:workflow}.
\begin{enumerate}
\item Fit the model with $J$ as source $K+1$, and report $\hat d_J$ and its share $\hat d_J/\hat{\tilde G}_{JJ}$ of the spatial variance of $J$.
\item Fit the model with $J$ as calibration data, and report how $\hat\alpha$ and the predictions change (Section~\ref{sec:hedge}).
\item If the changes are small for the purpose at hand, use $J$ as calibration data. If they are not, decide what is to be predicted (Remark~\ref{rem:readings}): use the unrestricted predictor for $X$ and the predictor with a field for $J$ for $X+u_J$.
\end{enumerate}
We do not give a general threshold for a small deviation; Section~\ref{sec:sim5} shows the consequences of deviations of different sizes in one design.

\subsection{The cost of the wrong reading}\label{sec:hedge}

The data cannot say which reading of Remark~\ref{rem:readings} is right, but they can say how much depends on it. If the predictors that belong to the two readings nearly agree, the choice does not matter; if they differ, their distance shows what a wrong choice costs. We derive this distance for the common-kernel model.

The two readings have different targets. If the component $u_J$ is a bias of $J$, the target is the field $X$. If it is a part of the truth, the target is $X+u_J$, the field that $J$ measures. Let $V=\mathrm{Cov}(D)$ be the covariance matrix of all data $D=(Y,J)$, and let $\kb_l(g)$ be the matrix of $\kb_r(g_i,A)$ over the supports $A$ of data set $l$, padded with zeros for the other data sets. Define
\[
P_J=H\sum_{l=1}^{K+1}\tilde G_{Jl}\,\kb_l(g)V^{-1}D,\qquad
\hat Z_U=\alpha_{\max}H\sum_{l=1}^{K+1}\kb_l(g)V^{-1}D .
\]
The first is the predictor with a field for $J$ and the second the unrestricted predictor. Both depend only on the data and on quantities that are identified.

\begin{proposition}[Cost of the wrong reading]\label{prop:hedge}
In the setting of Proposition~\ref{prop:check}, let $\Delta^2=E\|P_J-\hat Z_U\|^2$.
\begin{enumerate}
\item[(a)] If the target is $X+u_J$, $P_J$ is the best linear predictor of its centred values on the grid, and the mean squared error of $\hat Z_U$ is larger by $\Delta^2$.
\item[(b)] If the target is $X$, the best linear predictor is $(\alpha/\alpha_{\max})\hat Z_U$. If $\tilde\delta^*=0$, this is $\hat Z_U$, and the mean squared error of $P_J$ is larger by $\Delta^2$.
\item[(c)] If $J$ satisfies the restriction of Proposition~\ref{prop:check}(a), then $P_J=\hat Z_U$ and $\Delta^2=0$.
\end{enumerate}
\end{proposition}
The proof is in Appendix~\ref{app:proof}. The cost of using $\hat Z_U$ when the target is $X+u_J$ is thus $\Delta^2$, and it can be computed from a fit that does not decide between the readings. For the opposite mistake, using $P_J$ when the target is $X$, the cost is guaranteed to be the same if some combination of the data sets is free of bias ($\tilde\delta^*=0$); in general it is not identified. These statements are for a common kernel and known covariances, and for the two predictors before any combination with $J$ alone.

Using $J$ as calibration data is a third possibility. It assigns the whole spatial variation of $J$ to the field, apart from white noise, and is the right model only if there is no deviation. With a deviation it is not the best predictor under either reading, and $\Delta^2$ is not its cost. In our simulations its error lay between those of $P_J$ and $\hat Z_U$ once the deviation was not small (Section~\ref{sec:sim5}).

We report $\Delta^2$ together with $d_J$. The deviation $d_J$ describes the data set $J$; $\Delta^2$ describes what the deviation means for the prediction and is in the units of its mean squared error. If $\Delta^2$ is small for the purpose at hand, the choice between the readings can be left open. How to choose a predictor when $\Delta^2$ is large and nothing favours either reading is not pursued here.

\section{Estimation and prediction}\label{sec:est}

We now turn to the estimation of the latent field when calibration data are available. We use empirical Bayes: the latent field, the biases, the level and the offsets are integrated out, the covariance parameters are estimated by the mode of their posterior distribution, and the field is predicted given these estimates. We first describe this for one replicate (Section~\ref{sec:one}) and then for several replicates that share the structure of the biases (Section~\ref{sec:share}). Because the fusion model may be wrong, the result is combined with the prediction from the calibration data alone (Section~\ref{sec:stack}), and we study when this helps (Section~\ref{sec:combprop}). Section~\ref{sec:summary} summarises the procedure. Without calibration data the parameters are estimated in the same way with $m=0$, and the amplitude is set by $\hat\alpha_{\max}$ (Section~\ref{sec:solutions}).

\subsection{One replicate}\label{sec:one}

With one replicate the parameters $\theta$ are $\alpha$, $r_X$, $r_b$ and $B$ of \eqref{eq:icm} and the error standard deviations $\tau_1,\dots,\tau_K,\tau_J$. The matrix $B$ is unrestricted, and with few calibration points the correlations between the biases are poorly determined. We therefore use a prior for the correlation matrix $R$ of $B$, the LKJ distribution \citep{lkj2009}, whose density is proportional to $(\det R)^{\zeta-1}$. With $\zeta=2$ it shrinks the correlations mildly towards zero. The other parameters have no prior except for wide bounds on the logarithms of the variances, ranges and standard deviations, and $\theta$ is estimated by
\[
\hat\theta=\arg\max_\theta\{\ell(\theta;Y,J)+(\zeta-1)\log\det R\},
\]
where $\ell$ is the Gaussian log likelihood of $D=(Y,J)$ with the level and the offsets integrated out. This is a penalised marginal likelihood estimate; it can also be read as a posterior mode, but it does not depend on how $\theta$ is parametrised. The latent field is then predicted by its conditional mean at $\hat\theta$,
\[
\hat Z=H\,\mathrm{Cov}_{\hat\theta}\{X(g),D\}\,\mathrm{Cov}_{\hat\theta}(D)^{-1}D .
\]
In nine simulated data sets this predictor and the posterior mean from Markov chain Monte Carlo had similar errors (Appendix~\ref{app:sim}).

We call this predictor \emph{Full}. We compare it with \emph{Diag}, which is the same with a diagonal $B$, that is, with independent biases, and with the predictor from the calibration data alone (\emph{Cal.}\ in the tables), for which $(\alpha,r_X,\tau_J)$ are estimated by maximum likelihood.

In all computations $C$ is the Mat\'ern correlation function with smoothness $3/2$, $C(h;r)=(1+\sqrt3\|h\|/r)\exp(-\sqrt3\|h\|/r)$. We write $B=LL^\top$ with $L$ lower triangular and maximise with L-BFGS-B, using analytic gradients. Averages over regions are computed by quadrature, with $3\times3$ points per cell in the simulations.

\subsection{Sharing the bias structure across replicates}\label{sec:share}

One replicate often leaves $B$ poorly determined. If the field is observed repeatedly, for example on many days, the biases can be learned from all replicates, provided that they have something in common. We assume
\begin{equation}\label{eq:shared}
\mathcal K_t(s,s')=\alpha_t\,C(s-s';r_{X,t}),\qquad \mathcal B_{t,kl}(s,s')=c_tB_{kl}\,C(s-s';r_b).
\end{equation}
The latent field has its own variance and range in each replicate. The covariance matrix $B$ and the range $r_b$ of the biases and all error variances are common to the replicates, because they describe the sources and the instruments rather than the field. We write $\phi=(B,r_b,\tau_1,\dots,\tau_K,\tau_J)$ and call it the \emph{bias structure}.

\paragraph{The size of the biases.} The factor $c_t>0$ allows the biases to be larger in some replicates than in others, while the correlations between them and the ratios of their variances stay the same. In the application this was needed: the biases were larger on days with more spatial variability (Section~\ref{sec:appcheck}). We take the $c_t$ to be independent with $\log c_t\sim N(0,1)$. This prior allows the bias variances to change by a factor of about seven in either direction, and it fixes the scale of $B$, which is otherwise determined only together with that of the $c_t$: at the maximum of \eqref{eq:joint} the geometric mean of the $c_t$ is one. We do not model dependence over time. Each $c_t$ is informed by the data of its own replicate, and we do not predict future replicates.

\paragraph{Joint estimation.} Given the parameters, the replicates are independent. All parameters are estimated together by
\begin{equation}\label{eq:joint}
\max_{\phi,\{\alpha_t,r_{X,t},c_t\}}\ \sum_{t=1}^T\Bigl\{\ell_t(\alpha_t,r_{X,t},c_t,\phi)-\tfrac12(\log c_t)^2\Bigr\}+(\zeta-1)\log\det R,
\end{equation}
where $\ell_t$ is the log likelihood of replicate $t$ and the terms in $\log c_t$ come from the prior. Each replicate is then predicted with the resulting covariance; we call this predictor \emph{Full-S}. A replicate has three parameters of its own, instead of $4+K+K(K+1)/2$ when it is fitted separately. For the 73 days and three products of Section~\ref{sec:app} there are 230 parameters in total. Starting from the separate fits, one maximisation took a few minutes or less.

Appendices~\ref{app:sim} and~\ref{app:more} compare Full-S with two alternatives: the joint estimate with $c_t=1$, and a two-step approximation in which the bias structure is averaged over the separate fits.

\subsection{Combining with the calibration data alone}\label{sec:stack}

Fusion can be worse than the prediction from the calibration data alone, although it uses more data. This happens when the fusion model is wrong in a way that an unrestricted $B$ cannot repair, for example when the sources damp the field or when the biases are not stationary. It is usually not known in advance. We therefore compute both predictions and combine them, with a weight that shows which one predicts the calibration data better.

\paragraph{How fusion can be harmful.} If the model is correct and its parameters are known, the fused predictor is the best linear predictor and cannot be worse. A scalar example shows what a wrong model can do. All variables have mean zero, and all variances below are positive. Let $X$ have variance $\alpha$. The calibration datum is $J=X+\eta$ with $\mathrm{Var}(\eta)=\tau^2$, and there is one source $Y=\lambda X+u$ with $\mathrm{Var}(u)=\sigma^2$, where $X$, $\eta$ and $u$ are uncorrelated. The fusion model takes $\lambda=1$ and is otherwise correct. Then the predictor from the calibration datum alone is $\hat Z_J=\alpha J/(\alpha+\tau^2)$, and the fused predictor is $\hat Z_F=(J/\tau^2+Y/\sigma^2)/\Pi$ with $\Pi=1/\alpha+1/\tau^2+1/\sigma^2$.
\begin{proposition}[Misspecified coefficient]\label{prop:lambda}
In this example the mean squared errors of $\hat Z_J$ and $\hat Z_F$ are $a=\alpha\tau^2/(\alpha+\tau^2)$ and
\[
b=\frac1\Pi+\frac{(1-\lambda)\{2\sigma^2+\alpha(1-\lambda)\}}{\sigma^4\Pi^2},
\]
and fusion is harmful, $b>a$, if and only if $(1-\lambda)\{2\sigma^2+\alpha(1-\lambda)\}>\sigma^2+a$.
\end{proposition}
The proof is in Appendix~\ref{app:proof}. For sources that damp the field, $\lambda<1$, fusion is harmful when $1-\lambda$ exceeds the threshold $[\{\sigma^4+\alpha(\sigma^2+a)\}^{1/2}-\sigma^2]/\alpha$. With $\alpha=1$, $\tau^2=0.09$ and $\sigma^2=0.5$, for example, this is the case for $\lambda<0.59$. The threshold increases with $a$: the more accurate the calibration data alone, the smaller the error in the model that makes fusion harmful. This agrees with what we find in the application, where fusion was worse than the stations alone only with a dense network, although the error in the model there need not be a coefficient.

\paragraph{The combination.} Let $\hat Z_F$ be the fused predictor, Full-S or, for separate fits, Full, and let $\hat Z_J$ be the predictor from the calibration data alone. We use
\[
\hat Z_w=w\hat Z_F+(1-w)\hat Z_J,\qquad w\in[0,1].
\]
The weight is chosen by leave-one-out prediction of the calibration data. For candidate $c\in\{F,J\}$ let the leave-one-out residual $\rho_{c,tj}$ be $J_{t,j}$ minus its prediction from all other observations of replicate $t$. Then
\begin{equation}\label{eq:weight}
\hat w=\arg\min_{w\in[0,1]}\sum_{t=1}^T\sum_{j}\{w\rho_{F,tj}+(1-w)\rho_{J,tj}\}^2 ,
\end{equation}
which has a closed form. Combining predictors in this way goes back to \citet{breiman1996}, and stacking has been applied to geostatistical models by \citet{zhang2023stack}. Two choices need an explanation.

First, only the calibration data are predicted, and not the sources. A good prediction of a source would reward a model that reproduces its bias.

Second, one weight is used for all replicates. The calibration points of a single replicate are few, and a weight chosen from them is noisy. The weight describes the relative quality of the two predictors for a given network and set of sources, which can be expected to vary less between replicates than the fields themselves. With one replicate, \eqref{eq:weight} is used with $T=1$. In Appendix~\ref{app:sim} we also report weights for predictive densities instead of point predictions \citep{yao2018}.

\paragraph{Computing the residuals.} When the parameters are held at their estimates from all observations, the residuals follow without refitting. If $D_c$ is the vector of observations used by candidate $c$ in a replicate, $V_c$ its covariance matrix and $Q_c=V_c^{-1}$, then
\[
\rho_{cj}=\frac{(Q_cD_c)_j}{(Q_c)_{jj}}
\]
for the position $j$ of a calibration observation \citep[Section 5.4.2]{rasmussen2006}. We call these plug-in residuals. They tend to be too small, because the observation that is left out was used to estimate the parameters. The effect is larger the more parameters are estimated from the calibration points of a single replicate. For the calibration data alone all three parameters are, and we therefore use exact residuals, for which the parameters are estimated again without the observation; this is cheap. For Full-S most parameters are estimated from all replicates, and we use plug-in residuals. Section~\ref{sec:sens} shows that this difference in treatment hardly matters in the application.

\paragraph{What the combination does not protect against.} The weight is judged by the calibration data. The combination therefore protects against a fusion model that predicts these data badly, but not against calibration data that are themselves biased: a predictor that reproduces their bias is rewarded (Section~\ref{sec:sim5}).

\subsection{Properties of the combination}\label{sec:combprop}

Two questions arise about the combination. How good can it be if the weight is chosen in the best way? And how close does a weight learned from the data come to this?

\paragraph{The best weight.} Let $e_J$ and $e_F$ be the errors of $\hat Z_J$ and $\hat Z_F$ at a target, and let $a=E(e_J^2)$, $b=E(e_F^2)$ and $c=E(e_Je_F)$, where the expectation may include an average over targets and replicates. The mean squared error of $\hat Z_w$ is
\[
Q(w)=(1-w)^2a+w^2b+2w(1-w)c .
\]
\begin{proposition}[Best fixed weight]\label{prop:weight}
Suppose that $\nu=a+b-2c=E\{(e_F-e_J)^2\}>0$. The minimiser of $Q$ over $[0,1]$ is $w^*=\min[1,\max\{0,(a-c)/\nu\}]$. If $c<\min(a,b)$, then $0<w^*<1$ and
\[
Q(w^*)=\frac{ab-c^2}{\nu}<\min(a,b).
\]
If $c\ge b$ then $w^*=1$, and if $c\ge a$ then $w^*=0$.
\end{proposition}
The proof is in Appendix~\ref{app:proof}. With the best weight the combination is never worse than the better of the two predictors. It is better than both if their errors are not too strongly correlated. If $a$ and $b$ are positive and $\kappa=c/\sqrt{ab}$ is the uncentred correlation of the errors, the condition $c<\min(a,b)$ is
\[
\kappa<\min\bigl(\sqrt{a/b},\sqrt{b/a}\bigr),
\]
that is, the correlation has to be below the ratio of the smaller to the larger root mean squared error. If the two predictors are about equally good, almost any imperfect correlation is enough. If one is much better than the other, the errors have to be nearly uncorrelated, and otherwise the best weight simply selects the better predictor.

\paragraph{The learned weight.} The weight $\hat w$ of \eqref{eq:weight} minimises the leave-one-out error
\[
L_T(w)=\frac1T\sum_{t=1}^T\sum_j\{w\rho_{F,tj}+(1-w)\rho_{J,tj}\}^2,
\]
and we compare it with the weight $w_L$ that minimises the expectation $L(w)=E\{L_T(w)\}$ over $[0,1]$. Here $L(0)$ and $L(1)$ are the expected leave-one-out errors of the calibration data alone and of the fused predictor, and $L(\hat w)$ is the expected error when $\hat w$ is applied to new, independent replicates of the same kind. Write $z_{tj}=\rho_{F,tj}-\rho_{J,tj}$, $p_t=\sum_j\rho_{J,tj}z_{tj}$ and $q_t=\sum_jz_{tj}^2$, so that $L_T(w)$ is a quadratic function of $w$ with coefficients that are averages of $p_t$ and $q_t$, and let $\bar q=T^{-1}\sum_tE(q_t)$.

\begin{theorem}\label{thm:bound}
Suppose that the residuals $\{(\rho_{J,tj},\rho_{F,tj})_j\}$ of different replicates $t=1,\dots,T$ are independent and have finite fourth moments, and that $\bar q>0$. Let $v_p=T^{-1}\sum_t\mathrm{Var}(p_t)$ and $v_q=T^{-1}\sum_t\mathrm{Var}(q_t)$.
\begin{enumerate}
\item[(i)] For every $T$,
\[
E\{L(\hat w)\}\le L(w_L)+\frac{8(v_p+v_q)}{\bar q\,T}\le\min\{L(0),L(1)\}+\frac{8(v_p+v_q)}{\bar q\,T}.
\]
\item[(ii)] If the replicates are also identically distributed, then with $g_t=p_t+w_Lq_t$ and $v_g=\mathrm{Var}(g_t)$,
\[
\limsup_{T\to\infty}\,T\,[E\{L(\hat w)\}-L(w_L)]\le\frac{v_g}{\bar q},
\]
and the limit exists and equals $v_g/\bar q$ when $0<w_L<1$.
\end{enumerate}
\end{theorem}

The proof is in Appendix~\ref{app:proof}. With a weight learned from $T$ independent replicates, the combination is thus at most a term of order $1/T$ worse than the better of the two predictors, in terms of the expected leave-one-out error. This does not require that the fusion model is correct, nor does it matter how the data within a replicate depend on each other or how the parameters are estimated in each replicate. Results of this kind are known as oracle inequalities for cross-validated combinations \citep{vanderlaan2007}, and the theorem is an elementary instance; for regression, \citet{li2022} give a transfer learning procedure that is robust to auxiliary samples that are not informative.

\paragraph{What the theorem does not say.} It compares with the best single weight. If the best weight changes from replicate to replicate, weights chosen for each replicate could be better. It assumes independent replicates. If they are dependent but the autocovariances of $p_t$ and $q_t$ are uniformly summable, the order $1/T$ remains with another constant. For Full-S the bias structure is estimated from the same replicates as the weight, so that the residuals of different replicates are dependent. The theorem therefore does not cover Full-S as we use it; it would apply if the structure were estimated from other replicates. For Full-S we rely on the simulations and on cross-validation. Finally, the theorem concerns the leave-one-out error at the calibration points and not the error at the locations that are to be predicted.

\begin{remark}[Leave-one-out error and prediction error]\label{rem:loo}
The two errors are related as follows. Suppose that \eqref{eq:cal} holds and that nothing used to predict $J_{tj}$ depends on it, as for exact residuals. Then $\rho_{c,tj}=\varepsilon_{c,tj}+\eta_{tj}$, where $\varepsilon_{c,tj}$ is the error of candidate $c$ for $a_J+X_t(s_j)$ and is independent of the measurement error $\eta_{tj}$. Up to a constant, $L(w)$ is therefore the mean squared error of the combination at the calibration locations with one point removed. It can differ from the error $Q(w)$ at the targets, because one point fewer is used and because the calibration locations need not be representative. With $Q$ and $L$ on the same scale and without their constants,
\[
E\{Q(\hat w)\}-\min_{[0,1]}Q\le E\{L(\hat w)\}-L(w_L)+2\sup_{w\in[0,1]}|Q(w)-L(w)| .
\]
Theorem~\ref{thm:bound} controls the first difference on the right. The last term does not decrease with $T$. In the simulations it was small when the calibration points were spread over the whole region (Appendix~\ref{app:sim}), but not when they were confined to a part of it (Section~\ref{sec:sim4}). For plug-in residuals the decomposition holds only approximately (Appendix~\ref{app:more}).
\end{remark}

\subsection{Summary of the procedure}\label{sec:summary}

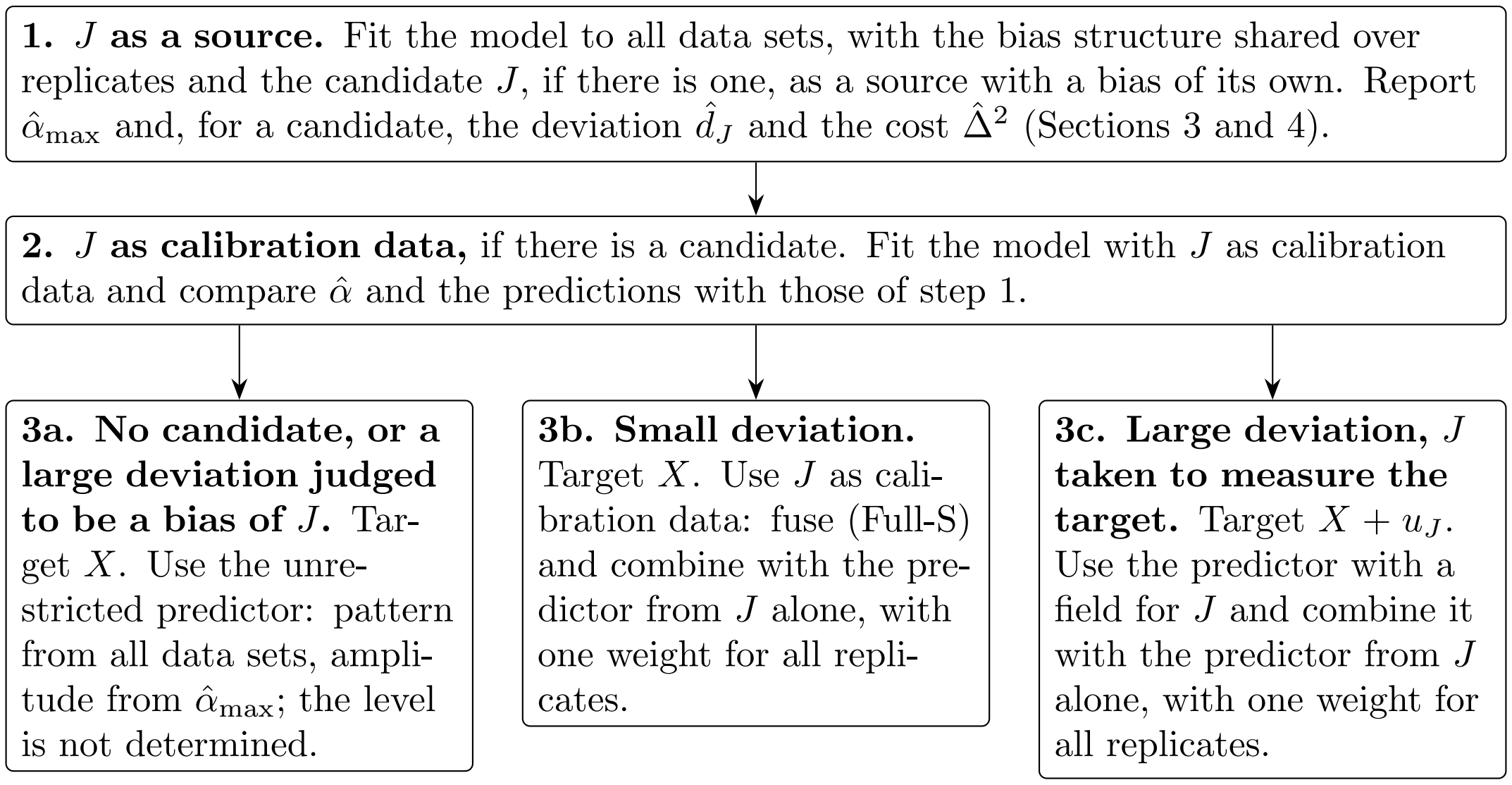
\begin{figure}[t]\centering\small
\begin{tikzpicture}[node distance=5mm and 9mm, box/.style={draw, rounded corners=2pt, align=left, text width=#1, inner sep=4pt}, box/.default=6.6cm, >={Stealth[length=2mm]}]
\node[box=13.8cm] (a) {\textbf{1. $J$ as a source.} Fit the model to all data sets, with the bias structure shared over replicates and the candidate $J$, if there is one, as a source with a bias of its own. Report $\hat\alpha_{\max}$ and, for a candidate, the deviation $\hat d_J$ and the cost $\hat\Delta^2$ (Sections~\ref{sec:ident} and~\ref{sec:cal}).};
\node[box=13.8cm, below=of a] (b) {\textbf{2. $J$ as calibration data,} if there is a candidate. Fit the model with $J$ as calibration data and compare $\hat\alpha$ and the predictions with those of step 1.};
\node[box=4.1cm, below=7mm of b.south west, anchor=north west] (c) {\textbf{3a. No candidate, or a large deviation judged to be a bias of $J$.} Target $X$. Use the unrestricted predictor: pattern from all data sets, amplitude from $\hat\alpha_{\max}$; the level is not determined.};
\node[box=4.1cm, below=7mm of b.south, anchor=north] (e) {\textbf{3b. Small deviation.} Target $X$. Use $J$ as calibration data: fuse (Full-S) and combine with the predictor from $J$ alone, with one weight for all replicates.};
\node[box=4.1cm, below=7mm of b.south east, anchor=north east] (d) {\textbf{3c. Large deviation, $J$ taken to measure the target.} Target $X+u_J$. Use the predictor with a field for $J$ and combine it with the predictor from $J$ alone, with one weight for all replicates.};
\draw[->] (a) -- (b); \draw[->] (b.south -| c.north) -- (c.north); \draw[->] (b.south -| e.north) -- (e.north); \draw[->] (b.south -| d.north) -- (d.north);
\end{tikzpicture}
\caption{Proposed workflow. When the deviation is not small, the choice between 3a and 3c is a choice of target and cannot be made from the data (Remark~\ref{rem:readings}); for a common kernel, the cost of a wrong choice between the two predictors, before the combination with $J$ alone, can be estimated (Proposition~\ref{prop:hedge}).}\label{fig:workflow}
\end{figure}

Figure~\ref{fig:workflow} puts the check of Section~\ref{sec:check} and the predictors of this section together. What is to be predicted follows from the purpose of the analysis and not from the check. The check shows whether the choice of the target matters. The first two steps examine the candidate $J$ for calibration data; without a candidate they reduce to the fit of the sources. The third depends on the outcome. If there is no candidate, or if the deviation is judged to be a bias of $J$, the field $X$ is predicted from the sources, with $J$ as one of them, and only its pattern is determined by the data. If the deviation is small, $J$ is used as calibration data. If it is large and the target is what $J$ measures, the predictor with a field for $J$ matches the target. In the last two cases the fused prediction is combined with the prediction from $J$ alone, with the weight of Section~\ref{sec:stack}. When the deviation is moderate, both predictors can be computed and compared by cross-validation at the calibration points, as we do in the application. We have not studied the workflow as an automatic rule that selects a branch from the data.

Fusion can go wrong for several reasons, and the procedure treats them differently. Correlated biases are allowed for by the unrestricted $B$. Estimation error, which is large when there are few calibration points, is reduced by sharing the bias structure over the replicates. The loss from other errors in the fusion model is limited by the combination. None of these protects against calibration data that are themselves biased. For this there is only the check, which is partial, and knowledge of how the data were produced.

\section{Simulation study}\label{sec:sim}

The results of Sections~\ref{sec:ident} and~\ref{sec:cal} are for known covariances. The simulations examine what remains of them when the parameters are estimated, and how the procedure of Section~\ref{sec:est} performs. We ask five questions.
\begin{enumerate}
\item What is lost by assuming independent biases, and does the unrestricted $B$ cost much when they are independent (Section~\ref{sec:sim1})?
\item What can be obtained from the sources alone (Section~\ref{sec:sim2})?
\item Does the check find a candidate that has a spatial bias (Section~\ref{sec:sim3})?
\item What happens if such a candidate is used as calibration data (Section~\ref{sec:sim5})?
\item What do the shared bias structure and the combination contribute, also when the fusion model is wrong or the calibration points are unevenly placed (Section~\ref{sec:sim4})?
\end{enumerate}

\subsection{Design}

There are three sources and $m$ calibration points. We use two kinds of layouts, which differ in whether a source covers the region in part or as a whole.

\paragraph{Partial-coverage layouts.} In the basic layouts the region is the unit square, and each source covers a fixed part of it (Figure~\ref{fig:design} in Appendix~\ref{app:sim}). Source 1 has 100 points in the left three quarters, $[0,0.75]\times[0,1]$, and source 2 has 100 points in the right three quarters, $[0.25,1]\times[0,1]$. Source 3 consists of averages over 50 cells of size $0.1\times0.1$ that cover the horizontal band $[0,1]\times[0.25,0.75]$. All three sources are thus available only in the central quarter of the region, and some parts are covered by a single source. Within its part, the points of sources 1 and 2 are placed at random with uniform density, and so are the calibration points in the whole region. We draw the positions three times and call the results layouts 1--3. The main comparisons (Sections~\ref{sec:sim1} and~\ref{sec:sim4}) use all three, and the other experiments use layout~1. The number of calibration points is $m=20$ unless stated otherwise; the main comparisons are also made with $m=10$ and $m=50$, in Section~\ref{sec:sim1} for layout~1 only.

\paragraph{Application layout.} In the application every product covers the whole region on a regular grid. Section~\ref{sec:sim4} therefore also uses the actual positions of the product cells and of the 19 stations in Alabama. The region is then a rectangle, and distances are divided by its longer side.

In both kinds of layouts the calibration points are spread over the whole region. Section~\ref{sec:sim4} also considers what happens when they are confined to a part of it.

\paragraph{Parameters.} The latent field has variance $\alpha=1$, and all ranges are $r_X=r_b=0.3$. The error standard deviations are $\tau_k=0.2$ and $\tau_J=0.3$. The calibration data have the offset $a_J=1$, which is treated as unknown, and the prior variance of the offsets is $P=4$. Six covariance matrices of the biases, BC1--BC6, range from independent to strongly shared biases (Table~\ref{tab:models} in Appendix~\ref{app:sim}), with bias variances between $0.25$ and $2$ times the variance of the field. The biases are independent in BC1. In BC2 only sources 2 and 3 share a bias, and in BC3 a weak correlation with source 1 is added. In BC4 and BC5 all sources share their biases to a moderate degree, with correlations of 0.5--0.7, and in BC6 strongly, with correlations of 0.9. The bias covariance is the same in all replicates, $c_t=1$. The $c_t$ are estimated only in Section~\ref{sec:sim4}, as in the application; elsewhere the fitted models have $c_t=1$ as well.

\paragraph{Evaluation.} For each setting we draw the latent field, the biases and the data jointly and estimate the parameters anew for every data set. The error of a predictor is its mean squared error (MSE) for the centred field over a grid of $11\times11$ points that covers the region up to a margin of 5\% at each side, averaged over data sets. We compare it with that of the \emph{oracle}, the best linear predictor under the true covariance, and in Section~\ref{sec:sim4}, where not all models have such an oracle, with that of the calibration data alone.

\subsection{Independent against unrestricted bias covariance}\label{sec:sim1}

We first consider single replicates and compare Full, with an unrestricted $B$, and Diag, which assumes independent biases. As a simple alternative we include \emph{S1+cal}, which uses only source 1 and the calibration data and so avoids the question of dependence. There are $m=20$ calibration points and 600 data sets per bias covariance, 200 in each of three layouts (Table~\ref{tab:main}).

\begin{table}[t]\centering\small
\caption{Independent against unrestricted bias covariance: mean squared error, $m=20$, the three partial-coverage layouts with 200 data sets each. ``best'' is the better of Diag and S1+cal; the last column is the paired difference with its standard error.}\label{tab:main}
\begin{tabular}{lcccccc}
\toprule
Model & Diag & Full & S1+cal & Oracle & Full/best & Full$-$best (SE) \\
\midrule
BC1 & 0.082 & 0.085 & 0.137 & 0.072 & 1.04 & +0.0033 (0.0006) \\
BC2 & 0.122 & 0.116 & 0.137 & 0.099 & 0.95 & -0.0058 (0.0012) \\
BC3 & 0.160 & 0.131 & 0.163 & 0.109 & 0.82 & -0.0290 (0.0029) \\
BC4 & 0.167 & 0.138 & 0.163 & 0.113 & 0.85 & -0.0246 (0.0019) \\
BC5 & 0.179 & 0.145 & 0.167 & 0.122 & 0.87 & -0.0221 (0.0019) \\
BC6 & 0.527 & 0.183 & 0.192 & 0.147 & 0.96 & -0.0086 (0.0025) \\
\bottomrule
\end{tabular}
\end{table}

\paragraph{Comparison.} When the biases are independent (BC1), the unrestricted $B$ costs little: Full had an error 4\% larger than Diag. When they are correlated (BC2--BC6), Full was better than both alternatives, by 4.5--18\% compared with the better one. Diag deteriorated as the biases became more strongly shared. In BC4 it was no better than S1+cal (MSE $0.167$ against $0.163$, difference $0.0045$, SE $0.0031$), in BC5 it was worse, and in BC6 its error was 3.6 times that of the oracle, against 1.25 times for Full. The pattern was the same in each layout.

\begin{figure}[t]\centering
\includegraphics[width=\textwidth]{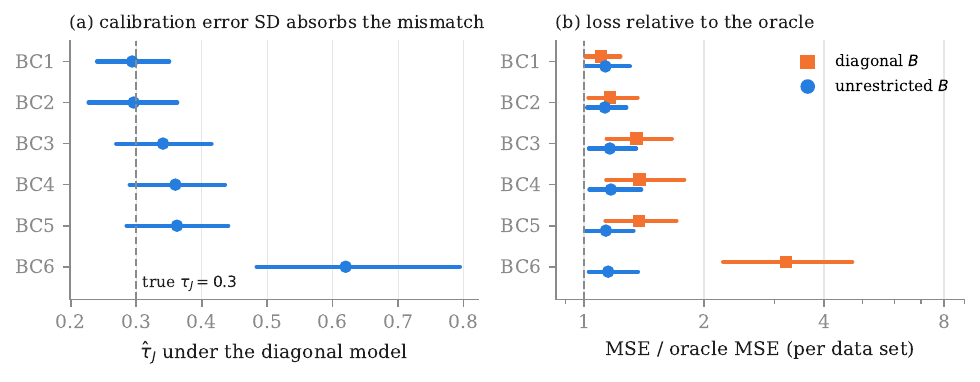}
\caption{(a) Estimated calibration error SD under the diagonal model (median and interquartile range over 600 data sets). (b) Ratio of the mean squared error to that of the oracle for each data set (median and interquartile range).}\label{fig:mechanism}
\end{figure}

\paragraph{Why Diag fails.} With a diagonal $B$, everything that the sources have in common has to be the latent field. If the sources share a bias, they agree with each other more than with the calibration data. The model can explain this by a larger error of the calibration data, which then receive less weight, and a part of the shared bias is predicted as the field. Figure~\ref{fig:mechanism} shows this for BC6, where the median estimate of $\tau_J$ was $0.62$ for a true value of $0.30$. In BC3--BC5 the effect was small ($0.34$--$0.36$).

\paragraph{Number of calibration points.} In layout 1 we varied $m$ (100 data sets for $m=10$ and $50$, 200 for $m=20$; Table~\ref{tab:mcal} in Appendix~\ref{app:sim}). The error of Full was 1.31--1.61 times that of the oracle at $m=10$ and 1.07--1.11 times at $m=50$. With few calibration points it sometimes failed: its error was more than twice that of the oracle in 7--21\% of data sets at $m=10$, in 2--5\% at $m=20$ and in none at $m=50$. In the cases that we examined, the estimate had a higher posterior density than the true parameter, so that the failures reflect ambiguous data and not the optimisation (Appendix~\ref{app:sim}).

An intermediate model, in which all sources share one bias equally and which has fewer parameters than the unrestricted $B$, was not more stable with few calibration points, and it was clearly worse when only some of the sources shared a bias (Appendix~\ref{app:sim}).

\paragraph{Different ranges.} When the range of the biases was shorter or longer than that of the field ($r_b=0.1$ or $0.6$, estimated separately), Full remained close to its performance with equal ranges (1.22 and 1.27 times the oracle, against 1.20; Table~\ref{tab:violate} in Appendix~\ref{app:sim}).

\subsection{Without calibration data}\label{sec:sim2}

Proposition~\ref{prop:fiber} says that the sources determine the pattern of the prediction and an upper bound for its amplitude. To see how well these can be estimated we remove the calibration data and fit the common-kernel model jointly to $T=1$, $5$ or $20$ replicates (300, 200 and 100 groups of replicates). The prediction uses the amplitude $\hat\alpha_{\max}$. We compare it with the oracle without calibration data, which knows all parameters including $\alpha$, in two ways: directly, and after multiplying the prediction by the scalar that minimises its error. The second comparison removes the amplitude and judges the pattern alone (Table~\ref{tab:nocalT} in Appendix~\ref{app:sim}).

\paragraph{The pattern.} After rescaling, the error was 1.06--1.56 times that of the oracle with a single replicate, at most 1.07 times with five and at most 1.02 times with twenty. In this design five replicates were thus enough to come close to the best possible pattern.

\paragraph{The amplitude.} The upper bound was estimated well with five replicates or more: the median of $\hat\alpha_{\max}$ was within 5\% of its true value for $T=5$ and within 3\% for $T=20$. With a single replicate it was unreliable, with a median 14--35\% too small and values between 0 and 4.8 where the truth was 1.1--1.8. But a well-estimated upper bound is not the amplitude. Without rescaling the error was still 1.10--1.60 times that of the oracle for $T=20$, and in one group of 100 replicates 1.07--1.63 times. As the proposition says, more replicates do not remove this part of the error.

\paragraph{Compared with having calibration data.} The oracle used here has no calibration data either. On the same scale, the MSE of the prediction from the sources alone with $T=20$ was between $0.13$ (BC1) and $0.57$ (BC6). Full-S with 20 calibration points in the same layout had $0.08$--$0.17$ (Section~\ref{sec:sim4}), so that the errors without calibration data were 1.7--3.4 times as large. The 20 calibration points alone gave $0.28$. The sources alone were thus better than the calibration points alone when the biases were shared little (BC1 and BC2), and worse otherwise.

\paragraph{Other ways to fix the amplitude.} For a single replicate we also tried the two modifications of Section~\ref{sec:relax} that might identify the amplitude, a rank restriction on $B$ and different ranges for the field and the biases (Table~\ref{tab:nocal} in Appendix~\ref{app:sim}). Neither worked. With the rank restriction the error was 1.7--2.1 times that of the oracle even when the restriction was true, and not clearly smaller than without it. With different ranges the error was 1.51--1.56 times that of the oracle, against 1.36 times with equal ranges.

\subsection{Checking a candidate for calibration data}\label{sec:sim3}

If the candidate $J$ has a spatial bias, does the check of Section~\ref{sec:check} find it? In short, a bias that only $J$ has was found in most cases, whereas a bias correlated with those of the sources was often missed. What a missed bias does to the prediction is the subject of Section~\ref{sec:sim5}.

The $m=20$ points of $J$ are generated either as calibration data or with a spatial bias of variance $0.25$. This bias is either independent of the biases of the sources or correlated with each of them (correlation $0.6$). For $T=5$ and $T=20$ replicates we compare the model with $J$ as a source and the model with $J$ as calibration data by the likelihood ratio test at the 5\% level (Table~\ref{tab:caltest}).

\begin{table}[t]\centering\small
\caption{Check of whether $J$ is calibration data (layout 1, $m=20$; 200 groups of $T$ replicates in the upper part and 50 in the lower): rejection rate of the likelihood ratio test at the nominal 5\% level, the estimated deviation $\hat d_J$, and the estimate of $\alpha$ (true value 1) when $J$ is used as calibration data.}\label{tab:caltest}
\begin{tabular}{llccccc}
\toprule
 & & & \multicolumn{2}{c}{rejection rate} & median $\hat d_J$ & median $\hat\alpha$ \\
\cmidrule(lr){4-5}
Sources & Bias field of $J$ & $d_J$ & $T=5$ & $T=20$ & ($T=20$) & under $H_0$ ($T=20$) \\
\midrule
BC1 & none & 0.000 & 0.04 & 0.04 & 0.015 & 1.01 \\
BC3 & none & 0.000 & 0.05 & 0.06 & 0.017 & 0.99 \\
BC5 & none & 0.000 & 0.07 & 0.02 & 0.016 & 1.00 \\
\midrule
BC3 & correlated with sources & 0.008 & 0.14 & 0.18 & 0.031 & 1.23 \\
BC5 & correlated with sources & 0.037 & 0.24 & 0.56 & 0.047 & 1.24 \\
BC5 & independent of sources & 0.086 & 0.38 & 0.88 & 0.106 & 1.09 \\
\bottomrule
\end{tabular}

\end{table}

\paragraph{$J$ is calibration data.} The test rejected in 4--7.5\% of groups for $T=5$ and in 2--5.5\% for $T=20$ (standard error about 1.5 points), compatible with the nominal level. The estimate $\hat d_J$, whose true value is zero, had medians of 0.07--0.08 for $T=5$ and 0.015--0.017 for $T=20$. A small positive value is therefore no sign of a bias when there are few replicates.

\paragraph{$J$ has a bias.} An independent bias was detected in 88\% of groups for $T=20$. A bias of the same variance that was correlated with those of the sources was much harder to detect: the rejection rates were 56\% for BC5 and 18\% for BC3. (These rates are from 50 groups and have standard errors of 5--7 points.) The reason is Proposition~\ref{prop:check}(b). Such a bias lies mostly in the part that all data sets share, and only the remainder, $d_J=0.037$ and $0.008$, can be seen. It was not harmless, however, since using $J$ as calibration data overestimated $\alpha$ by about a quarter. Passing the check is not evidence that $J$ is free of bias. With more replicates smaller deviations are found; in the application, with 73 days, the deviation was clear in both regions (Section~\ref{sec:appcheck}).

\paragraph{Persistent bias.} The test assumes independent replicates. In a simpler layout with point sources only, we let half of the variance of the source biases persist over the replicates while $J$ had no bias. The test then rejected in 17--26\% of groups. Applied to deviations from the means over replicates at each location, it rejected in 4\% for $T=72$ and in 9\% for $T=20$. The check then concerns only the bias that varies between replicates.

\subsection{A deviating data set used as calibration data}\label{sec:sim5}

What is lost if $J$ deviates and its status is judged wrongly? In short, the loss grows with the size of the deviation. In this design it was tolerable for a deviation of a few per cent of the spatial variance of $J$. Beyond about 10\% the best predictor was the one that belongs to the target, and using $J$ as calibration data was a compromise. The combination did not protect against a wrong choice.

We add to the $m=20$ points of $J$ a spatial component of variance $v$ between 0 and 1, independent of the biases of the sources, and consider the two readings of Remark~\ref{rem:readings}. In the first, the component is a bias of $J$ and the target is $X$. In the second, it is a part of the truth that the sources miss, and the target is $X$ plus the component. The data are the same; only the target differs. We compare fusion with $J$ as calibration data, its combination with the prediction from $J$ alone, and the two predictors of Section~\ref{sec:check} for which $J$ is a source: the unrestricted predictor, which aims at $X$, and the predictor with a field for $J$, which aims at $X+u_J$. The structure of the biases is shared over $T=20$ replicates. Figure~\ref{fig:miscal} shows the results for BC5, and Table~\ref{tab:miscal} in Appendix~\ref{app:sim} those for BC5 and BC1 (60 groups of replicates per setting).

\begin{figure}[t]\centering
\includegraphics[width=\textwidth]{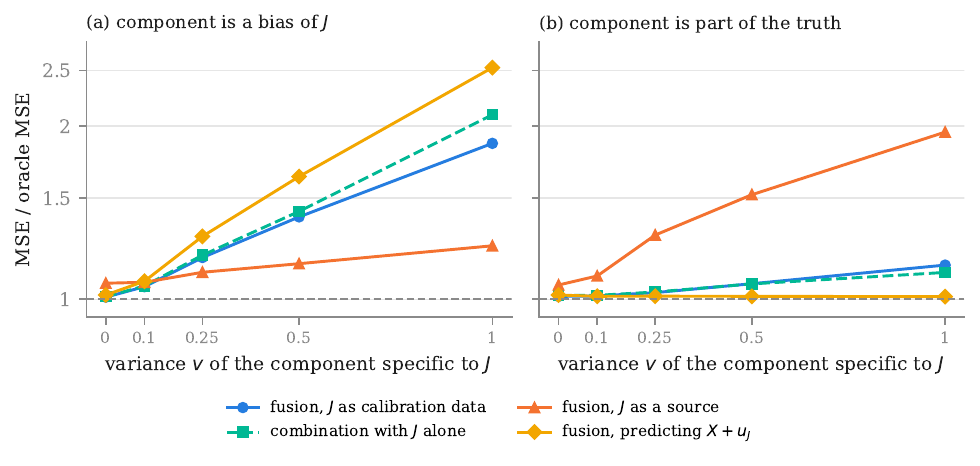}
\caption{A candidate $J$ with an additional spatial component of variance $v$, used as calibration data (BC5, layout 1, $m=20$, $T=20$). Ratios of mean squared error to that of the oracle for the target in question, on a logarithmic scale. Left: the component is a bias of $J$ and the target is $X$. Right: the component is part of the truth and the target is $X$ plus the component. The data have the same distribution in both panels; the first three series on the left are from a separate sample of data sets.}\label{fig:miscal}
\end{figure}

\paragraph{The component is a bias of $J$.} With $J$ as calibration data the prediction became worse as the deviation grew. Its error was 1.18--1.44 times that of the oracle when the deviation was 7--13\% of the spatial variance of $J$, and 1.9--2.8 times when it was 34--44\%. The combination did not help, and for the largest $v$ it was worse than fusion with $J$ as calibration data by 12\% and 22\%. This is what Section~\ref{sec:stack} leads one to expect: the weight is chosen on $J$ and moves towards the predictor that reproduces its bias. With $J$ as a source the error stayed within 1.07--1.24 times that of the oracle. The price was small: when $J$ had no bias, it was 6--11\% larger than with $J$ as calibration data. The predictor with a field for $J$ has the wrong target here and was the worst for $v\ge0.25$ (1.3--4.7 times the oracle).

\paragraph{The bias of $J$ is correlated with those of the sources.} This is the bias that the check often misses (Section~\ref{sec:sim3}). With variance $0.25$ and correlation $0.6$, as there, the error with $J$ as calibration data was 1.18 times that of the oracle for BC3 and 1.19 times for BC5 (60 groups each), against 1.01 times when $J$ had no bias, and the combination had the same error to within 0.01. With $J$ as a source it was 1.17 and 1.13 times. These are averages over all groups. For BC5 the error with $J$ as a source was lower by 7\% of that of the oracle in the 30 groups in which the test rejected the restriction, and by 3\% in the other 30; for BC3 there was no clear difference in either set. Most of the loss was in the information itself: the error of the oracle, which knows the covariance of all biases, was itself about 1.7 times as large as without the bias. Fusion was still much better than $J$ alone (0.60 times the error).

\paragraph{The component is a part of the truth.} The ranking was reversed. With $J$ as calibration data, alone or in the combination, the error stayed within 1.01--1.24 times that of the oracle, and for $v=1$ the combination was the better of the two. The predictor with a field for $J$ was within 1.01--1.02 times the oracle for every $v$, alone and combined with the prediction from $J$ alone. This is what one expects when the model is correct: the data were generated with the covariance structure that this predictor assumes, and the result shows that the structure can be recovered, not that the predictor is robust. With the unrestricted predictor the component is discarded, and the error was 1.3--2.3 times that of the oracle for $v\ge0.25$.

\paragraph{What the size of the deviation tells.} The data cannot decide between the readings, but they show how large the deviation is. When it was 2--4\% of the spatial variance of $J$, the predictor that belongs to the wrong reading was 7--20\% above the oracle; at 7--13\% it was 29--70\% above, and at 34--44\% its error was two to five times that of the oracle. With $J$ as calibration data the loss was smaller under a wrong reading and larger under the right one. These values are for one layout and should not be read as general thresholds.

The cost $\Delta^2$ of Proposition~\ref{prop:hedge} was close to the realised one, although the proposition is for known covariances and the parameters were estimated here. In the sample in which both targets were evaluated, at $v=1$, the mean squared distance between the two predictors was $0.32$ for BC5 and $0.42$ for BC1. The unrestricted predictor had an excess error of $0.32$ and $0.40$ when the target was $X+u_J$. The predictor with a field for $J$ had an excess error of $0.28$ and $0.40$ when the target was $X$; the difference from the distance is larger for BC5, where all combinations of the data sets have a bias of variance at least $\tilde\delta^*=0.32$, than for BC1 ($\tilde\delta^*=0.11$).

\subsection{Shared structure and the combination}\label{sec:sim4}

What do the two parts of the procedure of Section~\ref{sec:est}, the shared bias structure and the combination, contribute when the calibration data are valid? In short, sharing the bias structure improved fusion in almost all settings. When the fusion model was wrong enough to make fusion harmful, sharing did not help, but the combination avoided the loss. Its weakness appeared when the calibration points were confined to a part of the region: the weight then suits that part only.

We compare Full, fitted to each data set, Full-S, which shares the bias structure and estimates the $c_t$, and the combinations of both with the calibration data alone. Groups of 20 data sets from the same model and layout play the role of replicates, and the bias structure of Full-S and the weight are shared within a group. There are 100 data sets, that is, five groups, per setting. In all settings the bias structure is the same in all replicates, as the method assumes, so the results show the gain when this holds.

\paragraph{Models outside the family.} Besides BC1--BC6 we generate data that the fusion model cannot represent. The sources are then
\[
Y_{k,i}=a_k+\frac{1}{|A_{k,i}|}\int_{A_{k,i}}\{\lambda X(s)+\sigma(s)u_k(s)+h_k(s)\}\,ds+\epsilon_{k,i},
\]
with $\lambda=1$, $\sigma\equiv1$ and $h_k\equiv0$ unless stated otherwise, and with $u$ as in BC1, or as in BC5 for the varying bias SD. There are five such models:
\begin{itemize}
\item the sources damp the field, $\lambda=0.3$ or $\lambda=0.5$ (two models);
\item the size of the bias varies in space, $\sigma(s)=0.3$ for $s_1<0.5$ and $1.5$ otherwise;
\item each source has a step, $h_k(s)=\delta_k\mathbf 1\{s_1+0.3s_2>0.65\}$ with $\delta=(2,1.5,-1)$;
\item each source has a local bump, $h_k(s)=\delta_k\exp\{-\|s-c\|^2/(2\cdot0.12^2)\}$ with $\delta=(3,3,-3)$ and $c=(0.6,0.5)$.
\end{itemize}
These models have no common oracle, and errors are therefore given relative to the calibration data alone. Table~\ref{tab:simshared} gives the results for layout~1.

\begin{table}[t]\centering\footnotesize\setlength{\tabcolsep}{3pt}
\caption{Ratios of mean squared error to that of the calibration data alone (layout 1, 100 data sets per cell, groups of 20 as replicates); values above 1 mean that fusion is harmful. F: Full, fitted to each data set; Fs: Full-S; C+F and C+Fs: combinations with the calibration data alone, with a weight shared within the group (plug-in residuals for C+F; exact residuals for the calibration data alone in C+Fs). In brackets: mean weight on Full-S.}\label{tab:simshared}
\begin{tabular}{lcccccccccccc}
\toprule
 & \multicolumn{4}{c}{$m=10$} & \multicolumn{4}{c}{$m=20$} & \multicolumn{4}{c}{$m=50$} \\
\cmidrule(lr){2-5}\cmidrule(lr){6-9}\cmidrule(lr){10-13}
Model & F & Fs & C+F & C+Fs & F & Fs & C+F & C+Fs & F & Fs & C+F & C+Fs \\
\midrule
BC1 & 0.24 & 0.20 & 0.24 & 0.20 (0.96) & 0.31 & 0.27 & 0.31 & 0.27 (0.98) & 0.53 & 0.49 & 0.53 & 0.49 (0.99) \\
BC2 & 0.34 & 0.28 & 0.34 & 0.29 (0.97) & 0.42 & 0.37 & 0.42 & 0.37 (0.99) & 0.62 & 0.58 & 0.62 & 0.58 (1.00) \\
BC3 & 0.43 & 0.36 & 0.41 & 0.36 (0.97) & 0.51 & 0.43 & 0.50 & 0.43 (0.99) & 0.67 & 0.63 & 0.67 & 0.63 (0.99) \\
BC4 & 0.46 & 0.38 & 0.43 & 0.38 (0.96) & 0.53 & 0.44 & 0.51 & 0.45 (0.99) & 0.69 & 0.65 & 0.68 & 0.65 (0.99) \\
BC5 & 0.47 & 0.40 & 0.44 & 0.40 (0.97) & 0.53 & 0.46 & 0.52 & 0.46 (0.99) & 0.70 & 0.66 & 0.69 & 0.65 (0.99) \\
BC6 & 0.74 & 0.55 & 0.63 & 0.54 (0.96) & 0.69 & 0.59 & 0.65 & 0.59 (1.00) & 0.79 & 0.75 & 0.78 & 0.75 (0.99) \\
\midrule
$\lambda=0.3$ & --- & --- & --- & --- & 1.43 & 1.47 & 0.95 & 0.94 (0.25) & 1.45 & 1.33 & 0.97 & 0.97 (0.32) \\
$\lambda=0.5$ & --- & --- & --- & --- & 0.90 & 0.88 & 0.80 & 0.77 (0.63) & 0.99 & 0.94 & 0.88 & 0.87 (0.69) \\
bias SD varies & --- & --- & --- & --- & 0.55 & 0.50 & 0.54 & 0.50 (0.95) & 0.68 & 0.65 & 0.69 & 0.66 (0.99) \\
step & --- & --- & --- & --- & 0.52 & 0.45 & 0.52 & 0.45 (1.00) & 0.63 & 0.59 & 0.63 & 0.59 (1.00) \\
bumps & --- & --- & --- & --- & 0.41 & 0.36 & 0.41 & 0.36 (1.00) & 0.56 & 0.53 & 0.56 & 0.53 (1.00) \\
\bottomrule
\end{tabular}

\end{table}

\paragraph{Sharing the bias structure.} Full-S was better than Full in 27 of the 28 settings, by 2--26\%. The gain was largest where a single data set says little about $B$, with few calibration points and strongly shared biases ($0.55$ against $0.74$ for BC6 at $m=10$). The exception was $\lambda=0.3$ at $m=20$, where Full-S was 2\% worse.

\paragraph{When fusion is harmful.} This was the case for $\lambda=0.3$, the situation of Proposition~\ref{prop:lambda}. Sharing the bias structure does not repair such a model: the error of Full-S was 1.33--1.47 times that of the calibration data alone. The combination gave Full-S a weight of 0.25--0.32 and was 3--6\% better than the calibration data alone. For $\lambda=0.5$ the combination was better than either predictor.

\paragraph{When fusion helps.} In all other settings the error of Full-S was 25--80\% smaller than that of the calibration data alone, also with the varying bias SD, the steps and the bumps. The combination then gave it nearly all the weight and was within 0.01 of it. Over all settings the combination was within 0.01 of the best fixed weight.

\paragraph{Layouts 2 and 3.} We repeated all settings in the other two partial-coverage layouts (Table~\ref{tab:layouts} in Appendix~\ref{app:sim}). Full-S was better than Full in 55 of 56 settings, by 2--25\%, the exception being again $\lambda=0.3$ at $m=20$, in layout 3. The combination was never more than 0.006 above the better of Full-S and the calibration data alone.

\paragraph{The application layout.} Here source 1 is formed by the 71 cells of ERA5, source 2 by the 74 cells of ERA5-Land and source 3 by the 70 cells of MERRA-2, the last as averages, and the 19 stations are the calibration points. The coordinates $s_1$ and $s_2$ in the models outside the family are scaled to $[0,1]$. The conclusions were the same (Table~\ref{tab:actual} in Appendix~\ref{app:sim}). Full-S was better than Full in all 11 settings, by 3--20\%. Fusion was harmful for $\lambda=0.3$ only, and there the combination was 6\% better than the calibration data alone. In no setting was the combination worse than the better of the two predictors by more than 0.001.

\paragraph{Calibration points in a part of the region.} In all these layouts the calibration points are spread over the whole region. We repeated the settings of layout 1 with $m=20$ and all calibration points in the left half of the region or in its lower left quarter (Table~\ref{tab:clust} in Appendix~\ref{app:sim}). Full-S was better than Full in 21 of the 22 settings. For BC1--BC6, the steps and the bumps its error was 0.17--0.54 times that of the calibration data alone, both over the whole region and in the part without calibration points, and the combination was within about 0.01 of it, as before.

The other models show a limitation. The weight is learned where the calibration points are, and the errors in the rest of the region are not seen. This is the difference between the error at the calibration points and the error at the targets, which Theorem~\ref{thm:bound} does not cover (Remark~\ref{rem:loo}). With an uneven network the weight should therefore be read as a statement about the surroundings of the calibration points. Over the whole region the combination was still better than the calibration data alone in all settings, but it was up to 30\% worse than Full-S, and up to 35\% in the part without calibration points. The weight can err in both directions.
\begin{itemize}
\item \emph{Too small a weight on fusion.} With $\lambda=0.3$ fusion was harmful near the calibration points but helped elsewhere, and with $\lambda=0.5$ it helped more elsewhere than near them. For $\lambda=0.5$ and the points in one quarter, for example, the combination had 0.66 times the error of the calibration data alone, and Full-S 0.51 times.
\item \emph{Too large a weight on fusion.} With the varying bias SD the points lie where the biases are small. With the points in the left half the weight on Full-S was 0.93, whereas 0.54 would have been best for the whole region. On the other side Full-S was worse than the calibration data alone (1.09 times the error), and the combination was about equal to them (0.97).
\end{itemize}

Appendix~\ref{app:sim} reports further results for single replicates: weights chosen for each data set, which were much less reliable than shared ones; weights for predictive densities; errors in subregions; and a numerical check of Theorem~\ref{thm:bound}, in which the bound in (i) always held but was conservative and the constant in (ii) was accurate.

\section{Application: daily maximum temperature in two regions}\label{sec:app}

We now apply the procedure to daily maximum temperature. Three gridded reanalysis products are the sources, and a small number of reference stations provide the calibration data. The quantity of interest is the temperature at places without a station. We ask four questions; the short answers are as follows.
\begin{itemize}
\item \emph{Can the stations be treated as calibration data?} Not in the strict sense: they deviate from what the products have in common, and the deviation is not small. The target is the temperature that a station would show (Section~\ref{sec:appcheck}).
\item \emph{Is fusion better than the stations alone?} It was with 5 or 8 training stations. With all of them, fusion fitted to each day was worse than the stations alone in both regions, and fusion with shared bias structure was not reliably better (Section~\ref{sec:apppred}).
\item \emph{Do the shared bias structure and the combination help?} Full-S was better than Full in all six cases, and the combination was never worse than the better of its two components by more than 1\% in root mean squared error. In Colorado, where the deviation is larger, the predictor with a field for the stations was better still (Section~\ref{sec:apppred}).
\item \emph{What can be done without the stations?} Fusion of the products predicted the spatial pattern better than their mean and than the best single product, but the level is then undetermined and the amplitude rests on modelling choices (Section~\ref{sec:nostation}).
\end{itemize}

\subsection{Data and model}\label{sec:appdata}

\begin{figure}[t]\centering
\includegraphics[width=\textwidth]{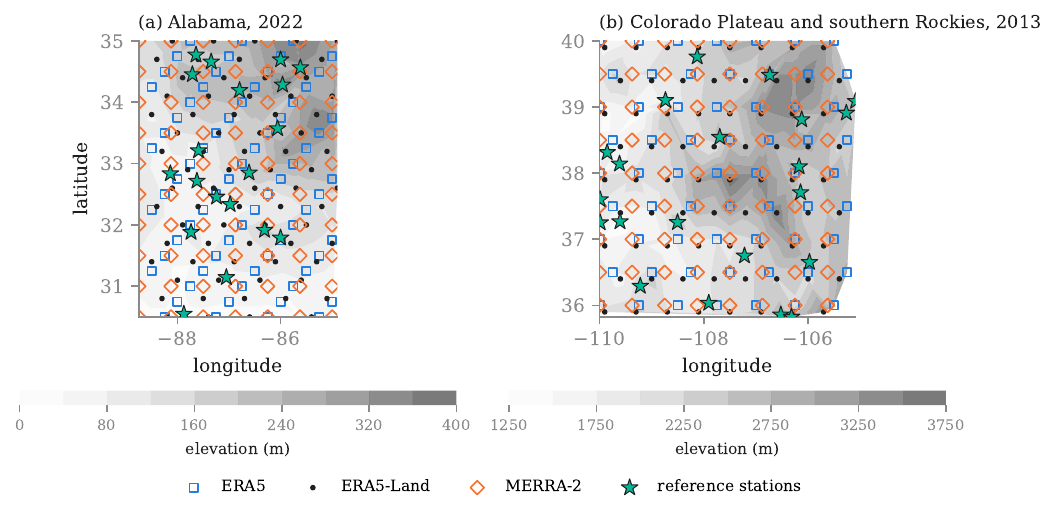}
\caption{The two regions of the application: the reference stations and the centres of the product cells used. Shading: elevation, interpolated from the grid elevations of the cells and the elevations of the stations.}\label{fig:regions}
\end{figure}

\paragraph{Regions.} We use two regions of about the same size with different climate and terrain (Figure~\ref{fig:regions}). The first is Alabama and its surroundings ($30.45$--$35.0^\circ$N, $88.5$--$84.9^\circ$W) in 2022, a humid region of low relief. The second is the Colorado Plateau and the southern Rocky Mountains ($35.8$--$40.0^\circ$N, $110.0$--$105.0^\circ$W) in 2013, with mountain ranges, high valleys and plateaus. We call them Alabama and Colorado.

\paragraph{Sources.} The three products are
\begin{itemize}
\item ERA5 \citep{hersbach2020} on its $0.25^\circ$ grid, with 71 cells in Alabama and 63 in Colorado;
\item ERA5-Land \citep{munoz2021} on its $0.1^\circ$ grid, with 74 and 72 cells;
\item MERRA-2 \citep{gelaro2017} on its $0.5^\circ\times0.625^\circ$ grid, with 70 and 72 cells.
\end{itemize}
For ERA5 and ERA5-Land we use regular subsets of the grids, to keep the number of observations manageable, and treat the values as values at the cell centres. MERRA-2 values are treated as cell averages, approximated by $2\times2$ quadrature. ERA5-Land is produced by re-running the land component of ERA5 with ERA5 forcing. The biases of these two products can therefore be expected to be correlated, whereas MERRA-2 comes from a different system. ERA5 and ERA5-Land were obtained from the Open-Meteo archive as daily maxima in local time, and MERRA-2 from NASA POWER as daily maxima in local solar time.

\paragraph{Stations.} The calibration data are quality-controlled daily maxima from GHCN-Daily \citep{menne2012}. In Alabama we use the 19 stations of the U.S.\ Climate Reference Network \citep{diamond2013} and its regional network \citep{easterling2012}, and in Colorado the 21 stations of the regional network. That network operated until May 2014, which is why we use 2013 there; 20 of the 21 stations reported on nearly every day and one on 174 days.

In both regions the stations are spread fairly evenly over the map, and the median distance from a station to its nearest neighbour is about 45\,km. They do not cover the range of elevations in Colorado, however. The stations lie between 1{,}338 and 2{,}657\,m, and about a quarter of the ERA5 and ERA5-Land cells are higher, up to 3{,}659\,m. In Alabama the stations cover almost the whole range.

\paragraph{Two reservations about the data.} First, the stations may not be independent of all products. Screen-level observations from surface stations are assimilated into the hourly 2\,m temperature of ERA5, and we could not determine whether the reference stations are among them. If they are, the comparison favours predictors that use ERA5 (Section~\ref{sec:sens}). Second, the products and the stations define the day slightly differently. This difference becomes part of the source bias.

\paragraph{Model.} The latent field $X_t(s)$ is the daily maximum 2\,m air temperature on day $t$. With $e(s)$ the elevation in km, we take
\[
X_t(s)=\beta_t+\gamma_t\,e(s)+\xi_t(s),
\]
and otherwise use the observation model of Section~\ref{sec:model} with the covariances \eqref{eq:shared}. For a source observation $e$ is the grid elevation of the product. Coordinates are in units of 100\,km from the centre of the region, and for each predictor the mean of the observations that it uses on that day is subtracted first and added again to the prediction. In cross-validation the held-out stations do not enter this mean. The coefficients $\beta_t$ and $\gamma_t$ and the offsets $a_k$ and $a_J$ are given independent normal priors on each day, with variance 100 for the coefficients and 25 for the offsets, and are integrated out.

We analyse every fifth day from 3 January, 73 days in all, as replicates. Full fits each day separately. Full-S shares the bias structure $(B,r_b,\tau)$ over the 73 days and estimates $(\alpha_t,r_{X,t},c_t)$ for each day, all jointly by \eqref{eq:joint}. The estimates are restricted to $e^{-6}\le\alpha_t\le e^5$ and to ranges between 5 and 2{,}000\,km. For some days the data hardly bound $\alpha_t$ and $r_{X,t}$, which can grow together with little effect on the covariances at short distances, and an estimate was at one of these limits on 10--13\% of the days in Alabama and on 28--37\% in Colorado. The predictions hardly depend on the limits (Appendix~\ref{app:more}).

\subsection{Are the stations calibration data?}\label{sec:appcheck}

Not in the strict sense. The stations deviate from what all data sets have in common, and the deviation is too large to be ignored. The data cannot say whether it is an error of the stations or variation of the temperature that the products miss. We therefore first state what is to be predicted, and then report the three steps of the check of Section~\ref{sec:check}.

\paragraph{Definition of the target.} The quantity to be predicted is the temperature at a point as a reference station would show it on average, without the measurement error. In the notation of Section~\ref{sec:check} this is $a_{t,J}+X_t(s)+u_{t,J}(s)$; for a centred field the offset drops out, and we write $X_t+u_{t,J}$ for short. The predictions are compared with held-out measurements, which contain the measurement error. This adds the same amount to the mean squared error of every predictor, if the error is independent of the data used, so that differences in mean squared error refer to the target. Values and ratios of the RMSE and the coverage of intervals refer to the measurements. Predicting what a station would measure at another place is a well-defined aim, whatever the origin of the deviation. We also find it plausible that a large part of the deviation is real variation of the temperature at scales that the products do not contain, in particular in complex terrain, but this cannot be shown with these data. If the target were a grid-cell average instead, this variation would be an error of the stations, and the conclusions could differ. The definition does not make the other assumptions of the fusion model true.

\paragraph{Comparison of the two models.} We compared the model with the stations as calibration data with the model in which they are a fourth source with a bias field, using all stations and a bias structure shared over the 73 days. The criterion was that of \eqref{eq:joint} without the penalty on the correlations, but with the prior of the $c_t$. A part of the difference between product and station at a location persists over days (after removal of the daily mean over the stations, 26--27\% of its variance in Alabama and 65--72\% in Colorado; Appendix~\ref{app:more}). We therefore used deviations from the 73-day mean at each cell and station. Twice the difference in the maximised criterion was 208 in Alabama and 466 in Colorado. With separate ranges the second model has four more parameters. The conditions for a $\chi^2$ approximation do not hold, because the restriction is on the boundary of the parameter space, some parameters are specific to a day, and the subtraction of the means makes the days dependent. We therefore simulated data from the fitted model with the stations as calibration data, with the same design and missing values, and repeated the subtraction of the means and both fits. In six such data sets for Alabama and seven for Colorado the statistic was between $0.1$ and $10$. In three of them for each region the random numbers that generate the fields had a correlation of $0.6$ between consecutive analysed days. The observed values are far outside this range. We use this comparison as a description and do not attach a significance level to it.

\paragraph{Size of the deviation.} The estimated variance of the bias field of the stations, on a day with median $\hat c_t$, was $0.56$ in Alabama and $2.11$ in Colorado (in $^\circ$C$^2$). In the model with a common kernel, in which $d_J$ is defined but which fits clearly worse (by 380--470 in the maximised criterion), the median over days of the share of $\hat d_{J,t}$ in the spatial variance of the stations was 26\% in Alabama and 55\% in Colorado. The following is not a division of this share but a result of the model with separate ranges. In that model the bias field of the stations is mostly not related to the biases of the products: these explain, by linear prediction with the estimated matrix $B$, 4\% of the variance of the bias field of the stations in Alabama and 22\% in Colorado. When the stations are used as calibration data, the component is absorbed by the station error: its estimated SD was then $0.61$ instead of $0.42^\circ$C in Alabama and $1.35$ instead of $0.73^\circ$C in Colorado.

\paragraph{Effect on the prediction.} The predictors that belong to the two readings, $P_J$ and $\hat Z_U$ of Proposition~\ref{prop:hedge}, differ, under the fitted model with a common kernel, by an expected root mean square over the cells of ERA5-Land and the days of $0.59^\circ$C in Alabama and $1.25^\circ$C in Colorado. Relative to the standard deviation of the spatial part of $\hat Z_U$ (without the elevation term) on the same day, this is a median of $0.50$ and $0.85$. The choice between the readings thus matters for the map in both regions, and more in Colorado. This agrees with Section~\ref{sec:sim5}, where a deviation of more than about 10\% of the spatial variance mattered.

\paragraph{Consequences.} For the target $X_t+u_{t,J}$ the deviation puts us in case 3c of Figure~\ref{fig:workflow}. We therefore compute two kinds of fused predictors.
\begin{itemize}
\item \emph{Full-S} uses the stations as calibration data. It treats the deviation as station noise and does not use it. This is an approximation, which may be sufficient when the deviation is moderate, and it is the procedure that we had developed first.
\item The \emph{predictor with a field for $J$} matches the target. The model is that of Section~\ref{sec:check} with separate ranges, and it is fitted like Full-S, with a $4\times4$ matrix $B$. It has more parameters that only the stations inform.
\end{itemize}
In neither case should the estimated variance of the latent field and the estimated bias covariance be read as properties of the products. The prediction errors and coverages below measure the performance for measurements at held-out stations. They cannot confirm that the stations are free of error.

\paragraph{The size of the biases changes from day to day.} The check also led us to the factors $c_t$ in \eqref{eq:shared}. We first used a bias covariance that is the same on every day, but the data contradicted it: days with more spatial variability also had larger biases. The biases were largest in summer in Alabama and in winter in Colorado. Appendix~\ref{app:more} gives the evidence. We have not checked whether the bias covariances of different days are otherwise proportional.

\subsection{Evaluation}\label{sec:appeval}

We measure how well the temperature is predicted at stations that are not used, and how this depends on the number of stations that are.

\paragraph{Cross-validation.} The stations are split into five groups, fixed across days. On each day the stations of one group are predicted from the sources and the calibration data at the other stations. This gives 1{,}375 station-days in Alabama and 1{,}485 in Colorado. The bias structure and the weight that are shared over days are computed for each group from the products and the other stations only.

\paragraph{Density of the network.} With all training stations, up to 16 stations in Alabama and 17 in Colorado are used for each prediction. To see what happens with a sparser network, we also keep only 5 or 8 of them, the same ones on every day.

\paragraph{Predictors.} We compare the calibration data alone, Full, Full-S, the predictor with a field for $J$ (``$J$ field'' in the tables), and the combinations of the last three with the calibration data alone. All combinations use exact leave-one-out residuals for the calibration data alone and plug-in residuals for fusion. To see what correlated biases contribute we add \emph{Diag-S}, which is Full-S with a diagonal $B$. As a standard method that also uses the products, we add regression kriging \citep{hengl2007} of the station data,
\[
J_t(s)=\beta_{t0}+\gamma_t\,e(s)+\textstyle\sum_k\beta_{tk}\tilde Y_{t,k}(s)+\xi_t(s)+\eta_t(s),
\]
where $\tilde Y_{t,k}(s)$ is product $k$ interpolated to $s$ by inverse-distance weighting of the four nearest cells, after subtraction of its mean over the cells of the day. The products enter here as covariates, either ERA5-Land alone or all three. The model is fitted to each day. The coefficients have normal priors with variance 100 and are integrated out, and the covariance parameters are estimated by maximum likelihood, as for the calibration data alone.

\paragraph{Measures and standard errors.} We report the root mean squared error (RMSE) of the predictive mean and the coverage of predictive intervals for the held-out values. Errors at a station are dependent across days. Standard errors therefore come from a bootstrap that resamples stations, each with all its days (4{,}000 resamples). With 19 and 21 stations they are themselves uncertain. They describe the variation between the stations of the network and not the choice of days, folds or subsets. We therefore also report how the main differences change when one station is left out of the evaluation.

\paragraph{Days used in developing the procedure.} The procedure was chosen after looking at errors on the 73 analysed days. We repeated the comparison, with everything estimated anew, on 73 other days: every fifth day from 5 January, at the same stations and with the same folds and subsets. These days are two days after the original ones, and an earlier version of the procedure had been applied to them. They show whether the results depend on the days, and are not an independent test.

\paragraph{Scope.} The errors are measured and the weights chosen at stations, so the results hold for the elevations at which there are stations. They need not hold for the high mountains in Colorado, where the elevation term of the mean has to be extrapolated.

\subsection{Prediction with the stations}\label{sec:apppred}

\begin{table}[t]\centering
\caption{Daily maximum temperature: root mean squared error ($^\circ$C), 73 days per region, five-fold cross-validation over 19 (Alabama) and 21 (Colorado) stations, with 5, 8 or all training stations in each fold. Cal.: calibration data alone; Full: fusion fitted to each day; Full-S: fusion with the bias structure shared over days; $J$ field: as Full-S, with a field for the stations; combinations with one weight for all days; RK: regression kriging with ERA5-Land. The smallest value in each row is in bold. Last columns: range over folds of the weights on Full-S and on the predictor with a field for $J$ in the combinations.}\label{tab:new73}
\footnotesize\setlength{\tabcolsep}{3pt}\begin{tabular}{llcccccccccc}
\toprule
 & Training & \multicolumn{4}{c}{alone} & \multicolumn{3}{c}{combined with Cal.} & & \multicolumn{2}{c}{weight on} \\
\cmidrule(lr){3-6}\cmidrule(lr){7-9}\cmidrule(lr){11-12}
Region & stations & Cal. & Full & Full-S & $J$ field & Full & Full-S & $J$ field & RK & Full-S & $J$ field \\
\midrule
Alabama & 5 & 1.243 & 1.038 & 1.008 & 1.011 & 1.020 & \textbf{0.994} & 1.008 & 1.290 & 0.78--0.96 & 0.90--1.00 \\
 & 8 & 1.095 & 0.986 & 0.958 & 0.939 & 0.937 & \textbf{0.920} & \textbf{0.920} & 1.061 & 0.62--0.92 & 0.68--0.95 \\
 & all & 0.820 & 0.866 & 0.841 & 0.810 & 0.773 & \textbf{0.766} & 0.769 & 0.810 & 0.45--0.58 & 0.51--0.69 \\
\midrule
Colorado & 5 & 2.655 & 1.911 & 1.870 & \textbf{1.807} & 1.913 & 1.880 & 1.828 & 2.904 & 0.91--1.00 & 0.90--1.00 \\
 & 8 & 2.278 & 1.933 & 1.866 & 1.785 & 1.938 & 1.870 & \textbf{1.774} & 2.440 & 0.81--1.00 & 0.79--1.00 \\
 & all & 1.743 & 1.782 & 1.627 & \textbf{1.471} & 1.686 & 1.576 & 1.472 & 1.819 & 0.58--0.77 & 0.71--0.95 \\
\bottomrule
\end{tabular}

\end{table}

The combination of Full-S with the calibration data alone had a lower error than the calibration data alone in all six cases. In Colorado the predictor with a field for $J$ was better than Full-S, alone and in combination; in Alabama the two combinations were about equal. Table~\ref{tab:new73} gives the errors, and Table~\ref{tab:new73d} in Appendix~\ref{app:more} differences in mean squared error with their standard errors.

\paragraph{Fusion and the stations alone.} Which of the two was better depended on the density of the network. With 5 or 8 stations fusion was better in both regions, by a large margin in Colorado, where the error of Full was $1.91$ and $1.93^\circ$C against $2.66$ and $2.28^\circ$C. With all training stations Full was worse than the stations alone in both regions, clearly in Alabama ($0.866$ against $0.820^\circ$C) and within the sampling error in Colorado ($1.782$ against $1.743^\circ$C). Full-S was then slightly worse in Alabama and better in Colorado, both by about one standard error.

\paragraph{Sharing the bias structure.} Full-S was better than Full in all six cases. The difference in mean squared error was two to five standard errors in Alabama. In Colorado it was larger but varied more between stations, and was between one and two standard errors. The sign did not change when any one station was left out. On the other days Full-S was better in five of the six cases (Table~\ref{tab:confirm} in Appendix~\ref{app:more}).

\paragraph{The combination.} The combination with Full-S reduced the mean squared error of the calibration data alone by two to four standard errors, and no single station was responsible for this. On the other days it was again better in all six cases, although with all stations by only about one standard error. In Alabama, and in Colorado with all stations, the combination was better than both of its components. In Colorado with 5 and 8 stations the calibration data alone were far worse than Full-S, the weight on Full-S was $0.81$--$1.00$, and the error of the combination was less than 1\% above that of Full-S. The combination with Full had a larger error than that with Full-S in all six cases.

\paragraph{A field for the stations.} In Colorado the combination with the predictor with a field for $J$ had an error of $1.83$, $1.77$ and $1.47^\circ$C, against $1.88$, $1.87$ and $1.58^\circ$C with Full-S. The differences in mean squared error are between 1.5 and 2.2 standard errors. On the other days they had the same sign and were larger, at 1.5 to 2.9 standard errors. In Alabama, where the deviation of the stations is smaller, the two combinations differed by at most $0.014^\circ$C on both sets of days. This is in line with Section~\ref{sec:sim5}, where the predictor that matches the target gained when the deviation was large. The two regions also differ in climate, terrain and year, so the comparison between them does not show that the size of the deviation is the reason.

\paragraph{The products as covariates.} Regression kriging with ERA5-Land was worse than the combination in all six cases. It was also worse than the stations alone in Colorado, and in Alabama with 5 stations. With all three products as covariates and all stations it was worse still ($0.915$ against $0.810^\circ$C in Alabama and $2.058$ against $1.819^\circ$C in Colorado).

\paragraph{Correlated biases.} Full estimated a correlation of $0.70$ (Alabama) and $0.84$ (Colorado) between the biases of ERA5 and ERA5-Land, and of about $0.13$ and zero between each of them and MERRA-2. This is what one expects from the way the products are made. Allowing for these correlations improved fusion itself: Diag-S had a larger error than Full-S in five of the six cases, for example $0.913$ against $0.841^\circ$C in Alabama and $1.767$ against $1.627^\circ$C in Colorado with all stations. After the combination with the calibration data alone little of this was left. The combinations with Diag-S and with Full-S had errors of $0.998$, $0.920$ and $0.766$ against $0.994$, $0.920$ and $0.766^\circ$C in Alabama, and of $1.838$, $1.867$ and $1.611$ against $1.880$, $1.870$ and $1.576^\circ$C in Colorado. In this application the combination thus compensated for most of the loss from the assumption of independent biases.

\subsection{Prediction intervals}\label{sec:appint}

This section is about Full-S and its combination with the calibration data alone. The coverage is for held-out measurements, and the intervals include the measurement error. The intervals of Full-S had about the nominal coverage without any correction, those of the combination were slightly too wide, and those of the calibration data alone were much too narrow.

For the combination we use the mixture of the two predictive distributions with weights $1-\hat w$ and $\hat w$. Its mean is $\hat Z_{\hat w}$. The distribution of the linear combination itself would require a model for the dependence between the errors of the two predictors, which the mixture does not need. Over the six cases the plug-in intervals with nominal coverage 90\% covered
\begin{itemize}
\item 71--83\% of the held-out values for the calibration data alone,
\item 89--91\% for Full-S,
\item 91--94\% for the combination.
\end{itemize}
Table~\ref{tab:coverage} in Appendix~\ref{app:more} gives all values, also for 95\%.

We examined two modifications, described in Appendix~\ref{app:more}. Rescaling the two predictive standard deviations with the leave-one-out residuals brought the coverage of the combination to 88--91\%, with intervals 7--15\% narrower. Accounting for the uncertainty in the covariance parameters changed the coverage of Full-S by less than one point and raised that of the combination to 92--95\%. The differences are small, and the plug-in intervals can be used here; they err on the side of being too wide. We have not examined the intervals of the predictor with a field for $J$.

\subsection{Prediction without the stations}\label{sec:nostation}

Without the stations, fusion of the three products still predicted the spatial pattern, and better than simpler uses of the products. In both regions its error for the pattern was also smaller than that of the calibration data alone with 5 or 8 stations. The level of the field cannot be obtained in this way, and the amplitude was right only because of modelling choices that the data do not confirm.

\paragraph{Design.} We fitted the model to the three products without any station and used the stations only for evaluation. Since the level is not determined, predictions and observations are centred by their mean over the stations on each day. As a measure of the amplitude we report the slope of the regression of the centred observations on the centred predictions. It is 1 when the amplitude is right and below 1 when the prediction varies too much. The ranges $r_X$ and $r_b$ are estimated separately. The amplitude is then fixed by the difference between the two ranges and by the LKJ penalty, and not by the data alone (Remark~\ref{rem:infill}).

We compare with single products and with their mean, taken at the cell nearest to the station. In the elevation-adjusted versions the value of the cell is corrected for the difference in elevation between station and cell, with the slope of a linear regression of the product on elevation over its cells on that day.

\begin{table}[t]\centering\small
\caption{Prediction of centred daily maximum temperature at the stations, 73 days: root mean squared error ($^\circ$C) and, in parentheses, the slope of the regression of observations on predictions. Upper part: no station is used. Lower part: stations used as calibration data, five-fold cross-validation as in Table~\ref{tab:new73}. The values differ from those of Table~\ref{tab:new73} because the daily mean over stations is removed.}\label{tab:nostation}
\begin{tabular}{lcc}
\toprule
 & Alabama & Colorado \\
\midrule
Fusion of the three products, per day & 0.983 (0.95) & 1.838 (1.00) \\
Fusion of the three products, shared structure & 0.953 (0.97) & 1.817 (1.00) \\
Mean of the three products & 1.075 (0.87) & 3.146 (0.58) \\
Mean of the three products, elevation-adjusted & 1.071 (0.88) & 1.880 (0.95) \\
Best single product, elevation-adjusted & 1.103 & 2.058 \\
\midrule
Full with 5 stations & 1.021 & 1.893 \\
Full with 8 stations & 0.974 & 1.922 \\
Full with all training stations & 0.865 (1.00) & 1.781 (1.00) \\
Calibration data alone, 5 stations & 1.205 & 2.633 \\
Calibration data alone, 8 stations & 1.066 & 2.251 \\
Calibration data alone, all training stations & 0.816 (0.98) & 1.735 (0.99) \\
\bottomrule
\end{tabular}

\end{table}

\paragraph{Pattern.} Table~\ref{tab:nostation} gives the results. Fusion with the shared bias structure was better than the elevation-adjusted mean of the products, the best of the simpler predictors, by $0.240$ (SE $0.078$) in mean squared error in Alabama and by $0.231$ (SE $0.138$) in Colorado. Its error was also below that of Full with 5 or 8 stations in both regions. In Colorado it was close to that of the predictors that use all training stations ($1.817$ against $1.735$ and $1.781^\circ$C); in Alabama these were better ($0.816$ and $0.865$ against $0.953^\circ$C).

\paragraph{Amplitude.} The slopes were $0.95$--$0.97$ in Alabama and $1.00$ in Colorado, so the amplitude was nearly right. This rests on the modelling choices just described and is not guaranteed in other applications.

\paragraph{Shared bias structure.} Sharing lowered the error in both regions (differences in mean squared error $-0.059$, SE $0.018$, and $-0.075$, SE $0.036$). The factors $c_t$ were not always useful here. The model with $c_t=1$ was better in Colorado ($1.741^\circ$C) and worse in Alabama ($0.986^\circ$C). Without calibration data the $c_t$ add freedom to an amplitude that is already weakly determined.

\paragraph{Biases of the products.} Proposition~\ref{prop:fiber} says that differences between sources are determined without calibration data, whereas the bias of a single source is not. The estimates agree with this. On a median day in Alabama the variance of the difference between the biases of ERA5 and ERA5-Land was estimated as $0.56$ without and $0.61$ with the stations, and the bias variance of ERA5 itself as $0.79$ and $0.94$. Statements about the bias of one product thus depend on taking the stations as calibration data.

\subsection{Robustness}\label{sec:sens}

We examined how far the results depend on the choices made in the procedure. The main conclusions of Section~\ref{sec:apppred} held in these checks, with some exceptions for the sparse networks in Colorado. Details are in Appendix~\ref{app:more}.
\begin{itemize}
\item \emph{Other days.} On the 73 days not used in developing the procedure (Table~\ref{tab:confirm}) the main results were the same: the combinations were better than the calibration data alone, Full-S was better than Full except with 5 stations in Colorado, and the predictor with a field for $J$ was better than Full-S in Colorado.
\item \emph{Choice of the weight.} Choosing the weight for each day from other days changed the RMSE of the combination by at most $0.011^\circ$C, except when only the preceding days were used in Colorado with 5 stations ($1.643$ against $1.613^\circ$C). Scoring Full-S by residuals with its daily parameters re-estimated changed it by at most $0.007^\circ$C.
\item \emph{Prior for $c_t$.} In one fold with all training stations, doubling the prior standard deviation of $\log c_t$ changed the RMSE of Full-S by $0.010^\circ$C or less.
\item \emph{Estimation of the shared structure.} We compared the joint estimate with two simpler versions: a two-step approximation, and the joint estimate with $c_t=1$ (Table~\ref{tab:versions}). The combination based on the joint estimate with $c_t$ was the best of the three in Alabama and with all stations in Colorado, on both sets of days. With 5 and 8 stations in Colorado it was the worst, by up to 4\%. We use it because it is the estimate under one stated model and its intervals needed no correction.
\item \emph{Persistent biases.} The model takes the biases to be independent across days, although part of the difference between a product and a station persists. Most of this part is related to elevation, for which the mean of the model accounts. Treating the 73-day mean and the deviations from it separately improved the combination in all three cases in Alabama and made it worse in all three in Colorado. We therefore did not include this step. A model that treats persistent biases jointly with the daily fields remains open.
\item \emph{Dependence of the products on the stations.} ERA5 may assimilate the reference stations, and ERA5-Land is forced by ERA5. For Full fitted per day, the combination remained better than the calibration data alone without ERA5 (in Alabama) and with MERRA-2 as the only product (in both regions, with all stations). We have not repeated this with Full-S, and we have not verified that MERRA-2 is independent of the stations.
\end{itemize}

\section{Discussion}\label{sec:disc}

This paper asked what calibration data contribute when all other sources are biased, possibly in related ways, and what can be done when the calibration data are themselves in doubt. Under the model considered here, the sources alone determine the spatial pattern of the best prediction and the covariance of the differences between their biases. They do not determine the amplitude of the field or a bias that they share, however many replicates there are. The usual assumption of independent biases closes this gap by assumption. When it is wrong, a shared bias can be predicted as signal and the calibration data receive too little weight, as in our simulations. Calibration data without a spatial bias close the gap with data, even if they are noisy and have an offset, and the bias covariance can then be left unrestricted.

\paragraph{Recommendations for practice.} The workflow of Figure~\ref{fig:workflow} follows from these results. We emphasise three points.
\begin{itemize}
\item \emph{Without calibration data}, report the pattern, the differences between the sources and, under the common-kernel model, the upper end of the amplitude. In our simulations these were estimated well with about five or more replicates, but not from a single one.
\item \emph{Before using a data set as calibration data}, report how far it deviates from the assumption and what this changes, and do not rely on a test alone. With enough replicates a test can be expected to reject. It can also fail to reject when all data sets share a bias, which these data cannot reveal.
\item \emph{If the deviation is not small}, decide what is to be predicted. The data do not make this choice, and the combination does not protect against a wrong one. If the target is what the data set measures, a model with a field for this data set predicts it directly. If the target is the field without the deviation, the data set is one more biased source. The cost of confusing the two can be estimated, although in one direction this requires that some combination of the data sets is nearly free of bias (Proposition~\ref{prop:hedge}).
\end{itemize}

\paragraph{Sharing the bias structure and combining.} The two parts of the procedure address different problems. Sharing the bias structure over replicates reduces estimation error. It improved fusion in 114 of 117 simulation settings, in all six cases of the application, and in five of six on days not used in developing the method. It does not protect against a wrong fusion model: when the sources damped the field strongly, fusion was harmful with and without sharing. The combination with the calibration data alone limits this loss. With the best fixed weight it improves on both predictors only when the correlation of their errors is below the ratio of the smaller to the larger root mean squared error (Proposition~\ref{prop:weight}); otherwise it reproduces the better one.

Theorem~\ref{thm:bound} supports the choice of the weight, but its scope is limited. It concerns the leave-one-out error at the calibration locations, relative to the best fixed weight, for two predictors, and it assumes that the residuals of different replicates are independent. This holds when every replicate is fitted separately, but not for the shared structure, for which we rely on simulations and cross-validation. It does not cover targets that the calibration locations do not represent. In our simulations the combination was less efficient when the calibration points were confined to a part of the region, and in Colorado the same concern applies to the mountains above the highest station. A single weight also does not protect where fusion is harmful in one part of the region but helpful on average.

\paragraph{The application.} In both regions the stations deviated from what all data sets have in common, by about a quarter of their spatial variance in Alabama and more than half in Colorado on a median day. Our target was the temperature that a station would show, and the deviation made it necessary to state this explicitly. The estimated latent variance and bias covariance should not be interpreted as properties of the products. Using the stations as calibration data was a workable approximation. The predictor with a field for the stations, which matches the target, had lower errors in Colorado and similar ones in Alabama, on both sets of days. We would therefore use it for this target when the deviation is large. Its intervals remain to be examined. We developed the procedure without it, and the simulations of Section~\ref{sec:sim4} do not include it.

One result limits the practical weight of the correlations. In the application, shared fusion with independent biases had a larger error than shared fusion with correlated ones in five of six cases. After the combination with the calibration data alone the differences were small and went in both directions. In the simulations with strongly shared biases the assumption of independence did more harm (Section~\ref{sec:sim1}), but there we did not study it together with the shared structure and the combination.

\paragraph{Limitations.} The shared structure is a point estimate, and its uncertainty is not propagated. The plug-in intervals were close to nominal in the application, where the structure is estimated from 73 days, but this cannot be expected with few replicates. A full posterior would address this. The test of the calibration restriction requires that persistent components of bias are removed first, and it then concerns only the bias that varies between replicates. Without calibration data our results are exact for a common kernel. With separate ranges, as in the application, the amplitude is determined by the model, and only weakly. Finally, with few calibration points and a single replicate fusion sometimes failed badly (Section~\ref{sec:sim1}).

\paragraph{Extensions.} The bias covariance is assumed to be separable, with one range for all sources, to be constant in space, and to vary over replicates only by a scale factor. A bias covariance that varies in space would describe sources whose reliability differs across the region. Source-specific ranges, a persistent component of bias and dependence over time are further natural extensions; the scale factors, for example, had an annual cycle in both regions. The sources could also be given loadings, $\lambda_kX$ in place of $X$ in \eqref{eq:obs}. These are identified through the calibration data in the same way as $\alpha$, since $\mathrm{Cov}(J,Y_k)=\lambda_k\alpha\kb_{r_X}$. In Alabama loadings changed the results little (Appendix~\ref{app:more}).

Calibration data can also be spatially biased through the choice of their locations, even if every measurement is accurate. This happens under preferential sampling, when the locations depend on the field, for example when monitors are placed where high values are expected \citep{diggle2010,shirota2022}. \citet{zhong2025} account for it in the fusion of point and areal data. We have treated the locations as fixed; a model for them could be added in a similar way.

\section*{Code and data}
Code, data and stored results that reproduce all tables are available at \url{https://github.com/ShinShirota/sadf-calibration} under the MIT license. Station data are from GHCN-Daily (NOAA National Centers for Environmental Information). ERA5 and ERA5-Land values were obtained through the Open-Meteo historical weather API (CC BY 4.0) and contain modified Copernicus Climate Change Service information (2013, 2022). MERRA-2 values were obtained from the NASA POWER project.

\section*{Acknowledgments}
This work was supported by the MEXT Supporting Pioneering Research through AI for 1,000 Discovery challenges Program (SPReAD), Japan, Grant Number JPMXP1726301773. The author used ChatGPT and Claude to assist with mathematical derivations, proof verification, programming, simulations and data analysis, and manuscript preparation. The author has reviewed the results and takes full responsibility for the content of this work.

\appendix
\section{Proofs}\label{app:proof}

\subsection*{Proposition~\ref{prop:fiber}}

(a) Each entry of $\mathrm{Cov}(Y)$ contains $\alpha\kb_r+B_{kl}\kb_r=G_{kl}\kb_r$. (b) A pair $(\alpha',B')$ with $B'=G-\alpha'\one\one^\top$ is admissible iff $B'\succeq0$. The matrix $G^{-1/2}B'G^{-1/2}=I-\alpha'ww^\top$ with $w=G^{-1/2}\one$ has eigenvalues $1$ and $1-\alpha'\|w\|^2$, so $B'\succeq0$ iff $\alpha'\le\|w\|^{-2}=\alpha_{\max}$. (c) For $\one^\top v=1$, $v^\top Bv=v^\top Gv-\alpha$, and $v^\top Gv$ is minimised over $\one^\top v=1$ uniquely at $v^*$, with value $(\one^\top G^{-1}\one)^{-1}$. The unit vector $e_k$ satisfies $\one^\top e_k=1$, so $G_{kk}\ge\alpha_{\max}$, with equality iff $e_k=v^*$, that is, iff $Ge_k=\alpha_{\max}\one$. (d) Since $G_{kk}>0$, the within-source point pairs determine $(G_{kk},r)$ by Lemma~\ref{lem:mono}; every $G_{kl}$ follows from an entry for two distinct observations, and the diagonals give $\tau_k^2$. Without such conditions $G$ itself need not be identified, and the compatible set can be larger. (e) $\mathrm{Cov}(Y)$ is the same for all compatible pairs, and $\mathrm{Cov}\{X(g),Y\}$ equals $\alpha'\kb_r(g,\cdot)$ plus a constant from the prior of the level, which $H$ removes. Hence $\hat Z_{\alpha'}=\alpha'H\kb_r(g,\cdot)\mathrm{Cov}(Y)^{-1}Y$. The predictor under the true pair is $\hat Z_\alpha$, whose error is uncorrelated with every linear function of $Y$, and $\hat Z_{\alpha'}-\hat Z_\alpha=\{(\alpha'-\alpha)/\alpha\}\hat Z_\alpha$. \qed

\subsection*{Proposition~\ref{prop:cal}}

For $j\ne j'$, $\mathrm{Cov}(J_j,J_{j'})-M=\alpha C(\|s_j-s_{j'}\|;r_X)$; by (C1) and Lemma~\ref{lem:mono} this determines $(\alpha,r_X)$, and the diagonal then gives $\tau_J^2$. With $\alpha$ and $r_X$ known, $W=\mathrm{Cov}(Y)-M-\alpha\bar K_{r_X}$ is determined and $W_{(k,i),(l,j)}=B_{kl}\kb_{r_b}(A_{k,i},A_{l,j})$ for distinct observations. By (C2) and Lemma~\ref{lem:mono}, the within-source point pairs of source $k$ determine $(B_{kk},r_b)$. Every $B_{kl}$ then follows from any entry of $W$ for two distinct observations of sources $k$ and $l$, since $\kb_{r_b}>0$, and the diagonals give $\tau_k^2$. \qed

\subsection*{Proposition~\ref{prop:check}}

(a) Row $J$ of $\tilde B$ is zero, so row $J$ of $\tilde G$ equals $\alpha\one^\top$. (b) $\tilde Ge_J=c\one$ gives $\tilde G^{-1}\one=e_J/c$ and $\one^\top\tilde G^{-1}\one=1/c$. The compatible pairs are given by Proposition~\ref{prop:fiber}(b), and $\tilde B_0=\tilde G-c\one\one^\top$ has zero row and column $J$. (c) is Proposition~\ref{prop:fiber}(c) applied to the $K+1$ data sets. \qed

\subsection*{Proposition~\ref{prop:hedge}}

Up to constants that $H$ removes, $\mathrm{Cov}\{X(g),D_{l,i}\}=\alpha\kb_r(g,A_{l,i})$ and, by \eqref{eq:icm}, $\mathrm{Cov}\{u_J(g),D_{l,i}\}=\tilde B_{Jl}\kb_r(g,A_{l,i})$. Hence $H\sum_l(\alpha+\tilde B_{Jl})\kb_l(g)V^{-1}D=P_J$ is the best linear predictor of $H\{X(g)+u_J(g)\}$, and that of $HX(g)$ is $\alpha H\sum_l\kb_l(g)V^{-1}D=(\alpha/\alpha_{\max})\hat Z_U$, which is $\hat Z_U$ when $\tilde\delta^*=\alpha_{\max}-\alpha=0$. The error of a best linear predictor is uncorrelated with every linear function of $D$, so the mean squared error of any other linear predictor is larger by its mean squared distance from the best one. This gives (a) and (b). $\Delta^2$ is a trace of products of $V$ and the matrices that define $P_J$ and $\hat Z_U$, which are identified. Under the restriction $\tilde G_{Jl}=\alpha_{\max}$ for all $l$, which gives (c). \qed

\subsection*{Proposition~\ref{prop:lambda}}

The error of $\hat Z_F$ is $-\{1/\alpha+(1-\lambda)/\sigma^2\}X/\Pi+\eta/(\tau^2\Pi)+u/(\sigma^2\Pi)$, whose variance is the expression for $b$. Since $a-1/\Pi=a/(\sigma^2\Pi)$ and $a\sigma^2\Pi=\sigma^2+a$, the inequality $b>a$ is the one stated. \qed

\subsection*{Proposition~\ref{prop:weight}}

$Q$ is quadratic with $Q''=2\nu>0$, $Q'(0)=2(c-a)$ and $Q'(1)=2(b-c)$, and its unconstrained minimiser is $(a-c)/\nu$. Substitution gives the value. \qed

\subsection*{Theorem~\ref{thm:bound}}

Let $\hat p_T=T^{-1}\sum_tp_t$ and $\hat q_T=T^{-1}\sum_tq_t$, so that $L_T(w)=\text{const}+2w\hat p_T+w^2\hat q_T$, $E(\hat p_T)=\bar p:=T^{-1}\sum_tE(p_t)$ and $E(\hat q_T)=\bar q$, and put $h=\hat w-w_L$. If $\hat q_T=0$, $\hat w$ is any point of $[0,1]$; the argument below does not use its form.

\emph{Part (i).} For any $w$,
\begin{equation}\label{eq:quad}
L(w)-L(w_L)=2(\bar p+\bar q w_L)(w-w_L)+\bar q(w-w_L)^2 .
\end{equation}
Because $w_L$ minimises the convex function $L$ over $[0,1]$, $(\bar p+\bar q w_L)(w-w_L)\ge0$ for all $w\in[0,1]$, so that $L(\hat w)-L(w_L)\ge\bar q h^2$. Because $\hat w$ minimises $L_T$ over $[0,1]$, $L_T(\hat w)\le L_T(w_L)$, and therefore
\[
L(\hat w)-L(w_L)\le\{L(\hat w)-L(w_L)\}-\{L_T(\hat w)-L_T(w_L)\}=h\{2(\bar p-\hat p_T)+(\bar q-\hat q_T)(\hat w+w_L)\}\le|h|\,U,
\]
where $U=2|\hat p_T-\bar p|+2|\hat q_T-\bar q|$. The two inequalities give $\bar q|h|\le U$ and then $L(\hat w)-L(w_L)\le U^2/\bar q$. By independence of the replicates, $E(U^2)\le8\{\mathrm{Var}(\hat p_T)+\mathrm{Var}(\hat q_T)\}=8(v_p+v_q)/T$. The second inequality in (i) holds because $L(w_L)\le\min\{L(0),L(1)\}$.

\emph{Part (ii).} Let $\psi=\bar p+w_L\bar q$ and $S=\hat p_T+w_L\hat q_T-\psi=T^{-1}\sum_t\{g_t-E(g_t)\}$, so that $E(S^2)=v_g/T$. The optimality of $\hat w$ for $L_T$ gives $(\hat p_T+\hat q_T\hat w)(w_L-\hat w)\ge0$, that is, $\hat q_Th^2\le-(\hat p_T+\hat q_Tw_L)h=-Sh-\psi h$. Hence $\psi h\le-Sh-\hat q_Th^2$, and by \eqref{eq:quad}
\[
L(\hat w)-L(w_L)=2\psi h+\bar q h^2\le2|S||h|-(2\hat q_T-\bar q)h^2\le\frac{S^2}{2\hat q_T-\bar q}\qquad\text{if }2\hat q_T>\bar q .
\]
Fix $\epsilon\in(0,1/2)$ and let $\mathcal E=\{\hat q_T\ge(1-\epsilon)\bar q\}$. On $\mathcal E$ the excess is at most $S^2/\{(1-2\epsilon)\bar q\}$, and always it is at most $U^2/\bar q$ by part (i). Therefore
\[
T\,[E\{L(\hat w)\}-L(w_L)]\le\frac{v_g}{(1-2\epsilon)\bar q}+\frac{E(TU^2\mathbf 1_{\mathcal E^c})}{\bar q}.
\]
For independent and identically distributed replicates, $T(\hat p_T-\bar p)^2$ and $T(\hat q_T-\bar q)^2$ converge in distribution, with constant expectations equal to those of their limits, and are therefore uniformly integrable; so is $TU^2$. Since $P(\mathcal E^c)\to0$ by the law of large numbers, the last term tends to zero, and letting $\epsilon\to0$ gives the upper bound. If $0<w_L<1$, then $\psi=0$, the excess is $\bar q h^2$, and with probability tending to one $\hat w=-\hat p_T/\hat q_T$, so that $h=-S/\hat q_T$. By the central limit theorem $T\bar q h^2$ converges in distribution to $(v_g/\bar q)\chi^2_1$, and by the uniform integrability of $TU^2$ its expectation converges to $v_g/\bar q$. \qed
\section{Further simulation results}\label{app:sim}

This appendix follows the order of Section~\ref{sec:sim}. It gives the design, further results on each question, and a numerical check of Theorem~\ref{thm:bound}.

\subsection{Design}

\begin{figure}[!htbp]\centering
\includegraphics[width=0.48\textwidth]{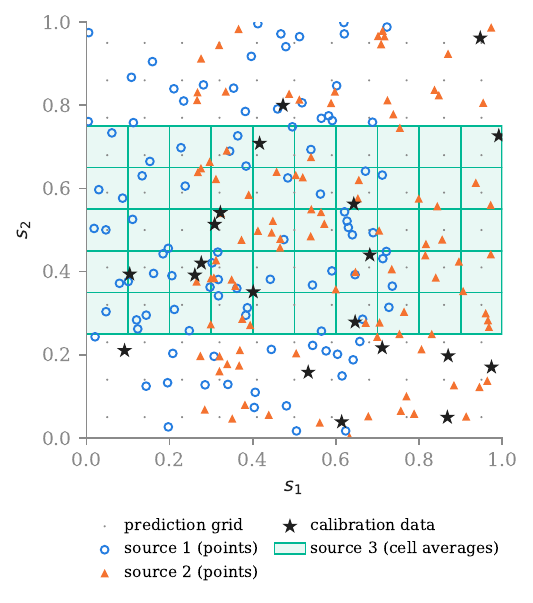}
\caption{One of the three partial-coverage layouts with $m=20$ calibration points.}\label{fig:design}
\end{figure}

Figure~\ref{fig:design} shows one of the partial-coverage layouts, and Table~\ref{tab:models} gives the six bias covariances.

\begin{table}[!htbp]\centering\small
\caption{Bias covariances used in the simulations. $\delta^*$ is the residual bias variance of Proposition~\ref{prop:fiber}.}\label{tab:models}
\begin{tabular}{llcc}
\toprule
Model & $(B_{11},B_{22},B_{33})$ & $(\rho_{12},\rho_{13},\rho_{23})$ & $\delta^*$ \\
\midrule
BC1 & (0.25, 0.50, 0.50) & (0.0, 0.0, 0.0) & 0.125 \\
BC2 & (0.25, 2.00, 2.00) & (0.0, 0.0, 0.9) & 0.221 \\
BC3 & (0.50, 1.00, 1.00) & (0.3, 0.3, 0.9) & 0.419 \\
BC4 & (0.50, 1.00, 1.00) & (0.5, 0.7, 0.5) & 0.472 \\
BC5 & (0.50, 1.00, 2.00) & (0.6, 0.6, 0.6) & 0.475 \\
BC6 & (1.00, 2.00, 2.00) & (0.9, 0.9, 0.9) & 0.790 \\
\bottomrule
\end{tabular}
\end{table}

\subsection{Few calibration points and violated assumptions}

These results belong to Section~\ref{sec:sim1}. In short, a simpler bias covariance did not make fusion more stable, the failures with few calibration points appear to come from the data and not from the optimiser, and the posterior mean was similar to the plug-in prediction.

\begin{table}[!htbp]\centering\small
\caption{Effect of the number of calibration points $m$ (layout 1). Common is the model $B=\mathrm{diag}(b)+\sigma_c^2\one\one^\top$. The last six columns give the share of data sets in which the mean squared error was more than twice that of the oracle.}\label{tab:mcal}
\footnotesize\setlength{\tabcolsep}{3.5pt}\begin{tabular}{lccccccccccccccc}
\toprule
 & \multicolumn{3}{c}{Diag / Oracle} & \multicolumn{3}{c}{Common / Oracle} & \multicolumn{3}{c}{Full / Oracle} & \multicolumn{3}{c}{Common $>2\times$Or.\ (\%)} & \multicolumn{3}{c}{Full $>2\times$Or.\ (\%)} \\
\cmidrule(lr){2-4}\cmidrule(lr){5-7}\cmidrule(lr){8-10}\cmidrule(lr){11-13}\cmidrule(lr){14-16}
Model & $m{=}10$ & 20 & 50 & 10 & 20 & 50 & 10 & 20 & 50 & 10 & 20 & 50 & 10 & 20 & 50 \\
\midrule
BC1 & 1.21 & 1.15 & 1.08 & 1.36 & 1.20 & 1.10 & 1.31 & 1.21 & 1.09 & 9.0 & 3.0 & 0.0 & 7.0 & 2.5 & 0.0 \\
BC2 & 1.66 & 1.22 & 1.14 & 1.68 & 1.32 & 1.14 & 1.36 & 1.16 & 1.11 & 27.0 & 10.0 & 0.0 & 14.0 & 3.5 & 0.0 \\
BC3 & 1.99 & 1.48 & 1.19 & 1.61 & 1.34 & 1.14 & 1.31 & 1.21 & 1.10 & 23.0 & 9.5 & 0.0 & 10.0 & 2.0 & 0.0 \\
BC4 & 1.64 & 1.51 & 1.20 & 1.50 & 1.26 & 1.07 & 1.45 & 1.25 & 1.07 & 20.0 & 5.0 & 0.0 & 14.0 & 5.0 & 0.0 \\
BC5 & 1.77 & 1.45 & 1.27 & 1.36 & 1.21 & 1.09 & 1.34 & 1.20 & 1.10 & 15.0 & 5.5 & 0.0 & 14.0 & 5.0 & 0.0 \\
BC6 & 3.56 & 3.75 & 1.90 & 1.63 & 1.33 & 1.07 & 1.61 & 1.26 & 1.07 & 26.0 & 7.5 & 0.0 & 21.0 & 4.5 & 0.0 \\
\bottomrule
\end{tabular}

\end{table}

\paragraph{An intermediate model.} One might expect a model with fewer parameters to be more stable. We therefore also fitted \emph{Common}, $B=\mathrm{diag}(b)+\sigma_c^2\one\one^\top$, in which the sources share one bias equally. It has four bias parameters, against three for Diag and six for Full. Where all sources did share their bias to a similar degree (BC4--BC6) it was close to Full, or somewhat worse (BC6 at $m=20$). Where the sharing was confined to two sources or uneven (BC2 and BC3) it was clearly worse, for example 1.68 against 1.36 times the oracle for BC2 at $m=10$. It was not more stable: at $m=10$ its error was more than twice that of the oracle in 9--27\% of data sets, against 7--21\% for Full (Table~\ref{tab:mcal}).

\paragraph{Failures with few calibration points.} We checked whether the failures of Full in Table~\ref{tab:mcal} are numerical. In 150 data sets each from BC5 and BC6 with $m=20$, we restarted the optimiser from four random points and from the true parameter. In no data set did the default solution have a penalised negative log likelihood more than 0.5 above that at the true parameter, and multiple starts improved it by more than 0.5 in at most 0.7\% of data sets. In every failure the estimate had a higher penalised likelihood than the truth, by 4.0 to 14.0. The full posterior concentrated in the same region in the one failure among the data sets in Table~\ref{tab:nuts}. This suggests that the failures reflect ambiguity in the data at small $m$ and not a failure of the optimiser.

\paragraph{Posterior mean.} For full Bayesian inference we used the No-U-Turn sampler \citep{hoffman2014} in NumPyro \citep{phan2019} with priors $\log\sqrt\alpha\sim N(0,0.8^2)$, $\log r_X,\log r_b\sim N(\log0.3,0.7^2)$, $B=\mathrm{diag}(s)R\,\mathrm{diag}(s)$ with $s_k\sim$ half-$t_3(1)$ and $R\sim\mathrm{LKJ}(2)$, and $\log\tau_k,\log\tau_J\sim N(\log0.3,0.8^2)$. The point prediction is the posterior mean of the conditional mean of $Z$. Table~\ref{tab:nuts} compares the plug-in predictor with this posterior mean (two chains of 400 warm-up and 400 draws) for nine data sets. All chains had $\hat R\le1.01$ and no divergent transitions. The posterior mean was better in 8 of 9 data sets; the average difference was $-0.006$ (SE $0.009$).

\begin{table}[!htbp]\centering\small
\caption{Plug-in (MAP) and full posterior predictions, $m=20$.}\label{tab:nuts}
\begin{tabular}{lccccccc}
\toprule
Model & Data set & Diag & Full (MAP) & Full (posterior) & Oracle & $\max\hat R$ & min ESS \\
\midrule
BC1 & 1 & 0.120 & 0.118 & 0.115 & 0.118 & 1.007 & 490 \\
BC1 & 2 & 0.105 & 0.098 & 0.096 & 0.097 & 1.008 & 501 \\
BC1 & 3 & 0.092 & 0.083 & 0.081 & 0.069 & 1.005 & 467 \\
BC3 & 1 & 0.147 & 0.124 & 0.123 & 0.119 & 1.006 & 423 \\
BC3 & 2 & 0.165 & 0.180 & 0.167 & 0.171 & 1.004 & 427 \\
BC5 & 1 & 0.081 & 0.093 & 0.089 & 0.070 & 1.002 & 516 \\
BC5 & 2 & 0.217 & 0.236 & 0.181 & 0.148 & 1.009 & 226 \\
BC6 & 1 & 0.252 & 0.232 & 0.206 & 0.230 & 1.005 & 454 \\
BC6 & 2 & 1.084 & 0.972 & 1.022 & 0.296 & 1.007 & 270 \\
\bottomrule
\end{tabular}
\end{table}

\paragraph{Violated assumptions.} Table~\ref{tab:violate} examines two violations for a single replicate. In the first, the calibration data have a spatial bias of variance $0.25$ that has correlation $0.6$ with the bias of each source, so that Proposition~\ref{prop:cal} no longer applies. The error of Full was then about 1.3 times that of the oracle, against 1.2 times without this bias; it remained better than Diag. In the second, the range of the biases is shorter or longer than that of the latent field. Full was then close to its performance with equal ranges, whereas a short range of the biases made Diag considerably worse.

\begin{table}[!htbp]\centering\small
\caption{Violated assumptions: mean squared errors (layout 1, $m=20$, 100 data sets each). S1+cal: source 1 with the calibration data; ``Full/best'': Full relative to the better of Diag and S1+cal.}\label{tab:violate}
\begin{tabular}{lcccccc}
\toprule
Scenario & Diag & Full & S1+cal & Oracle & Full/best & Full/Oracle \\
\midrule
BC5, calibration data biased & 0.269 & 0.249 & 0.258 & 0.191 & 0.97 & 1.30 \\
BC3, calibration data biased & 0.286 & 0.257 & 0.287 & 0.203 & 0.90 & 1.27 \\
BC5, $r_b=0.1$ & 0.287 & 0.163 & 0.179 & 0.133 & 0.91 & 1.22 \\
BC5, $r_b=0.6$ & 0.109 & 0.095 & 0.120 & 0.075 & 0.87 & 1.27 \\
\bottomrule
\end{tabular}
\end{table}

\subsection{Without calibration data}

These results belong to Section~\ref{sec:sim2}. Table~\ref{tab:nocalT} gives the results for $T$ replicates, and Table~\ref{tab:nocal} those for a single replicate with a rank restriction on $B$.

\begin{table}[!htbp]\centering\small
\caption{Without calibration data, bias structure shared over $T$ replicates (layout 1). $\alpha_{\max}$ is the true upper end of the interval of Proposition~\ref{prop:fiber}; the true latent variance is 1. ``MSE / oracle'' is for the predictor with $\alpha'=\hat\alpha_{\max}$ relative to the oracle without calibration data; ``after rescaling'' is the same after multiplying the prediction by the best scalar, computed from the true field.}\label{tab:nocalT}
\begin{tabular}{lccccccccccc}
\toprule
 & & \multicolumn{3}{c}{median $\hat\alpha_{\max}$} & \multicolumn{3}{c}{MSE / oracle} & \multicolumn{3}{c}{after rescaling} \\
\cmidrule(lr){3-5}\cmidrule(lr){6-8}\cmidrule(lr){9-11}
Model & $\alpha_{\max}$ & $T=1$ & 5 & 20 & $T=1$ & 5 & 20 & $T=1$ & 5 & 20 \\
\midrule
BC1 & 1.12 & 0.96 & 1.08 & 1.13 & 1.85 & 1.17 & 1.10 & 1.56 & 1.07 & 1.02 \\
BC2 & 1.22 & 0.89 & 1.19 & 1.20 & 1.67 & 1.18 & 1.15 & 1.33 & 1.03 & 1.01 \\
BC3 & 1.42 & 0.92 & 1.35 & 1.40 & 1.65 & 1.32 & 1.32 & 1.14 & 1.02 & 1.01 \\
BC4 & 1.47 & 1.10 & 1.40 & 1.43 & 1.63 & 1.44 & 1.42 & 1.15 & 1.02 & 1.00 \\
BC5 & 1.47 & 1.21 & 1.48 & 1.48 & 1.55 & 1.40 & 1.38 & 1.11 & 1.00 & 1.00 \\
BC6 & 1.79 & 1.24 & 1.71 & 1.81 & 1.64 & 1.61 & 1.60 & 1.06 & 1.01 & 1.00 \\
\bottomrule
\end{tabular}

\end{table}

\begin{table}[!htbp]\centering\small
\caption{Without calibration data: mean squared errors with $B$ restricted to rank 2 and with unrestricted $B$, for a single replicate (layout 1, 100 data sets each). NC1--NC5 are further bias covariances, with the rank given in the table. The oracle without calibration data uses the true joint covariance of the field and the sources, but not the calibration data.}\label{tab:nocal}
\begin{tabular}{llcccccc}
\toprule
 & & & \multicolumn{3}{c}{without calibration data} & \multicolumn{2}{c}{with calibration data} \\
\cmidrule(lr){4-6}\cmidrule(lr){7-8}
Model & & $\delta^*$ & Rank 2 & Full & Oracle & Full & Oracle \\
\midrule
NC1 & $B_{11}=0$, rank 2 & 0.000 & 0.113 & 0.127 & 0.067 & 0.057 & 0.044 \\
NC2 & $B_{11}=0.05$, rank 3 & 0.047 & 0.162 & 0.172 & 0.097 & 0.073 & 0.063 \\
NC3 & rank 2, all biased & 0.000 & 0.333 & 0.310 & 0.158 & 0.125 & 0.098 \\
NC4 & rank 3 & 0.472 & 0.374 & 0.343 & 0.241 & 0.144 & 0.114 \\
NC5 & rank 3, strong & 0.790 & 0.684 & 0.821 & 0.359 & 0.173 & 0.154 \\
\bottomrule
\end{tabular}
\end{table}

\paragraph{Different ranges.} The results for a common kernel can mislead when the ranges differ. Table~\ref{tab:ranges} concerns the upper end $\hat\alpha_{\max}$ of Section~\ref{sec:ident} without calibration data. The biases are the sum of a component of each source alone and a component shared equally by all sources, with ranges other than that of the latent field, and the model with a common kernel is fitted jointly to $T=20$ replicates. The median of $\hat\alpha_{\max}$ was below the true variance in two configurations and well above it in the third, and the amplitude of the prediction was too large in all three (the best scalar averaged 0.64--0.75; the fitted range was shorter than $r_X$). The pattern suffered less: after rescaling, the error was 1.04--1.19 times that of the oracle.

\begin{table}[!htbp]\centering\small
\caption{Biases with ranges other than that of the latent field, no calibration data, common-kernel model (layout 1, 50 groups of $T=20$ replicates; $\alpha=1$, $r_X=0.3$). Own bias: variances of the components specific to sources 1, 2 and 3. ``$<\alpha$'': share of groups with $\hat\alpha_{\max}$ below the true $\alpha$. The oracle uses the true joint covariance of the field and the sources. ``Rescaled'': after multiplication by the best scalar, computed from the true field in each group.}\label{tab:ranges}
\begin{tabular}{cccccccc}
\toprule
\multicolumn{2}{c}{own bias} & \multicolumn{2}{c}{shared bias} & \multicolumn{2}{c}{$\hat\alpha_{\max}$} & \multicolumn{2}{c}{MSE / oracle} \\
\cmidrule(lr){1-2}\cmidrule(lr){3-4}\cmidrule(lr){5-6}\cmidrule(lr){7-8}
variances & range & variance & range & median [min, max] & $<\alpha$ (\%) & as predicted & rescaled \\
\midrule
0.3, 0.5, 0.8 & 0.1 & 0.5 & 0.6 & 0.83 [0.66, 1.05] & 96 & 1.31 & 1.04 \\
0.5, 1.0, 2.0 & 0.15 & 0.15 & 0.8 & 0.92 [0.73, 1.16] & 88 & 1.28 & 1.07 \\
0.3, 0.5, 0.8 & 0.6 & 0.4 & 0.1 & 1.64 [1.44, 1.99] & 0 & 1.75 & 1.19 \\
\bottomrule
\end{tabular}
\end{table}

\subsection{A deviating data set used as calibration data}

Table~\ref{tab:miscal} gives the values behind Figure~\ref{fig:miscal} for BC5, and those for BC1.

\begin{table}[!htbp]\centering\small
\caption{A candidate $J$ with an additional spatial component of variance $v$, used as calibration data (layout 1, $m=20$, $T=20$). Ratios of mean squared error to that of the oracle for the target in question. $J$ cal.: fusion with $J$ as calibration data, bias structure shared over the replicates; Comb.: its combination with $J$ alone; $J$ source: unrestricted predictor, with $J$ as a source and the amplitude from $\hat\alpha_{\max}$; $J$ field: predictor with a field for $J$, which aims at $X+u_J$. The first three columns of ratios and the other five are from separate samples. The third column is the deviation as a share of the spatial variance of $J$.}\label{tab:miscal}
\footnotesize\setlength{\tabcolsep}{4pt}\begin{tabular}{lcccccccccc}
\toprule
 & & & \multicolumn{4}{c}{deviation is a bias of $J$} & \multicolumn{4}{c}{deviation is part of the truth} \\
\cmidrule(lr){4-7}\cmidrule(lr){8-11}
Sources & $v$ & $d_J/(\alpha+v)$ & $J$ cal. & Comb. & $J$ source & $J$ field & $J$ cal. & Comb. & $J$ source & $J$ field \\
\midrule
BC5 & 0 & 0.00 & 1.01 & 1.01 & 1.07 & 1.02 & 1.01 & 1.01 & 1.06 & 1.02 \\
 & 0.1 & 0.02 & 1.05 & 1.05 & 1.07 & 1.07 & 1.01 & 1.02 & 1.10 & 1.01 \\
 & 0.25 & 0.07 & 1.18 & 1.19 & 1.11 & 1.29 & 1.03 & 1.03 & 1.29 & 1.01 \\
 & 0.5 & 0.17 & 1.39 & 1.42 & 1.15 & 1.63 & 1.06 & 1.06 & 1.52 & 1.01 \\
 & 1 & 0.34 & 1.87 & 2.09 & 1.24 & 2.53 & 1.15 & 1.11 & 1.95 & 1.01 \\
\midrule
BC1 & 0 & 0.00 & 1.01 & 1.02 & 1.12 & 1.02 & 1.01 & 1.01 & 1.10 & 1.02 \\
 & 0.1 & 0.04 & 1.14 & 1.14 & 1.09 & 1.20 & 1.03 & 1.03 & 1.20 & 1.02 \\
 & 0.25 & 0.13 & 1.44 & 1.45 & 1.09 & 1.70 & 1.05 & 1.06 & 1.52 & 1.01 \\
 & 0.5 & 0.27 & 1.98 & 2.07 & 1.10 & 2.58 & 1.13 & 1.13 & 1.87 & 1.01 \\
 & 1 & 0.44 & 2.84 & 3.47 & 1.11 & 4.70 & 1.24 & 1.22 & 2.33 & 1.01 \\
\bottomrule
\end{tabular}

\end{table}

\subsection{Shared structure and the combination}

These results belong to Section~\ref{sec:sim4}. Tables~\ref{tab:layouts}--\ref{tab:clust} give the errors in layouts 2 and 3, in the application layout, and with the calibration points confined to a part of the region.

\begin{table}[!htbp]\centering\footnotesize
\caption{As Table~\ref{tab:simshared}, for layouts 2 and 3 (100 data sets per cell, groups of 20 as replicates). Ratios of mean squared error to that of the calibration data alone; in brackets, mean weight on Full-S.}\label{tab:layouts}
\begin{tabular}{llcccccc}
\toprule
 & & \multicolumn{3}{c}{layout 2} & \multicolumn{3}{c}{layout 3} \\
\cmidrule(lr){3-5}\cmidrule(lr){6-8}
$m$ & Model & F & Fs & C+Fs & F & Fs & C+Fs \\
\midrule
10 & BC1 & 0.30 & 0.24 & 0.24 (0.98) & 0.28 & 0.23 & 0.23 (0.98) \\
 & BC2 & 0.42 & 0.35 & 0.35 (0.98) & 0.39 & 0.33 & 0.33 (0.98) \\
 & BC3 & 0.50 & 0.43 & 0.43 (1.00) & 0.48 & 0.40 & 0.40 (0.96) \\
 & BC4 & 0.53 & 0.44 & 0.44 (1.00) & 0.51 & 0.41 & 0.42 (0.97) \\
 & BC5 & 0.54 & 0.45 & 0.45 (1.00) & 0.52 & 0.42 & 0.43 (0.96) \\
 & BC6 & 0.75 & 0.57 & 0.57 (0.99) & 0.73 & 0.55 & 0.55 (0.96) \\
\midrule
20 & BC1 & 0.37 & 0.32 & 0.32 (0.98) & 0.33 & 0.28 & 0.28 (0.98) \\
 & BC2 & 0.51 & 0.45 & 0.45 (0.96) & 0.44 & 0.40 & 0.40 (0.98) \\
 & BC3 & 0.56 & 0.49 & 0.50 (0.97) & 0.51 & 0.46 & 0.46 (0.98) \\
 & BC4 & 0.59 & 0.51 & 0.51 (0.95) & 0.53 & 0.48 & 0.48 (0.98) \\
 & BC5 & 0.59 & 0.53 & 0.53 (0.95) & 0.54 & 0.50 & 0.49 (0.98) \\
 & BC6 & 0.76 & 0.66 & 0.66 (0.92) & 0.70 & 0.62 & 0.62 (0.99) \\
 & $\lambda=0.3$ & 1.62 & 1.56 & 0.97 (0.26) & 1.29 & 1.35 & 0.94 (0.27) \\
 & $\lambda=0.5$ & 0.97 & 0.91 & 0.82 (0.67) & 0.80 & 0.79 & 0.74 (0.67) \\
 & bias SD varies & 0.60 & 0.56 & 0.56 (0.92) & 0.62 & 0.56 & 0.54 (0.85) \\
 & step & 0.47 & 0.42 & 0.42 (1.00) & 0.45 & 0.39 & 0.39 (0.98) \\
 & bumps & 0.43 & 0.37 & 0.37 (1.00) & 0.37 & 0.32 & 0.32 (0.99) \\
\midrule
50 & BC1 & 0.50 & 0.46 & 0.46 (0.97) & 0.43 & 0.40 & 0.40 (1.00) \\
 & BC2 & 0.62 & 0.58 & 0.58 (0.98) & 0.55 & 0.52 & 0.52 (1.00) \\
 & BC3 & 0.66 & 0.62 & 0.62 (0.98) & 0.57 & 0.54 & 0.54 (1.00) \\
 & BC4 & 0.67 & 0.62 & 0.62 (0.98) & 0.59 & 0.55 & 0.55 (1.00) \\
 & BC5 & 0.69 & 0.64 & 0.64 (0.98) & 0.60 & 0.57 & 0.57 (1.00) \\
 & BC6 & 0.79 & 0.75 & 0.75 (0.98) & 0.71 & 0.68 & 0.68 (1.00) \\
 & $\lambda=0.3$ & 1.45 & 1.31 & 0.97 (0.30) & 1.28 & 1.21 & 0.96 (0.23) \\
 & $\lambda=0.5$ & 0.99 & 0.92 & 0.86 (0.69) & 0.89 & 0.86 & 0.83 (0.59) \\
 & bias SD varies & 0.71 & 0.70 & 0.69 (0.95) & 0.67 & 0.64 & 0.64 (0.97) \\
 & step & 0.61 & 0.57 & 0.57 (1.00) & 0.52 & 0.50 & 0.50 (0.97) \\
 & bumps & 0.57 & 0.52 & 0.52 (1.00) & 0.46 & 0.44 & 0.44 (1.00) \\
\bottomrule
\end{tabular}

\end{table}

\begin{table}[!htbp]\centering\small
\caption{As Table~\ref{tab:simshared}, for the application layout, that is, the product cells and the 19 stations in Alabama (100 data sets per model). Ratios of mean squared error to that of the calibration data alone. In brackets: mean weight on Full-S; $w^*$: best fixed weight.}\label{tab:actual}
\begin{tabular}{lcccc}
\toprule
Model & F & Fs & C+Fs & $w^*$ \\
\midrule
BC1 & 0.29 & 0.23 & 0.23 (0.98) & 1.00 \\
BC2 & 0.41 & 0.36 & 0.36 (0.99) & 0.99 \\
BC3 & 0.47 & 0.41 & 0.41 (0.95) & 0.94 \\
BC4 & 0.57 & 0.47 & 0.47 (0.98) & 0.98 \\
BC5 & 0.56 & 0.48 & 0.48 (0.99) & 1.00 \\
BC6 & 0.68 & 0.58 & 0.58 (0.99) & 0.90 \\
\midrule
$\lambda=0.3$ & 1.58 & 1.52 & 0.94 (0.21) & 0.25 \\
$\lambda=0.5$ & 0.82 & 0.80 & 0.73 (0.56) & 0.65 \\
bias SD varies & 0.75 & 0.62 & 0.61 (0.95) & 0.76 \\
step & 0.36 & 0.31 & 0.31 (0.98) & 0.92 \\
bumps & 0.37 & 0.32 & 0.32 (1.00) & 0.97 \\
\bottomrule
\end{tabular}

\end{table}

\begin{table}[!htbp]\centering\footnotesize\setlength{\tabcolsep}{4pt}
\caption{As Table~\ref{tab:simshared}, with all $m=20$ calibration points in the left half or in the lower left quarter of the region (layout 1, 100 data sets per cell). Ratios of mean squared error to that of the calibration data alone, for the whole region and for the part without calibration points (outside). In brackets: mean weight on Full-S; $w^*$: best fixed weight for the whole region.}\label{tab:clust}
\begin{tabular}{lcccccccccc}
\toprule
 & \multicolumn{5}{c}{left half} & \multicolumn{5}{c}{lower left quarter} \\
\cmidrule(lr){2-6}\cmidrule(lr){7-11}
 & \multicolumn{3}{c}{whole region} & \multicolumn{2}{c}{outside} & \multicolumn{3}{c}{whole region} & \multicolumn{2}{c}{outside} \\
Model & Fs & C+Fs & $w^*$ & Fs & C+Fs & Fs & C+Fs & $w^*$ & Fs & C+Fs \\
\midrule
BC1 & 0.25 & 0.25 (0.97) & 1.00 & 0.22 & 0.23 & 0.18 & 0.18 (1.00) & 0.98 & 0.17 & 0.17 \\
BC2 & 0.42 & 0.42 (1.00) & 0.95 & 0.43 & 0.43 & 0.29 & 0.29 (0.96) & 0.99 & 0.29 & 0.29 \\
BC3 & 0.43 & 0.42 (0.96) & 0.90 & 0.42 & 0.42 & 0.34 & 0.35 (0.93) & 0.98 & 0.34 & 0.35 \\
BC4 & 0.38 & 0.38 (0.98) & 1.00 & 0.36 & 0.36 & 0.38 & 0.37 (0.97) & 0.93 & 0.37 & 0.36 \\
BC5 & 0.44 & 0.44 (1.00) & 0.99 & 0.43 & 0.43 & 0.36 & 0.36 (0.94) & 0.97 & 0.35 & 0.35 \\
BC6 & 0.54 & 0.53 (0.99) & 0.97 & 0.53 & 0.53 & 0.49 & 0.49 (1.00) & 0.89 & 0.50 & 0.50 \\
\midrule
$\lambda=0.3$ & 1.05 & 0.93 (0.28) & 0.44 & 0.86 & 0.92 & 0.78 & 0.89 (0.23) & 0.80 & 0.72 & 0.89 \\
$\lambda=0.5$ & 0.65 & 0.68 (0.75) & 1.00 & 0.60 & 0.65 & 0.51 & 0.66 (0.50) & 1.00 & 0.48 & 0.65 \\
bias SD varies & 0.89 & 0.81 (0.93) & 0.54 & 1.09 & 0.97 & 0.72 & 0.61 (0.86) & 0.60 & 0.79 & 0.66 \\
step & 0.35 & 0.34 (0.97) & 0.95 & 0.31 & 0.31 & 0.28 & 0.28 (0.96) & 1.00 & 0.27 & 0.28 \\
bumps & 0.29 & 0.29 (0.98) & 0.96 & 0.27 & 0.27 & 0.25 & 0.26 (0.92) & 1.00 & 0.24 & 0.25 \\
\bottomrule
\end{tabular}

\end{table}

\paragraph{Versions of the shared structure.} We compared Full-S with two alternatives in the settings of Section~\ref{sec:sim4}, where the true bias covariance is constant over replicates. The first is a two-step approximation: each data set is fitted separately, $B$ is set to the mean of the estimates $\hat B_t$ and $r_b$, $\tau_k$ and $\tau_J$ to the medians, and $(\alpha_t,r_{X,t})$ is re-estimated for each data set with these values fixed. Over the 84 settings of Tables~\ref{tab:simshared} and~\ref{tab:layouts} the mean squared error of Full-S was between 6\% below and 13\% above that of the two-step form (median 0.7\% above; below it in 27 settings), the largest losses being those with $\lambda=0.3$. The second is the joint estimate \eqref{eq:joint} with $c_t=1$, computed for BC1--BC6 with $m=20$ in layout 1; its mean squared error was 1.6--2.7\% below that of the two-step form. When the bias covariance is in fact constant, estimating the $c_t$ thus has a small cost; their estimates then had a standard deviation of about $0.2$ on the log scale, against $0.7$ in the application.

\subsection{Weights for Full fitted to each data set}

Here every data set is fitted separately. The question is how the weight should be chosen. In short, a weight chosen from a single data set was unreliable, and a weight shared over replicates was close to the best fixed weight.

\paragraph{Weights chosen per data set and weights on predictive densities.} Table~\ref{tab:stack} reports the combination of Section~\ref{sec:stack} with Full fitted to each data set, in layout 1; the weight is chosen from the data set itself or shared over groups of 20 data sets. With a weight chosen for each data set, the combination lost up to 17\% relative to Full at $m=10$ and up to 9\% at $m=20$, and gained 10\% in BC6 at $m=10$. With the shared weight it was within 0.01 (in the ratio to the calibration data alone) of the best fixed weight in every model and every $m$, which in turn was never worse than Full. Shared weights from groups of 5 data sets were already close to this. Weighting predictive densities instead of point predictions put more weight on Full than the best fixed weight; with shared weights it gave similar results except when the sources damped the field. For the five data generation models outside the model family, the results with Full fitted to each data set were as in Table~\ref{tab:simshared}: with $\lambda=0.3$ the error of Full was 1.43 and 1.45 times that of the calibration data alone and the combination with a shared weight 3--5\% better than the calibration data alone, and with a bias SD that varies in space, a step or local bumps the combination was within 0.01 of Full.

\begin{table}[!htbp]\centering\small
\caption{Combination of the calibration data alone and Full (layout 1; 100 data sets for $m=10,50$, 200 for $m=20$). Ratios of mean squared error to that of the calibration data alone. ``per set'': weight chosen from the data set itself; ``shared'': weight shared over groups of 20 data sets from the same model and layout.}\label{tab:stack}
\begin{tabular}{lccccccccc}
\toprule
 & \multicolumn{3}{c}{$m=10$} & \multicolumn{3}{c}{$m=20$} & \multicolumn{3}{c}{$m=50$} \\
\cmidrule(lr){2-4}\cmidrule(lr){5-7}\cmidrule(lr){8-10}
Model & Full & per set & shared & Full & per set & shared & Full & per set & shared \\
\midrule
BC1 & 0.24 & 0.27 & 0.24 & 0.31 & 0.34 & 0.31 & 0.53 & 0.54 & 0.53 \\
BC2 & 0.34 & 0.39 & 0.34 & 0.41 & 0.44 & 0.41 & 0.62 & 0.63 & 0.62 \\
BC3 & 0.43 & 0.46 & 0.41 & 0.50 & 0.51 & 0.49 & 0.67 & 0.67 & 0.67 \\
BC4 & 0.46 & 0.47 & 0.43 & 0.51 & 0.53 & 0.50 & 0.69 & 0.69 & 0.68 \\
BC5 & 0.47 & 0.50 & 0.44 & 0.52 & 0.54 & 0.51 & 0.70 & 0.70 & 0.69 \\
BC6 & 0.74 & 0.67 & 0.63 & 0.67 & 0.68 & 0.65 & 0.79 & 0.79 & 0.78 \\
\bottomrule
\end{tabular}

\end{table}

\paragraph{Local errors.} A single weight for the region cannot respond to fusion that is harmful only locally. For the three models with spatially localised misspecification we therefore computed the mean squared error at each grid point and in the subregions that define the models. Full was better than the calibration data alone in every subregion. Its error relative to theirs, at $m=20$ and $m=50$, was
\begin{itemize}
\item 0.86 and 0.92 where the bias SD was $1.5$, and 0.36 and 0.54 where it was $0.3$;
\item 0.57 and 0.68 on the side of the step, and 0.70 and 0.75 within $0.1$ of the step line;
\item 0.53 and 0.63 within $0.24$ of the centre of the bumps.
\end{itemize} Full was worse than the calibration data alone at 2--14 of the 121 grid points, by a factor of at most 1.8 at a single point; with 100 data sets some of these are chance. Misspecification confined to a part of the region thus reduced the gain from fusion there without making fusion harmful over a subregion. The best fixed weight did differ between subregions (1.00 and about 0.6 in the two halves of the model with varying bias SD), so a weight that varies in space could gain something, but the shared global weight was close to 1 in the step and bump models and left the few points with larger errors unchanged.

\subsection{Check of Theorem~\ref{thm:bound}}

In short, the bound in (i) always held but was conservative, and the constant in (ii) was accurate.

We checked the theorem on the data sets of Table~\ref{tab:stack} and of the five models outside the model family, with Full fitted to each data set (28 combinations of model and $m$). Taking the stored data sets of each combination as the population, we drew $T$ of them with replacement 4{,}000 times, computed $\hat w$, and evaluated at $\hat w$ both $L$ and the mean squared prediction error on the grid, $Q$ of Proposition~\ref{prop:weight}. The bound in (i) held for every combination and every $T$ but was conservative, by a factor of 41--204 at $T=1$. The constant in (ii) was accurate: in the 18 combinations with $0.1<w_L<0.9$, $T$ times the excess of $L$ at $T=50$ was 0.95--1.11 times $v_g/\bar q$, and it was smaller when $w_L$ was close to 0 or 1. 

Table~\ref{tab:bound} gives the excess of the prediction error $Q$ over that of the best fixed weight. Relative to the error of the better predictor it fell from up to 17\%, 11\% and 6\% ($m=10$, 20, 50) with a weight chosen per data set to at most 1.7\%, 1.3\% and 0.5\% with $T=20$. Part of what remains does not vanish as $T$ grows, because $w_L$ is not the best fixed weight for prediction on the grid (Remark~\ref{rem:loo}); using $w_L$ itself cost at most 1.0\% and less than 0.5\% in 26 of the 28 combinations.

\begin{table}[!htbp]\centering\small
\caption{Excess mean squared prediction error on the grid of the combination with a weight shared over $T$ data sets, over that of the best fixed weight, as a percentage of the mean squared error of the better of the two predictors: maximum (median) over BC1--BC6 and the five data generation models outside the model family.}\label{tab:bound}
\begin{tabular}{rrcccccc}
\toprule
$m$ & settings & $T=1$ & 2 & 5 & 10 & 20 & 50 \\
\midrule
10 & 6 & 17.3 (13.1) & 10.0 (7.3) & 4.2 (3.6) & 2.6 (2.0) & 1.7 (1.1) & 1.2 (0.5) \\
20 & 11 & 11.2 (7.1) & 6.1 (3.2) & 3.4 (1.3) & 2.1 (0.8) & 1.3 (0.5) & 1.1 (0.2) \\
50 & 11 & 5.8 (1.7) & 3.3 (1.1) & 1.6 (0.6) & 0.9 (0.4) & 0.5 (0.3) & 0.3 (0.2) \\
\bottomrule
\end{tabular}

\end{table}

\clearpage

\section{Further results for the application}\label{app:more}

This appendix gives the details behind Section~\ref{sec:app}, in the same order where possible.

\subsection{The check of the stations}

This subsection belongs to Section~\ref{sec:appcheck}.

\paragraph{Correlations with the product biases.} In the model with separate ranges the correlations of the bias field of the stations with the product biases were between $-0.15$ and $0.09$ in Alabama and between $0.16$ and $0.41$ in Colorado.

\paragraph{Results for a common kernel.} The quantities of Propositions~\ref{prop:fiber}--\ref{prop:check} refer to a common kernel, that is, one range for the latent field of every day and for the biases. This model fits clearly worse than the one with separate ranges (by 380--470 in the maximised criterion), so its results are indicative. Twice the difference in the maximised criterion for the restriction was 157 in Alabama and 405 in Colorado, for three equality restrictions. The medians over days of the deviations $\hat d_{k,t}$, in $^\circ$C$^2$, were
\begin{center}\small
\begin{tabular}{lcccc}
\toprule
 & ERA5 & ERA5-Land & MERRA-2 & Stations \\
\midrule
Alabama & 0.98 & 0.51 & 1.89 & 0.58 \\
Colorado & 2.53 & 2.00 & 0.73 & 2.13 \\
\bottomrule
\end{tabular}
\end{center}
For the stations the interquartile range over days of the share in the spatial variance was 19--36\% in Alabama and 43--66\% in Colorado. The stations were not the data set closest to the common component in either region, and in Colorado the coarsest product was. This does not make that product the most accurate: $d_k$ measures the distance from what all data sets share, and the shared part can be smooth (Remark~\ref{rem:readings}). The estimate of $\alpha_t$ under the restriction was a median of 10\% (Alabama) and 6\% (Colorado) below $\hat\alpha_{\max,t}$. The estimated cost of Proposition~\ref{prop:hedge} was $\hat\Delta^2=0.35$ and $1.57$ on average over the days, against a variance of $\hat Z_U$ of $1.07$ and $1.81$.

\paragraph{Evidence for the factors $c_t$.} If only the latent variance changed from day to day, the covariance structures of two days would differ by a multiple of $\one\one^\top$. We examined this in a model with three fixed ranges and unrestricted covariance matrices at each, fitted to the products and the 12 stations of the region that reported on all days. Letting all spatial components scale together from day to day fitted far better than letting only a common latent component vary, with one parameter fewer (differences in log likelihood of 698 in Alabama and 670 in Colorado). In the prediction model with all training stations, 90\% of the estimates $\hat c_t$, averaged over the folds, were between $0.3$ and $3.0$ in Alabama and between $0.3$ and $3.5$ in Colorado. The annual cycle accounted for 45\% and 40\% of the variance of $\log\hat c_t$. After its removal the correlation between consecutive analysed days, five days apart, was $0.12$ and $0.19$.

\subsection{Prediction with the stations}

Table~\ref{tab:new73d} gives differences in mean squared error between the predictors of Table~\ref{tab:new73}, and between the combinations with Diag-S and Full-S. When one station was left out of the evaluation, the first four differences kept their sign for every station in both regions.

\begin{table}[!htbp]\centering\small
\caption{Differences in mean squared error for Table~\ref{tab:new73}, with station bootstrap standard errors in parentheses; negative values favour the first predictor.}\label{tab:new73d}
\scriptsize\setlength{\tabcolsep}{3pt}\begin{tabular}{llcccccc}
\toprule
 & Training & Full-S & (Cal.+Full-S) & (Cal.+Full-S) & (Cal.+$J$ field) & (Cal.+$J$ field) & (Cal.+Diag-S) \\
Region & stations & $-$ Full & $-$ Cal. & $-$ (Cal.+Full) & $-$ Cal. & $-$ (Cal.+Full-S) & $-$ (Cal.+Full-S) \\
\midrule
Alabama & 5 & $-0.061$ ($0.027$) & $-0.557$ ($0.196$) & $-0.053$ ($0.027$) & $-0.529$ ($0.198$) & $+0.028$ ($0.024$) & $+0.008$ ($0.015$) \\
 & 8 & $-0.055$ ($0.011$) & $-0.352$ ($0.129$) & $-0.032$ ($0.008$) & $-0.353$ ($0.123$) & $-0.000$ ($0.020$) & $+0.000$ ($0.012$) \\
 & all & $-0.044$ ($0.020$) & $-0.085$ ($0.038$) & $-0.010$ ($0.007$) & $-0.081$ ($0.041$) & $+0.004$ ($0.013$) & $-0.001$ ($0.005$) \\
\midrule
Colorado & 5 & $-0.155$ ($0.121$) & $-3.518$ ($1.189$) & $-0.126$ ($0.118$) & $-3.709$ ($1.134$) & $-0.190$ ($0.099$) & $-0.153$ ($0.096$) \\
 & 8 & $-0.257$ ($0.132$) & $-1.695$ ($0.414$) & $-0.260$ ($0.123$) & $-2.043$ ($0.431$) & $-0.348$ ($0.156$) & $-0.009$ ($0.109$) \\
 & all & $-0.526$ ($0.304$) & $-0.552$ ($0.273$) & $-0.359$ ($0.223$) & $-0.869$ ($0.194$) & $-0.317$ ($0.205$) & $+0.110$ ($0.103$) \\
\bottomrule
\end{tabular}

\end{table}

\subsection{Prediction intervals}

Table~\ref{tab:coverage} gives the coverage discussed in Section~\ref{sec:appint}, with two modifications of the plug-in intervals.

\begin{table}[!htbp]\centering\small
\caption{Coverage (\%) of central 90\% predictive intervals for held-out station values, with that of 95\% intervals in parentheses. ``With parameter uncertainty'': Laplace approximation for all parameters of the calibration data alone and for $(\alpha_t,r_{X,t},c_t)$ of Full-S. ``Rescaled'': plug-in mixture with the predictive standard deviations of the two candidates multiplied by factors chosen from the leave-one-out log score at the training stations.}\label{tab:coverage}
\begin{tabular}{llcccccc}
\toprule
 & & \multicolumn{3}{c}{plug-in} & \multicolumn{2}{c}{with parameter uncertainty} & rescaled \\
\cmidrule(lr){3-5}\cmidrule(lr){6-7}
Region & Stations & Cal. & Full-S & mixture & Full-S & mixture & mixture \\
\midrule
Alabama & 5 & 71.3 (76.9) & 89.3 (94.2) & 91.2 (95.5) & 89.9 (94.6) & 93.0 (97.3) & 89.2 (93.9) \\
 & 8 & 77.5 (83.6) & 89.4 (93.1) & 92.1 (95.5) & 90.1 (93.5) & 94.8 (98.0) & 89.5 (94.3) \\
 & all & 82.1 (88.1) & 89.5 (94.1) & 92.3 (96.4) & 89.6 (94.3) & 95.1 (98.1) & 88.8 (94.0) \\
\midrule
Colorado & 5 & 71.6 (76.6) & 90.8 (94.5) & 91.0 (94.9) & 91.0 (94.8) & 91.6 (95.5) & 90.0 (94.2) \\
 & 8 & 76.1 (82.5) & 90.8 (93.9) & 92.1 (95.2) & 91.0 (94.2) & 92.3 (95.8) & 88.1 (93.3) \\
 & all & 83.3 (88.4) & 91.2 (94.4) & 94.2 (96.8) & 91.1 (94.9) & 94.7 (97.7) & 90.9 (94.7) \\
\bottomrule
\end{tabular}

\end{table}

\paragraph{Rescaled intervals.} The width of the intervals can be adjusted with the leave-one-out residuals that already determine the weight. Let $\rho_{c,tj}$ and $s_{c,tj}$ be the leave-one-out residual and predictive standard deviation of candidate $c\in\{J,F\}$ at calibration point $j$ of replicate $t$ (for the calibration data alone, the exact residual and the plug-in standard deviation). We multiply the predictive standard deviations of the two candidates by factors $c_J$ and $c_F$, shared over replicates and chosen to maximise the leave-one-out log score of the mixture,
\[(\hat c_J,\hat c_F)=\arg\max_{c_J,c_F>0}\sum_{t,j}\log\Bigl\{\frac{1-\hat w}{c_Js_{J,tj}}\,\phi\Bigl(\frac{\rho_{J,tj}}{c_Js_{J,tj}}\Bigr)+\frac{\hat w}{c_Fs_{F,tj}}\,\phi\Bigl(\frac{\rho_{F,tj}}{c_Fs_{F,tj}}\Bigr)\Bigr\},\]
with $\phi$ the standard normal density and $\hat w$ the weight of Section~\ref{sec:stack}. Only the training stations enter. The factors were $0.9$--$1.4$ for the calibration data alone and $0.6$--$1.1$ for Full-S. The coverage of the rescaled mixture was $88.1$--$90.9$\% for nominal 90\% and $93.3$--$94.7$\% for nominal 95\% in the six cases (last column of Table~\ref{tab:coverage}).

\paragraph{Uncertainty in the parameters.} We drew parameter values from a Laplace approximation, $N(\hat\theta,\mathcal H^{-1})$ with $\mathcal H$ the Hessian of the negative log posterior, for all parameters of the calibration data alone and for $(\alpha_t,r_{X,t},c_t)$ of Full-S, and mixed the conditional predictive distributions. The approximation is made on the log scale, eigenvalues of $\mathcal H$ below $10^{-2}$ are raised to $10^{-2}$, and draws are clipped to the bounds of the optimiser. The coverage of the mixture rises because the intervals of the calibration data alone widen.

\subsection{Alternative models}

\paragraph{The model with a field for the stations.} As a third candidate next to the calibration data alone and Full-S, the predictor with a field for $J$ gave combinations with RMSE $0.993$, $0.912$ and $0.770^\circ$C in Alabama and $1.810$, $1.792$ and $1.494^\circ$C in Colorado, with 5, 8 and all stations. It should not be scored by plug-in residuals when all its parameters are estimated for each day. On every third analysed day (25 days) with all training stations, we added that version to a combination of four other candidates (the calibration data alone, Full, the station-field model with shared structure, and the products alone). It drew a weight of 0.55 in Alabama and 0.87 in Colorado, and the combination deteriorated in Alabama (from $0.697$ to $0.729^\circ$C) and improved in Colorado (from $1.690$ to $1.592^\circ$C).

\paragraph{Loadings of the products.} In Alabama the products damped spatial contrasts slightly (estimated loadings 0.85--0.9, smaller in summer). A model with loadings, fitted to each day, improved Full on the five days with the sharpest contrasts and made it slightly worse on the others (RMSE over all days $0.851$ against $0.866^\circ$C, difference in mean squared error $-0.026$, SE $0.016$). It did not improve the combination.

\subsection{Robustness}

This subsection gives the details of Section~\ref{sec:sens}.

\paragraph{Days not used in developing the procedure.} The 73 other days are, in each region, every fifth day from 5 January, two days after each analysed day, with the same stations, folds and subsets of training stations (Table~\ref{tab:confirm}). These days are not entirely new. An earlier version of the procedure, with the two-step estimate of the shared structure and $c_t=1$, had already been applied to them. We then replaced it by the joint estimate with estimated $c_t$, for the reason given in Section~\ref{sec:appcheck} and because the joint estimate with $c_t=1$ predicted worse on the original days; the errors on the other days were not used in this choice. Among the calibration data alone, Full, Full-S and the combinations of the last two, the combination with Full-S was the best or within 1\% of the best in RMSE in all six cases. Full-S was better than Full in all three cases in Alabama and with 8 and all stations in Colorado, by about the same amounts as before, except with 5 stations in Alabama ($-0.038$ against $-0.061$ in mean squared error), but with 5 stations in Colorado it was not ($+0.052$, SE $0.144$, against $-0.155$ on the original days). The other days are close in time to the original ones and are not independent of them.

\begin{table}[!htbp]\centering\footnotesize\setlength{\tabcolsep}{3.5pt}
\caption{The comparison of Table~\ref{tab:new73} on 73 days not used in developing the procedure (every fifth day from 5 January; see the text of this appendix for an earlier version that had been applied to the same days). Differences in mean squared error with station bootstrap standard errors: (a) Full-S $-$ Full; (b) combination with $J$ field $-$ combination with Full-S.}\label{tab:confirm}
\begin{tabular}{llccccccccc}
\toprule
 & Training & \multicolumn{4}{c}{alone} & \multicolumn{3}{c}{combined with Cal.} & \multicolumn{2}{c}{Difference in MSE (SE)} \\
\cmidrule(lr){3-6}\cmidrule(lr){7-9}\cmidrule(lr){10-11}
Region & stations & Cal. & Full & Full-S & $J$ field & Full & Full-S & $J$ field & (a) & (b) \\
\midrule
Alabama & 5 & 1.371 & 1.041 & 1.023 & \textbf{1.019} & 1.029 & 1.027 & 1.023 & $-0.038$ ($0.026$) & $-0.010$ ($0.017$) \\
 & 8 & 1.248 & 1.020 & 0.997 & 0.982 & 0.992 & 0.984 & \textbf{0.979} & $-0.048$ ($0.026$) & $-0.009$ ($0.019$) \\
 & all & 0.886 & 0.922 & 0.890 & 0.860 & 0.833 & \textbf{0.822} & 0.823 & $-0.058$ ($0.019$) & $+0.001$ ($0.010$) \\
\midrule
Colorado & 5 & 2.770 & 2.127 & 2.139 & \textbf{2.031} & 2.122 & 2.135 & 2.045 & $+0.052$ ($0.144$) & $-0.379$ ($0.131$) \\
 & 8 & 2.435 & 2.143 & 2.088 & 1.966 & 2.153 & 2.092 & \textbf{1.958} & $-0.232$ ($0.148$) & $-0.541$ ($0.253$) \\
 & all & 1.864 & 2.016 & 1.899 & 1.619 & 1.871 & 1.791 & \textbf{1.617} & $-0.458$ ($0.291$) & $-0.594$ ($0.394$) \\
\bottomrule
\end{tabular}

\end{table}

\paragraph{Weights from other days.} In Section~\ref{sec:apppred} the shared weight is chosen from the same 73 days to which it is applied, although from the training stations only, whereas Theorem~\ref{thm:bound} concerns replicates independent of those used for the weight. Choosing the weight for each day from all other days, from days outside a window of two analysed days on either side, from the other half of the year, or from the preceding days only (for the 11th day onwards) changed the RMSE of the combination by at most $0.011^\circ$C over the two regions and three network densities, with one exception, the preceding days only in Colorado with 5 stations ($1.643$ against $1.613^\circ$C on the same days). The shared bias structure was estimated from all 73 days in these comparisons.

\paragraph{Scoring of Full-S.} The combination scores the calibration data alone by residuals with all parameters re-estimated and Full-S by plug-in residuals, which could favour Full-S. Re-estimating $(\alpha_t,r_{X,t},c_t)$ of Full-S without the station that is left out made its residuals 1.4--2.9\% larger, lowered the weights on Full-S by 0.01--0.04 and changed the RMSE of the combination by at most $0.007^\circ$C over the six cases; the shared structure was not re-estimated in this check.

\paragraph{Limits of the optimiser.} For two folds with all training stations we fitted Full-S again with much wider limits, $e^{-9}\le\alpha_t\le e^9$ and ranges of the latent field up to 20{,}000\,km. Hardly any estimate was then at a limit (at most 1\% of the days). The predictions changed by a root mean square of $0.005$ and $0.016^\circ$C in Alabama and $0.023$ and $0.027^\circ$C in Colorado.

\paragraph{Prior for the scale factors.} With a prior standard deviation of 2 instead of 1 for $\log c_t$, the predictions of Full-S for one fold with all training stations changed by a root mean square of $0.004^\circ$C in Alabama and $0.11^\circ$C in Colorado, and their RMSE by $0.0001$ and $0.010^\circ$C.

\paragraph{Versions of the shared structure.} Table~\ref{tab:versions} compares Full-S with the two-step approximation and with the joint estimate with $c_t=1$ on both sets of days. The joint estimate with $c_t=1$ was the worst version of fusion in Alabama and, with all stations, in Colorado, although it was slightly better than the two-step form in the simulations, where $c_t=1$ holds (Appendix~\ref{app:sim}). The combination with Full-S was the best of the three in Alabama and, with all stations, in Colorado on both sets of days, and the worst, by up to 4\%, with 5 and 8 stations in Colorado. The gain in point prediction over the two-step form is thus small and not uniform. We use the joint estimate because it is the estimate under one stated model, and because its intervals needed no correction; plug-in intervals of the two-step form covered 82--87\% for nominal 90\%.

\begin{table}[!htbp]\centering\small
\caption{Versions of the shared structure: RMSE ($^\circ$C) of fusion and of its combination with the calibration data alone. Two-step: averages over the fits of single days (Appendix~\ref{app:sim}); $c_t=1$: joint estimate with a constant bias covariance; Full-S: joint estimate with a scale factor $c_t$ for each day.}\label{tab:versions}
\begin{tabular}{llcccccc}
\toprule
 & Training & \multicolumn{3}{c}{Fusion} & \multicolumn{3}{c}{Combination} \\
\cmidrule(lr){3-5}\cmidrule(lr){6-8}
Region & stations & two-step & $c_t=1$ & Full-S & two-step & $c_t=1$ & Full-S \\
\midrule
\multicolumn{8}{l}{\emph{Days used in developing the procedure}} \\
Alabama & 5 & 1.001 & 1.048 & 1.008 & 0.995 & 1.006 & 0.994 \\
 & 8 & 0.959 & 1.024 & 0.958 & 0.925 & 0.934 & 0.920 \\
 & all & 0.835 & 0.894 & 0.841 & 0.769 & 0.769 & 0.766 \\
Colorado & 5 & 1.827 & 1.834 & 1.870 & 1.830 & 1.838 & 1.880 \\
 & 8 & 1.796 & 1.845 & 1.866 & 1.808 & 1.853 & 1.870 \\
 & all & 1.638 & 1.709 & 1.627 & 1.590 & 1.613 & 1.576 \\
\midrule
\multicolumn{8}{l}{\emph{Other days}} \\
Alabama & 5 & 1.038 & 1.107 & 1.023 & 1.034 & 1.059 & 1.027 \\
 & 8 & 1.013 & 1.064 & 0.997 & 0.991 & 1.006 & 0.984 \\
 & all & 0.896 & 0.963 & 0.890 & 0.824 & 0.823 & 0.822 \\
Colorado & 5 & 2.061 & 2.065 & 2.139 & 2.065 & 2.060 & 2.135 \\
 & 8 & 2.019 & 2.051 & 2.088 & 2.034 & 2.066 & 2.092 \\
 & all & 1.882 & 1.943 & 1.899 & 1.810 & 1.800 & 1.791 \\
\bottomrule
\end{tabular}

\end{table}

\paragraph{Persistent differences.} The model takes the biases to be independent across days, although a part of the difference between a product and a station at the same place persists (Section~\ref{sec:appcheck}). Most of this appears to be related to elevation. The shares given there are for all stations; the following ones are for the stations present on all days, and always for the nearest cell of each product. The persistent share of the variance of the difference was 16--28\% in Alabama and 69--72\% in Colorado; after a regression of the difference on the difference in elevation between cell and station on each day it was 6--13\% and 19--25\%. The cells and the stations differ in elevation by 24--40\,m on average in Alabama and by 260--330\,m in Colorado, and the elevation term of the mean can account for this on every day.

To see whether the remaining persistent component can be exploited, we treated the mean over days separately. We separated each series into its mean over the 73 days at each cell or station and the deviations from it, fused the mean field once (a single field for each fold) and the deviations as above, with their own shared structure and weights, and added the two predictions. The mean of a station that did not report on all 73 days was adjusted by the difference between the corresponding means of the products at the nearest cells. 

In Alabama the combination improved in all three cases (RMSE $0.972$, $0.885$ and $0.741^\circ$C with 5, 8 and all stations, against $0.994$, $0.920$ and $0.766$ in Table~\ref{tab:new73}; differences in mean squared error $-0.042$, $-0.063$ and $-0.038$ with standard errors $0.020$, $0.031$ and $0.017$). In Colorado it became worse in all three ($1.922$, $1.916$ and $1.641^\circ$C against $1.880$, $1.870$ and $1.576$; differences $+0.161$, $+0.178$ and $+0.207$ with standard errors $0.118$, $0.092$ and $0.101$).

The two regions differ in how the mean at a held-out station is predicted. In Alabama, with all stations, the mean field from the stations alone was more accurate than the fused one (RMSEs of $0.28$ and $0.42^\circ$C), whereas fusion was better for the deviations, and the separation allows different weights for the two parts ($0.11$--$0.36$ on fusion for the mean and $0.63$--$0.72$ for the deviations, against $0.45$--$0.58$ without separation). In Colorado the two were about equally accurate for the mean ($0.87$ and $0.82^\circ$C), so there was little to gain from separate weights, and there was a cost: the mean is a single field, fitted once and with a weight determined from at most 16 leave-one-out residuals ($0.32$--$1.00$ over the folds), and the average of the 73 daily predictions predicted the mean at a station better ($0.65$ against $0.88^\circ$C for the combination). We therefore do not include the separation in the procedure. In our two regions it helped where the calibration data and the fused predictor differed in how well they predicted the persistent part, and a model that treats persistent bias jointly with the daily fields remains open.

\paragraph{Dependence of the products on the stations.} ERA5 may assimilate the reference stations, and ERA5-Land is forced by ERA5. In Alabama, refitting Full with ERA5-Land and MERRA-2 only gave nearly the same combination: its RMSE was $0.771$, $1.055$ and $0.932^\circ$C with all, 5 and 8 training stations, against $0.769$, $1.006$ and $0.929^\circ$C with all three products, and it remained better than the calibration data alone in all three cases. ERA5-Land is forced by ERA5, so this does not remove the concern entirely. With MERRA-2 as the only product and all training stations, the combination with a shared weight had RMSE $0.798^\circ$C in Alabama ($-0.037$, SE $0.017$, relative to the calibration data alone) and $1.680^\circ$C in Colorado ($-0.215$, SE $0.240$), although fusion of MERRA-2 alone was worse than the calibration data alone in both regions (Table~\ref{tab:real}). We have not verified that MERRA-2 is independent of the reference stations.

\subsection{Full fitted to each day}

The results in this subsection are for Full fitted to each day and combined with the calibration data alone using plug-in residuals for both. Table~\ref{tab:new73} instead uses exact residuals for the calibration data alone, which gives somewhat different errors for this combination ($1.020$, $0.937$ and $0.773$ against $1.006$, $0.929$ and $0.769^\circ$C in Alabama, and $1.913$, $1.938$ and $1.686$ against $1.949$, $1.951$ and $1.673^\circ$C in Colorado).

\begin{table}[!htbp]\centering\small
\caption{Daily maximum temperature, 73 days per region, five-fold cross-validation over 19 (Alabama) and 21 (Colorado) stations. $\Delta$MSE is the difference in mean squared error from the calibration data alone, with station bootstrap standard errors in parentheses; negative values are improvements. ``+ cal.'' denotes one product with the calibration data. The combinations are of the calibration data alone and Full (Section~\ref{sec:stack}); ``densities'' weights predictive densities.}\label{tab:real}
\begin{tabular}{lcccc}
\toprule
 & \multicolumn{2}{c}{Alabama, 2022} & \multicolumn{2}{c}{Colorado Plateau, 2013} \\
\cmidrule(lr){2-3}\cmidrule(lr){4-5}
 & RMSE ($^\circ$C) & $\Delta$MSE & RMSE ($^\circ$C) & $\Delta$MSE \\
\midrule
Calibration data only & 0.820 & --- & 1.743 & --- \\
ERA5 + cal. & 0.839 & $+0.032$ ($0.039$) & 1.866 & $+0.447$ ($0.570$) \\
ERA5-Land + cal. & 0.854 & $+0.057$ ($0.029$) & 1.854 & $+0.402$ ($0.555$) \\
MERRA-2 + cal. & 0.854 & $+0.057$ ($0.029$) & 1.917 & $+0.639$ ($0.552$) \\
Regression kriging, ERA5-Land & 0.810 & $-0.017$ ($0.032$) & 1.819 & $+0.272$ ($0.188$) \\
Regression kriging, all three & 0.915 & $+0.165$ ($0.049$) & 2.058 & $+1.200$ ($0.327$) \\
Diag & 0.927 & $+0.187$ ($0.033$) & 1.818 & $+0.267$ ($0.651$) \\
Full & 0.866 & $+0.078$ ($0.032$) & 1.782 & $+0.138$ ($0.599$) \\
\midrule
Combination, per day, densities & 0.811 & $-0.015$ ($0.024$) & 1.639 & $-0.349$ ($0.228$) \\
Combination, per day & 0.799 & $-0.034$ ($0.030$) & 1.631 & $-0.378$ ($0.287$) \\
Combination, shared over days & 0.769 & $-0.081$ ($0.032$) & 1.673 & $-0.239$ ($0.355$) \\
\bottomrule
\end{tabular}

\end{table}

\paragraph{Diagonal and unrestricted $B$.} Table~\ref{tab:real} gives the results with all training stations. In Alabama, fusing all three products with a diagonal $B$ was clearly worse than using the calibration data alone, by $0.187$ (SE $0.033$) in mean squared error. This is consistent with the mechanism found in the simulations: the estimated calibration error SD had median $0.80^\circ$C under Diag and $0.62^\circ$C under Full, and was larger under Diag in 75\% of fits, so that Diag gave the calibration data less weight. Full estimated a median correlation of $0.70$ (interquartile range $0.43$--$0.84$) between the biases of ERA5 and ERA5-Land and of about $0.13$ between each of them and MERRA-2, in line with how the products are produced. Full reduced the mean squared error relative to Diag by $0.109$ (SE $0.023$), removing about 60\% of the loss. 

In Colorado the errors were twice as large and varied much more between stations, so the differences there have large standard errors. Diag and Full were again worse than the calibration data alone, the calibration error SD was again larger under Diag (median $1.07$ against $1.01^\circ$C, larger in 64\% of fits), and Full estimated a median correlation of $0.84$ (interquartile range $0.75$--$0.89$) between the biases of ERA5 and ERA5-Land and of about zero between each of them and MERRA-2.

\paragraph{Weights per day and shared weights.} In Alabama, combining the calibration data alone and Full (Section~\ref{sec:stack}) with a weight chosen separately for each day gave $0.799^\circ$C, and $0.811^\circ$C when predictive densities were weighted; with about 15 calibration stations per fit the daily weights vary widely. Sharing the weight over the 73 days, while still fitting every day separately, gave $0.769^\circ$C, below both the calibration data alone ($-0.081$, SE $0.032$) and Full ($-0.159$, SE $0.038$). The shared weight on Full was $0.34$--$0.48$ in the five folds. 

In Colorado, both combinations were better than the calibration data alone and Full, but the differences were within about 1.5 standard errors: $1.631^\circ$C with weights per day and $1.673^\circ$C with a shared weight, against $1.743^\circ$C and $1.782^\circ$C ($-0.239$, SE $0.355$, and $-0.377$, SE $0.266$, for the shared weight). Here the shared weight varied between folds ($0.25$--$0.68$) and weights per day did slightly better, which suggests that the relative quality of the two predictors varied more from day to day in complex terrain.

\paragraph{Regression kriging.} In Alabama regression kriging with ERA5-Land was close to the calibration data alone ($0.810^\circ$C), and with all three products it was worse ($0.915^\circ$C), presumably through overfitting. The combination with a shared weight was better than regression kriging with ERA5-Land by $0.064$ (SE $0.021$), and adding regression kriging as a third candidate did not improve it ($0.770^\circ$C). In Colorado regression kriging was worse than the calibration data alone, and the combination was better than regression kriging with ERA5-Land by $0.511$ (SE $0.315$).

\paragraph{Sparser networks.} Table~\ref{tab:new73} includes Full fitted per day with 5 and 8 training stations, the same stations on every day (one random choice per fold). Full reduced the mean squared error of the calibration data alone by $0.467$ (SE $0.187$) and $0.225$ (SE $0.126$) in Alabama and by $3.40$ and $1.45$ in Colorado. The combination with a shared weight was better than Full in Alabama, by $0.065$ (SE $0.020$) and $0.111$ (SE $0.033$), and close to it in Colorado ($+0.147$, SE $0.249$, and $+0.068$, SE $0.113$); with weights chosen per day it lost much of the gain in both regions.

\paragraph{Plug-in and exact leave-one-out residuals.} To compare the two, we re-estimated the parameters without each training station in turn, with 5 and 8 stations in both regions and on every third analysed day (25 days, 609--988 station-days per case). The plug-in residuals were smaller than the exact ones, by 13--15\% in root mean square for the calibration data alone and by 3--11\% for Full, and highly correlated with them ($0.94$--$1.00$). Because the residuals of the calibration data alone were reduced more, the plug-in residuals gave somewhat smaller weights on Full in most folds; the shared weights of a fold differed by up to $0.26$. 

The RMSE on the held-out stations for these days was nevertheless nearly the same: with exact and plug-in residuals it was $0.951$ and $0.942^\circ$C (5 stations) and $0.891$ and $0.890^\circ$C (8 stations) in Alabama, and $2.070$ and $2.077^\circ$C and $2.187$ and $2.206^\circ$C in Colorado, where Full had $2.069$ and $2.186^\circ$C. The plug-in residuals were therefore optimistic in level and favoured the calibration data alone slightly, but the weights they gave performed within $0.02^\circ$C of the exact ones.

\bibliographystyle{apalike}
\bibliography{refs}
\end{document}